\documentclass[11pt,a4paper]{article}
\usepackage[utf8]{inputenc}
\usepackage[T1]{fontenc}
\usepackage{lmodern}
\usepackage[margin=24mm,a4paper]{geometry}
\usepackage{amsmath,amssymb}
\usepackage{graphicx}
\usepackage{booktabs,tabularx,array}
\usepackage{float,placeins}
\usepackage[font=small,labelfont=bf]{caption}
\usepackage{microtype}
\usepackage[round,authoryear]{natbib}
\usepackage[hidelinks]{hyperref}
\usepackage{url}
\setcitestyle{authoryear,round,aysep={}}
\providecommand{\doi}[1]{\href{https://doi.org/#1}{doi: \nolinkurl{#1}}}

\newcommand{\dd}{\mathrm{d}}

\ifdefined\VBCBuildLocal
  \pdfmapfile{=lm.map}
  \pdfmapfile{+cm.map}
  \pdfmapfile{+cmextra.map}
  \pdfmapfile{+symbols.map}
  \pdfmapfile{+latxfont.map}
\fi
\newcommand{\UCycleRows}{%
Europa, 60 km & 2.11 & 1316.0 & 27.39 & 64.9 & 4.529 & 29.1 \\
Europa, 100 km & 5.86 & 3655.5 & 27.39 & 64.9 & 5.000 & 32.2 \\
Early-hot Europa, 100 km & 2.68 & 583.4 & 14.39 & 33.7 & 5.000 & 32.2 \\
Triton, 60 km & 1.42 & 3855.8 & 24.27 & 56.8 & 4.608 & 29.6 \\%
}
\newcommand{\UFrontRefineRows}{%
Eu\_hot\_g1mm & 128/256/512/1024 & 4.36/4.30/4.30/4.36 & 0 \\
Eu\_hot\_g10mm & 128/256/512/1024 & 4.69/4.31/4.49/4.40 & 0 \\
Tr\_hot\_g10mm & 128/256/512/1024 & 3.13/3.13/2.94/2.96 & 0 \\
S080\_relax & 128/256/512/1024 & 32.83/33.20/33.01/33.01 & 0 \\%
}
\newcommand{\UMappedRows}{%
Europa / central & 5.000 & 32.16 & 26.32 & 73.5 & 73.1 \\
Europa / aligned & 5.000 & 6.46 & 3.40 & 19.0 & 12.1 \\
Triton / central & 4.608 & 29.64 & 24.25 & 46.3 & 46.0 \\
Triton / aligned & 4.608 & 5.95 & 3.13 & 12.2 & 7.8 \\%
}
\newcommand{\UPlanetRows}{%
Europa & 30/97/0 & 1434 & 1.440 & 177.9 & direct liquid \\
Europa (warm) & 5/124/0 & 1432 & 1.440 & 183.8 & direct liquid \\
Enceladus & 27/28/0 & 197 & 0.128 & 6.3 & porous rock / liquid \\
Ganymede & 70/361/427 & 1773 & 1.766 & 1719.8 & HP ice \\
Callisto & 100/139/6 & 2165 & 1.298 & 318.1 & HP ice / mixed rock \\
Titan (liquid) & 50/420/2 & 2103 & 1.491 & 741.0 & HP ice (historic) \\
Titan (ice) & 100/0/370 & 2105 & 1.456 & 779.3 & no global liquid in model \\
Triton & 150/170/0 & 1033 & 0.982 & 280.5 & conditional liquid \\%
}
\newcommand{\URepeatRows}{%
Europa, 60 km & 0.250 & 0.250 & 4.529 & 2.585 & 20 & 27.39 \\
Europa, 100 km & 0.250 & 0.250 & 5.000 & 5.000 & 20 & 27.39 \\
Early-hot Europa, 100 km & 0.250 & 0.250 & 5.000 & 4.373 & 20 & 14.39 \\
Triton, 60 km & 0.235 & 0.235 & 4.608 & 2.309 & 20 & 24.27 \\%
}
\newcommand{\USpatialRows}{%
Europa / central & 877.0 & 877.0 & 1268.8 & 1268.8 & 2.94 & 2.94 & 2.47/2.47 \\
Europa / aligned & 181.5 & 112.5 & 276.3 & 200.9 & 8.44 & 8.44 & 0.56/0.34 \\
Enceladus / central & 837.7 & 837.7 & 1268.8 & 1268.8 & 2.94 & 2.94 & 0.47/0.47 \\
Enceladus / aligned & 180.9 & 118.2 & 276.3 & 200.9 & 8.44 & 8.44 & 0.15/0.11 \\%
}
\newcommand{\UStructureRows}{%
Eu\_shallow & 3333 & 3333 & -- & 0.3750 & 0.3460 & 0.30 & matched geometry only \\
Eu\_V18\_cold & 3592 & 3431 & 7867 & 0.3460 & 0.3460 & 0.30 & direct liquid \\
Eu\_V18\_warm & 3597 & 3437 & 7806 & 0.3460 & 0.3460 & 0.30 & direct liquid \\
En\_P24 & 2323 & 2323 & -- & 0.3361 & 0.3380 & 0.30 & porous rock / liquid \\
En\_P24\_alt & 2288 & 2288 & -- & 0.3376 & 0.3380 & 0.29 & porous rock / liquid \\
Ga\_cold & 3579 & 3509 & 7203 & 0.3115 & 0.3115 & 0.30 & HP ice \\
Ga\_mid & 3562 & 3507 & 7203 & 0.3115 & 0.3115 & 0.30 & HP ice \\
Ga\_warm & 3570 & 3511 & 7203 & 0.3115 & 0.3115 & 0.30 & HP ice \\
Ca\_cold & 2138 & 2019 & 2737 & 0.3549 & 0.3549 & 0.30 & HP ice / mixed rock \\
Ca\_warm & 2143 & 2028 & 2723 & 0.3549 & 0.3549 & 0.30 & HP ice / mixed rock \\
Ti\_ocean\_cold & 2541 & 2541 & -- & 0.3422 & 0.3438 & 0.30 & HP ice (historic) \\
Ti\_ocean\_warm & 2537 & 2537 & -- & 0.3433 & 0.3438 & 0.30 & HP ice (historic) \\
Ti\_slush & 2474 & 2394 & 2873 & 0.3438 & 0.3438 & -- & no global liquid in model \\
Tr\_liquid & 3400 & 3400 & -- & 0.3119 & -- & 0.30 & conditional liquid \\
Tr\_frozen & 3428 & 3428 & -- & 0.3101 & -- & -- & solid shell \\%
}
\newcommand{\UWaterRows}{%
Earth & 9.810 & 18.2 & 2059/94/10 & 0.467 & 0.000 & 26.1 \\
Europa & 1.440 & 177.9 & 1139/307/41 & 5.000 & 5.000 & 91.7 \\
Enceladus & 0.128 & 6.3 & 499/74/9 & 5.000 & 0.000 & 91.7 \\
Triton & 0.982 & 280.5 & 1032/358/52 & 5.000 & 5.000 & 91.7 \\%
}

\title{How icy-world seafloor volcanoes take shape over geological time}
\author{Nahiz Hestaphin\textsuperscript{1,2}\thanks{Corresponding author: \href{mailto:zh389@cantab.ac.uk}{zh389@cantab.ac.uk}}\\[5pt]\small\textsuperscript{1}\,Yusuf Hamied Department of Chemistry, University of Cambridge\\\small Lensfield Road, Cambridge CB2 1EW, United Kingdom\\[3pt]\small\textsuperscript{2}\,Department of Physics and Astronomy, The University of Manchester\\\small Schuster Building, Oxford Road, Manchester M13 9PL, United Kingdom}
\date{}
\hypersetup{pdftitle={How icy-world seafloor volcanoes take shape over geological time},pdfauthor={Nahiz Hestaphin},pdfsubject={Long-term silicate volcanism beneath icy-world oceans}}
\begin{document}
\maketitle
\begin{abstract}
The long-term growth and morphological evolution of silicate seafloor volcanoes on icy worlds remain poorly understood. Three coupled effects distinguish these edifices. At matched gravity and lava supply, the higher ocean pressures of Europa and a conditional liquid Triton can sustain load-bearing, internally fed inflation units where lower pressures admit mobile layers instead. This mechanism transition persists across finite ranges of thermal-film resistance, water renewal and magma/hot-fluid temperatures. Weak gravity also favors compact buildup: at a 0.5 MPa receiving-head ceiling, under renewed-water conditions, reference satellite beds admit 5 million m$^3$ over 0.1 Myr and build 92 m gross relief, compared with 0.47 million m$^3$ and 26 m at Earth gravity and ocean conditions. Yet freezing within the cold rocky interior can prevent renewed delivery to these mechanically favorable beds. Geological relief also depends strongly on the distribution of material and compensation: at the same age, modeled Europa morphologies with a 100 m net peak require 4.37--49.7 km$^3$ of retained lava. Conditional small-body models with sustained warm feeders reach nearly 0.9 km of relief within 0.28--1.20 Myr. Icy-world seafloor volcanism is thus governed by distinct ocean-controlled emplacement regimes, restricted magma access and history-dependent load evolution, making volcanic height an ambiguous record of interior activity.
\end{abstract}

\section{Introduction}
The rocky floor beneath an icy moon's ocean may preserve the cumulative record of silicate volcanism over geological time. Its form depends on whether internally generated melt reaches the ocean, the conditions under which lava remains mobile or locks into cooled units, and the evolution of the underlying loaded rock. Terrestrial observations and theory link submarine flow morphology to cooling, extrusion and internal lava supply \citep{griffiths1992,griffiths1993,zhu2002,lesaout2020}; long-term edifice growth and ocean loading also reshape terrestrial volcanic plumbing \citep{annen2001,lecorvec2018}. For ocean worlds, prior planetary work has investigated surface cryovolcanic construction, interior melting and ascent, and the support and gravitational expression of rocky seafloor relief \citep{quick2017,sori2017,behounkova2021,bland2022,green2025,dombard2019,koh2022,blackmanrelief2024}. How successive silicate eruptions build that relief under an ice-covered ocean remains a distinct dynamical question.

Two properties of icy oceans have competing effects. The weak submerged weight makes it easier to support a tall lava accumulation, and the absolute pressure of the ice--ocean column changes how water cools newly exposed lava. However, that same low gravity reduces magma's buoyant driving force within the rocky interior; a long cold lithosphere can consume its heat before arrival. To understand what an edifice records, we therefore follow source admission, pressure-dependent cooling and local placement, changing inlet head and foundation displacement together through repeated eruption opportunities and geological intervals. Our approach distinguishes the thermal selection of emplacement mechanisms among worlds, the mechanical efficiency of growth from magma availability, and the relation of accumulated landforms to the history of volcanism.

\section{Physical model and methods}
\label{sec:methods}

\subsection{Planetary environments and experimental design}
\label{sec:method_env}
We construct spherical, mass-constrained ice--ocean--rock columns using $\dd M/\dd r=4\pi r^2\rho$, $g(r)=GM(r)/r^2$ and $\dd P/\dd r=-\rho g(r)$. Radii, masses, reference layer configurations and the available moment constraints follow \citet{jpl2026,vanceinterior2018,park2024,gaeman2012}. Liquid eligibility is tested against the water melting curves; in this study the receiving surface must be in direct liquid--rock contact. The principal $g_b/P_b$ pairs (m s$^{-2}$/MPa) are 1.440/177.9--183.8 for Europa, 0.128/6.33 for Enceladus, 0.982/280.5 for a conditional liquid Triton and 9.81/18.2 for the terrestrial benchmark. The ice load $P_i$ and water-column increment $\Delta P_w$ set the absolute bed pressure $P_b=P_i+\Delta P_w$. Mechanical elevation and load costs instead use the submerged weight gradient $B_l=(\rho_l-\rho_w)g$, with lava and water densities $\rho_l$ and $\rho_w$. The older shallow Europa reference at $g=1.384$ m s$^{-2}$ is used only as a matched mechanical anchor, not as the moment-fitted deep ocean (SI~\ref{si:u_structure}).

\begin{figure}[!htbp]\centering\includegraphics[width=\textwidth,keepaspectratio]{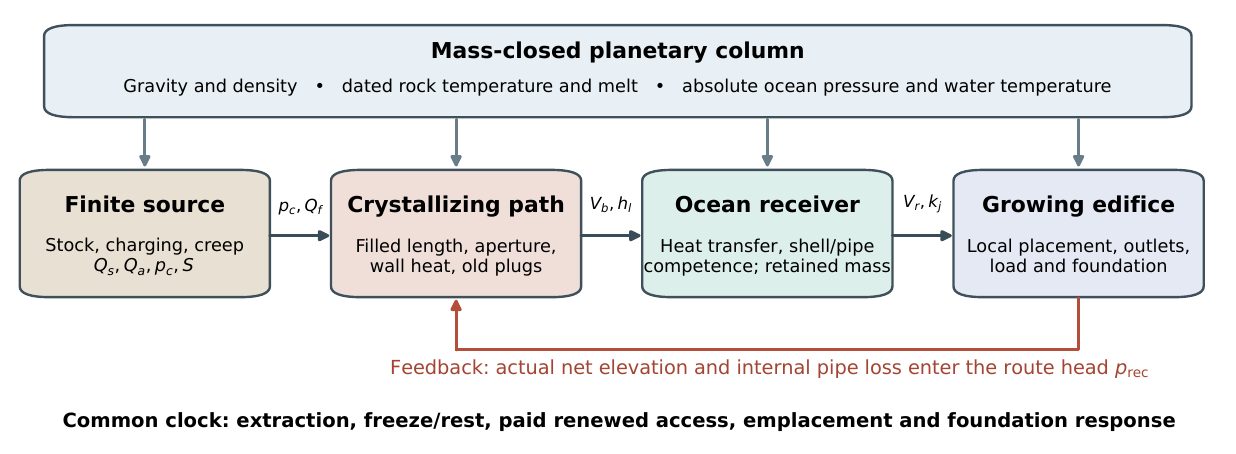}
\caption{Common-state transfer in the actual source-connected calculation. Planetary fields specify both source and receiver, the route transports actual magma/enthalpy, and the increase in net relief feeds back into receiving head on the shared clock.}
\label{fig:u_coupling}
\end{figure}

Matched local emplacement controls isolate gravity, supply or thermal properties; prescribed receiver experiments assess formation and pressure-limited admission without assuming a viable interior feeder. Source-connected histories transmit actual magma and enthalpy from a finite rocky source through the path to the evolving receiver. Separate fixed-retained-volume maps isolate vent geography and foundation response independently of source accessibility. Conditional spherical-cap histories of generic small rocky bodies test longer-time accumulation with stipulated established feeders. The terrestrial Axial H3 comparison tests local placement rather than satellite magma delivery. Figure~\ref{fig:u_coupling} summarizes the coupled system and its feedbacks; the distinct model families and boundary conditions are registered in SI Table~\ref{tab:families}.

\FloatBarrier

\subsection{Mobile layers, cooling and coherent formation}
\label{sec:method_formation}
For a mobile layer of thickness $h$ and total surface $Z$, the yielded thickness $Y$ and depth-integrated lateral flux per unit width $\mathbf q$ follow the submerged Bingham law,
\begin{equation}
Y=\left[h-\frac{\tau_y}{B_l|\nabla Z|}\right]_+,
\qquad \mathbf q=-\frac{B_lY^2(3h-Y)}{6\mu_p}\nabla Z .
\label{eq:u_sheet}
\end{equation}
We use $[x]_+=\max(0,x)$ and $[x]_a^b=\min(b,\max(a,x))$. The reference basalt has $\rho_l=2800$ kg m$^{-3}$, plastic viscosity $\mu_p=10^4$ Pa s and yield stress $\tau_y=20$ Pa. The flux is zero on a level surface. The conservative finite-volume model evolves mobile and solid thicknesses $h$ and $s$ via $\partial_t h+\nabla\cdot\mathbf q=q_{\rm in}-f$ and $\partial_t s=f$; the independent conductive/renewed Stefan skins transfer the identical volume between phases. At fixed material and water state, the prescribed C and F supply histories are constant and exponentially decaying, respectively; the third history holds F's lower cumulative volume at a constant rate to distinguish total input from the instantaneous rate (SI~\ref{si:sheets}).

The actual-pressure thermal calculations use the specific enthalpy $h_l$ and liquid fraction $f_l$ of a full-phase basalt endmember,
\begin{equation}
h_l=c_pT+L_f f_l,\qquad
f_l=\left[\frac{T-T_s(P)}{170\ {\rm K}}\right]_0^1,\qquad
T_s(P)=1325\ {\rm K}+(50\ {\rm K/GPa})P,
\label{eq:u_Benth}
\end{equation}
with $c_p=1200$ J kg$^{-1}$ K$^{-1}$ and $L_f=4\times10^5$ J kg$^{-1}$. Water thermodynamic and transport properties follow IAPWS formulations \citep{iapws2018,iapwsthermal,iapwsviscosity,iapwssat}. We combine natural/forced convection or an independently renewed water layer (coefficient $h_{\rm liq}$) with an effective series resistance,
\begin{equation}
h_{\rm eff}^{-1}=h_{\rm liq}^{-1}+\delta_w/k_{\rm hot},
\label{eq:oceantransfer}
\end{equation}
where $k_{\rm hot}$ is the conductivity of fluid at a representative hot temperature (900 K in the nominal diagram). The parameter $\delta_w$ is a thermal-resistance thickness, not a prediction of a stable hydrodynamic film. The enthalpy equation $\rho_l\partial_t h_l=\partial_x(k_l\partial_x T)$ is solved normal to the cooled surface, with Robin heat flux $h_{\rm eff}(T_{\rm surf}-T_w)$ and a distant no-flux boundary. We also bracket the halfspace solution with effective heat capacities $c_p$ and $c_p+L_f/(170\ {\rm K})$ ($k_l=3.2$ W m$^{-1}$ K$^{-1}$); the faster limit bounds the smaller remaining core and the slower the thinner competent shell. The full-enthalpy finite-volume solution evaluates the two isotherm depths without that approximation (SI~\ref{si:u_water}, \ref{si:phase_regime}).

The coherent formation operator describes a cooled pillow or lobe fed from a connected interior \citep{iodp324,lesaout2020}. For a unit of radius $a_u$, feed rate $q_u$ and fill time $t_p=4\pi a_u^3/(3q_u)$, its competent depth $d_c$ is the isotherm at $T_c=1023.15$ K (distinct from the solid-equivalent depth). A sphere of fixed outer radius $a_u$ with a colder shell of thickness $d_c$ has Lam\'e pressure capacity
\begin{equation}
p_{\rm sh}(d_c)=2\sigma_t\frac{1-(1-\chi_c)^3}{1+2(1-\chi_c)^3},\qquad
\chi_c=[d_c/a_u]_0^1,
\label{eq:u_shell_outer}
\end{equation}
where $\sigma_t=\min(8.5\ {\rm MPa},K_c/\sqrt{\pi l_f})$ ($K_c=1$ MPa$\sqrt{\rm m}$, flaw length $l_f=5$ mm in the diagram). We evaluate three independent margins at $v=1/32,\ldots,1$, with $d_{f_l=0.4}$ the depth of the connected-liquid threshold:
\begin{equation}
\Pi_C=\min_v\frac{p_{\rm sh}[d_c(vt_p)]}{2a_uB_lv},\qquad
\Pi_{\rm core}=\frac{a_u-d_{f_l=0.4}(t_p)}{0.1a_u},\qquad
\Pi_d=\frac{d_c(t_p)}{1\ {\rm mm}}.
\label{eq:formation_margins}
\end{equation}
Coherent formation requires $\Pi_C\geq1$, $\Pi_{\rm core}>1$ and $\Pi_d\geq1$, together with a connected inlet and cold liquid contact. The conservative classification combines the slow-shell and fast-core depths; the possible classification combines the fast-shell and slow-core depths. A possible but not conservative pass defines an uncertain class. If the possible coherent gate fails, an independent radial Bingham layer can be thin-layer eligible when the depth/span is $\leq0.1$ on the 50 m reference span and its flux-based Reynolds number is $<10$. The diagram uses these local eligibility conditions, not a simulation of the long-term open-flow landform.

The related aggregate/routed models use a prescribed molten inner radius and hence the fixed-inner-radius shell relation in SI Eq.~\eqref{eq:u_shell_inner}; it is not the finite-thickness shell convention of Eq.~\eqref{eq:u_shell_outer}. Both require a connected supply route and support against loading. For route gradient $G_p$, lateral distance $\ell$ and active elevation $H$, the receiving gauge head in the equal-gradient control is
\begin{equation}
p_{\rm rec}=B_l(H+2a_u)+G_p(H+\ell),\qquad
\frac{\dd H}{\dd\ell}=-\frac{G_p}{B_l+G_p}.
\label{eq:u_receiver}
\end{equation}
The Bingham tube law relates the rate to $G_p$ at the thermally contracted liquid aperture. In the mapped solver, the common input head is found by allocating the acceptable flux among connected tips with different elevations, route lengths, ages and available capacities. The inlet ceiling, transit, liquid aperture, and mechanical burial screens restrict the next increment. Unsupported increments and domain exits are recorded rather than placed by default (SI~\ref{si:aggregate}, \ref{si:fullh3}).

\subsection{Finite magma delivery, thermal memory and access}
\label{sec:method_supply}
Interior temperature and available melt follow the radial sensible/latent-rock heat balance with specified initial thermal states and radiogenic/tidal power. Porous segregation supplies a finite collector; nonlinear rock accommodation competes with incoming melt \citep{mckenzie1984,hirth2003,katz2003,schulz2020}. With accessible stock $S$, elastic compliance $C_e$, segregation inflow $Q_s$, accommodating volume rate $Q_a$ and actual path rate $Q_f$, its charging state obeys
\begin{equation}
C_e\dot p_c=Q_s(p_c,T,S)-Q_a(p_c,T)-Q_f,\qquad \dot S=-Q_s.
\label{eq:collector_stock}
\end{equation}
The source equations and dated connected-melt selection are given in SI~\ref{si:u_path}. New dry, inherited and mechanically held routes have different opening/access conditions. The coupled pressure balance along the actual liquid-filled route is
\begin{equation}
p_c+\int_{\rm route}(\rho_r-\rho_l)g\,\dd s
=p_{\rm rec}+\Delta p_{\rm path}+\Delta p_{\rm kin}+\Delta p_{\rm residual}.
\label{eq:u_Bhead}
\end{equation}
Here $s$ is positive toward the bed, $p_c$ is excess collector pressure relative to the local rock stress, and $p_{\rm rec}$ is the receiver pressure relative to the original water--rock interface. Absolute ocean pressure enters the pressure-dependent material properties; it is not an additional opposing gauge head. Only the actually connected liquid prefix contributes the rock--magma buoyancy term. For strike width $W$ and aperture $b$, the viscous slot loss on the wet segment is $Q_f\int 12\mu_{\rm eff}/(Wb^3)\,\dd s$; the kinetic loss is $\rho_l(Q_f/Wb)^2/2$. The residual term accounts for advancing-front/support work or specified additional resistance. Actual flow is constrained by stock, available time, advancing-front volume and the evolving route enthalpy/aperture; crystal fraction increases viscosity and a cell falling below $f_l=0.4$ can close the upstream connection. The receiver receives only material and enthalpy that arrive at the bed.

Dormancy retains the pressure, stock, wall heat and plug state. Reopening is not implied by recovered pressure. In the paid, previously accessible held-path branch, a prescribed 40 yr thermal contact supplies the incremental wall energy $E_p$ and a renewed filled volume. The magma-equivalent heat debit is $V_p=E_p/[\rho_l(h_{\rm in}-c_p\bar T_{\rm bg})]$, with inlet specific enthalpy $h_{\rm in}$ and reference mean background temperature $\bar T_{\rm bg}$. This is an energy-to-material conversion, not erupted volume. Refilling, old frozen plugs, accommodation and heat preparation all draw on the finite inventory. The complete pressure, heat, volume and work ledgers, including failed first fills and sealed recurrence, are retained in SI~\ref{si:u_path}. Actual bed volume $V_b$ separates into retained volume $V_r$ and unresolved receiving material $V_{\rm unresolved}$, $V_b=V_r+V_{\rm unresolved}$. Only $V_r$ is passed to the geological load calculation (SI Table~\ref{tab:u_transfer}).

\subsection{Geological placement and foundation response}
\label{sec:method_mapping}
At event $j$, the volume-normalized placement kernel $k_j$ (m$^{-2}$) translates the locally retained increment $\Delta V_r^j$ into gross deposit thickness $H_g$. Downward foundation displacement $w$ gives the net topographic relief $Z$:
\begin{equation}
H_g^{j+1}=H_g^j+\Delta V_r^j k_j,\qquad
\int k_j\,\dd A=1,\qquad V_r=\int H_g\,\dd A,\qquad Z=H_g-w.
\label{eq:u_map}
\end{equation}
Here $V_r$ denotes the cumulative retained material. In the planar calculation elastic flexure and delayed Maxwell compensation act on the actual load. The instantaneous elastic displacement $w_e$ satisfies
\begin{equation}
\left(D_f\nabla^4+(\rho_b-\rho_w)g\right)w_e=B_lH_g,
\qquad D_f=\frac{E_bT_e^3}{12(1-\nu_b^2)},
\label{eq:u_plate}
\end{equation}
where $\rho_b$, $E_b$, $\nu_b$ and $T_e$ are basement density, Young's modulus, Poisson ratio and effective elastic thickness. The Maxwell part relaxes toward $[(\rho_l-\rho_w)/(\rho_b-\rho_w)]H_g-w_e$ on timescale $\tau_M$ using the exact ramp update. Direct maps and their azimuthal projections preserve the same retained material and event clock but need not preserve peak relief. Updated $Z$ sets the elevation cost in the next $p_{\rm rec}$; the full source--path--receiver--load feedback is shown in Fig.~\ref{fig:u_coupling}.

For independently prescribed retention, the linear-foundation domain requires $\max|w|/R_r<0.01$ (rock radius $R_r$), maximum net gradient $<0.3$ and $\max|w|/T_e<0.5$ for finite nonzero $T_e$. At fixed event times, vent geometry and foundation coefficients, $H_g$, $w$ and $Z$ scale with retained-volume amplitude. For the fixed 50 km$^3$, 0.28942 Myr suite we downscale only supported histories with peaks of at least 100 m and independently rerun representative extremes; no upward extrapolation or inference of an attainable interior flux is made. The separate spherical shell/load model treats larger loads on generic small bodies with stipulated surviving feeders and additionally tests local formation, transit, head, burial and its own geometric/mechanical validity. We report only supported time prefixes (SI~\ref{si:crossscale}, \ref{si:inverse}).

\subsection{Terrestrial observations and numerical support}
\label{sec:method_validation}
We evaluate pressure-selected internal lava routing on the 2015 Axial Seamount H3 mound using co-registered 2013/2015 repeat bathymetry and mapped fissures and lava outlines \citep{axial2013,axial2015,axialoutlines,lesaout2020,clague2017}. Stable out-of-eruption controls select the registration rather than fitting the prediction to the mound. The event uses published volume and duration proxies of $5\times10^6$ m$^3$ and 46 h and the measured pre-eruption terrain; the post-eruption outline is an evaluation mask, not a confining wall. Common valid native 30 m measurements cover 97.06\% of the H3 outline. Model fields from 30, 15 and 7.5 m numerical grids are integrated back to that native support. We evaluate peak height $H$, positive elevation-change volume $V_+$ within the outline, equivalent diameter $D_{10}$ of its area with at least 10 m of relief, and area-weighted footprint intersection-over-union $\mathrm{IoU}_{10}$. Joint qualification requires H/V/D relative errors $\leq20\%$ and $\mathrm{IoU}_{10}\geq0.60$, along with independent map-error, leakage, complete-input, physical/thermal, conservation and mesh-stability checks. Two source hypotheses and the 30 parameter families are retained, with locked tests in other mapped regions of the same eruption complex (SI~\ref{si:fullh3}). These deterministic tolerances are not statistical confidence intervals.

Numerical support is assessed separately for each model family. The coupled run sets (136 primary, 35 mapped and 40 refined records) have maximum relative material and thermal residuals below $6\times10^{-13}$ and $2\times10^{-8}$, respectively. Cold-route zero-arrival endpoints persist across four axial resolutions. Broad height/width ordering is supported by independent spatial/time refinement; narrow-footprint slopes and the supported durations of some spherical histories remain resolution sensitive. Conservation and discretization checks test the numerical closures, not the realism of unmeasured planetary boundary conditions (SI~\ref{si:u_numerics}).

\section{Ocean pressure selects different modes of volcanic construction}
\label{sec:u_cooling}
Europa and Enceladus illustrate why low gravity alone cannot determine volcanic morphology. The mass-constrained reference oceans span absolute bed pressures from 6.33 MPa (Enceladus) to 178--184 MPa (Europa) and 281 MPa (conditional liquid Triton); the terrestrial comparison lies at 18.2 MPa. We first isolate the influence of pressure on heat transfer from the mechanical effects of gravity and the attainable magma supply.

\subsection{A gravity--ocean pressure--supply rate regime diagram}
\label{sec:regime_results}
\begin{figure}[!htbp]\centering\includegraphics[width=\textwidth,height=.68\textheight,keepaspectratio]{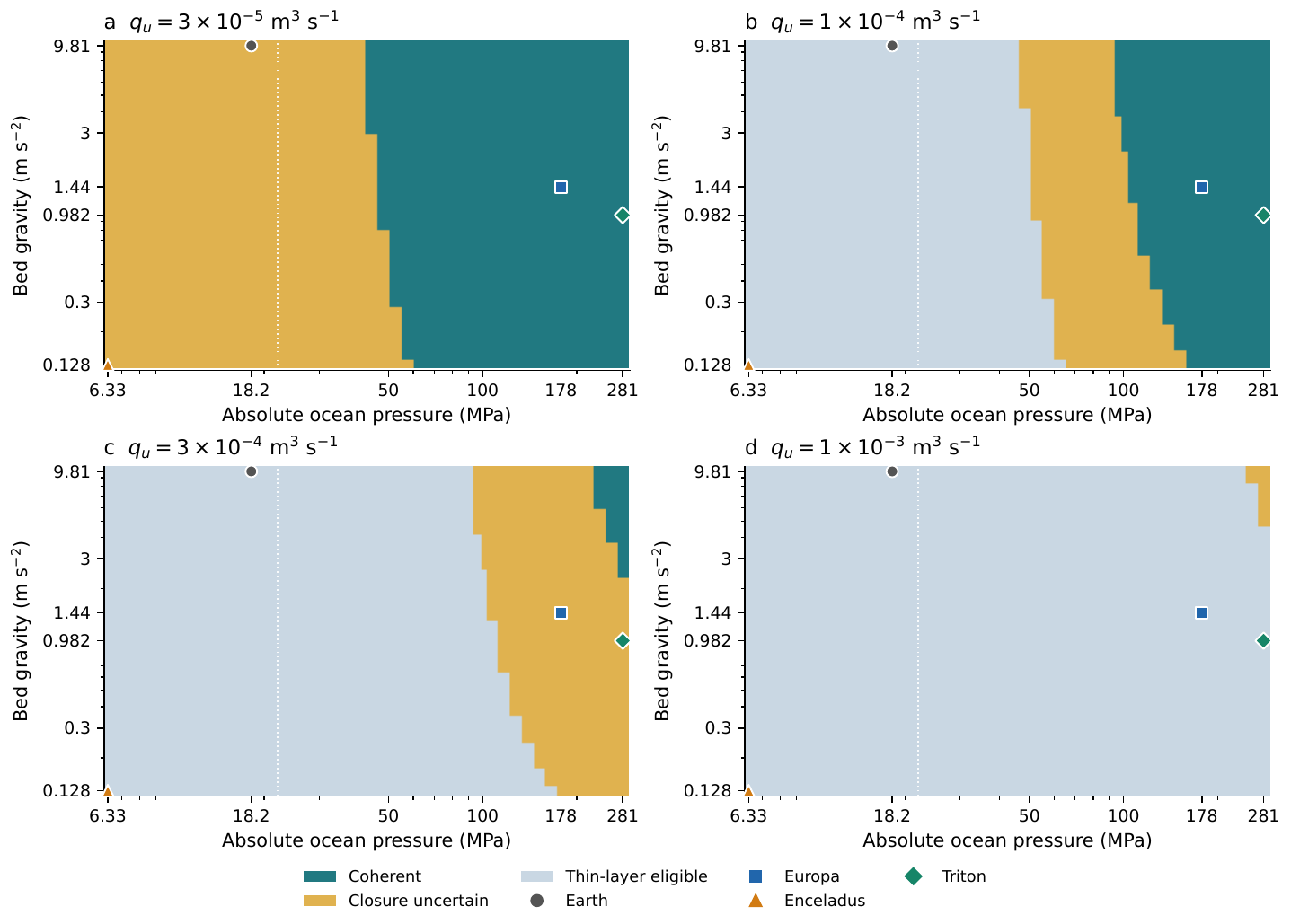}
\caption{Gravity--absolute-pressure--supply regime diagram for newly exposed lava. The panels share $a_u=0.5$ m, $T_{\rm in}=1500$ K, $T_w=275$ K, natural convection, 1 mm hot-film thickness and the same material strength and pressure-dependent phase interval. The rate is per inflation unit. Coherent: conservative competent-shell and connected-core gates are satisfied. Closure uncertain: sensible-heat and latent-heat bounds do not select a unique state. Thin-layer eligible: the possible coherent-formation gate fails and the open-flow geometry and Reynolds screens are satisfied. Planet markers use reference bed pressures and gravities; Triton is conditional on liquid contact. The dotted vertical line is the pure-water critical pressure, not a prescribed morphological transition.}
\label{fig:planetary_regimes}\end{figure}

The three independent formation margins in Eq.~\eqref{eq:formation_margins}, evaluated with the fixed-outer-radius shell capacity (Eq.~\eqref{eq:u_shell_outer}), distinguish load-bearing coherent eligibility, closure uncertainty and the thin-layer alternative. High absolute pressure changes water density, enthalpy and transport properties and therefore $h_{\rm eff}$ in Eq.~\eqref{eq:oceantransfer}. At the nominal 0.5 m radius, 1500 K lava, 275 K water and 1 mm film, the gravity--pressure map in Fig.~\ref{fig:planetary_regimes} spans $q_u=3\times10^{-5}$--$10^{-3}$ m$^3$ s$^{-1}$. At $10^{-4}$ m$^3$ s$^{-1}$, the higher-pressure Europa and Triton reference points satisfy the coherent-inflation criteria, whereas Earth and Enceladus satisfy the thin-layer criteria with coherent formation unavailable. At $3\times10^{-4}$ m$^3$ s$^{-1}$ the high-pressure reference points lie in the uncertain competence/core region; at $10^{-3}$ m$^3$ s$^{-1}$ all four reference points are thin-layer eligible under the indicated boundary law. These classifications depend jointly on absolute ocean pressure, local supply and gravity.

\subsection{A pressure-dependent cooling mechanism survives changes in water transfer}
\label{sec:thermal_results}
At fixed $g=1.440$ m s$^{-2}$, the hot-fluid conductivity at the Earth and Enceladus reference pressures is about 0.098 and 0.087 W m$^{-1}$ K$^{-1}$, compared with 0.421 and 0.549 at Europa and Triton. At 1 mm this changes natural-convection $h_{\rm eff}$ from approximately 90 and 81 to 307 and 372 W m$^{-2}$ K$^{-1}$. This pressure effect can select which local state first develops a load-bearing outer layer.

The onset of load-bearing cooling can be quantified at the early formation age $t_*=t_p/32$. For the halfspace with Robin transfer and constant heat capacity, its surface temperature satisfies
\[
\frac{T_{\rm surf}(t_*)-T_w}{T_{\rm in}-T_w}
=\operatorname{erfcx}(h_{\rm eff}\sqrt{\kappa_l t_*}/k_l).
\]
The minimum transfer coefficient for the surface to cool to $T_c$ is $h_*=\beta_c k_l/\sqrt{\kappa_l t_*}$, where $\operatorname{erfcx}(\beta_c)=(T_c-T_w)/(T_{\rm in}-T_w)$, and $\operatorname{erfcx}(x)=e^{x^2}\operatorname{erfc}(x)$. Thus the early threshold is proportional to $\sqrt{q_u}$ at fixed radius and material properties; slower inflation gives the shell longer to support each increment. At $q_u=10^{-4}$ m$^3$ s$^{-1}$, the sensible and latent-capacity bounds give $h_*=131$ and 225 W m$^{-2}$ K$^{-1}$. With a series film, competence by the first sample requires $\delta_w<k_{\rm hot}(1/h_*-1/h_{\rm liq})$ when the bracket is positive. The pressure dependence of the hot-fluid conductivity thereby widens the eligible film-resistance window, subject to the additional load-bearing and liquid-core criteria.

\begin{figure}[!htbp]\centering\includegraphics[width=\textwidth,height=.67\textheight,keepaspectratio]{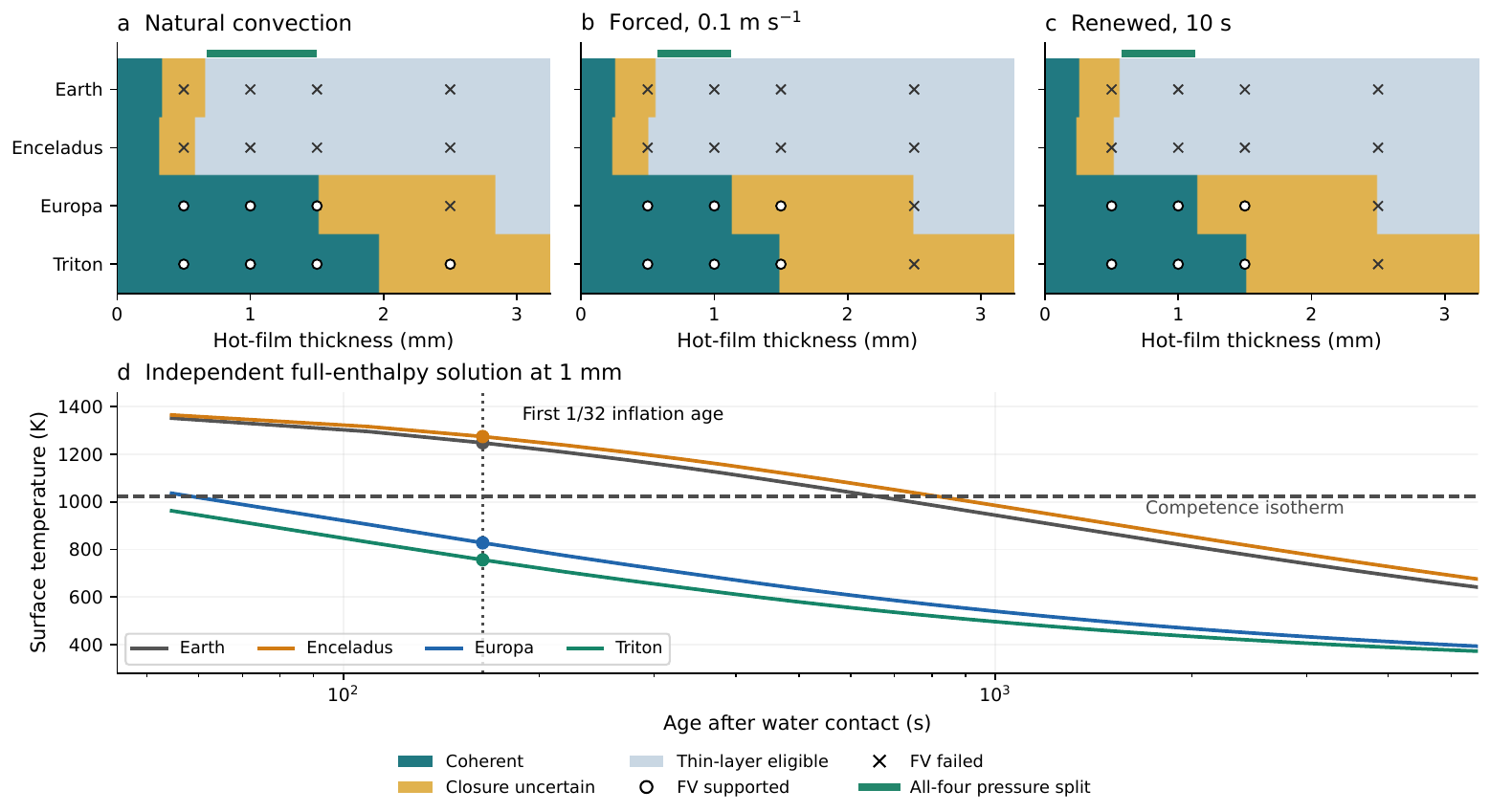}
\caption{Robustness and physical origin of the higher-pressure coherent emplacement window. (a--c) Film-thickness sensitivity at matched $g=1.44$ m s$^{-2}$, $T_w=275$ K and $q_u=10^{-4}$ m$^3$ s$^{-1}$, comparing conservative shell/core classes (colors) and independent full-enthalpy finite-volume formation results (circles and crosses). Green bars identify sampled intervals of the four-pressure mechanism split. (d) Independently calculated surface temperatures with natural transfer and 1 mm film, using the full absolute-pressure-dependent 170 K crystallization interval and a common 1500 K inlet; colored markers give the first sampled formation age. The wall-normal grid and time and heat-balance checks are in SI~\ref{si:u_water}.}
\label{fig:robust}\end{figure}

The pressure split persists across finite ranges of hot-film resistance. With the same gravity, rate and geometry, sampled intervals in which both higher pressures support coherent units while both lower pressures meet the thin-layer eligibility criteria extend over 0.675--1.50 mm for natural convection, 0.575--1.125 mm for forced convection at 0.1 m s$^{-1}$ and 0.575--1.125 mm for renewed water at 10 s; renewing at 1 s gives 0.700--1.625 mm. The common overlap is 0.700--1.125 mm (Fig.~\ref{fig:robust}). A separate finite-volume solution of the full 170 K basalt phase interval at the same inlet temperature finds the same high- versus low-pressure formation split at 0.5, 1.0 and 1.5 mm for natural, forced 0.1 m s$^{-1}$ and 10 s renewal conditions. At the first inflation age (164 s), its natural-transfer 1 mm surface temperatures are 1248/1275 K at Earth/Enceladus pressures, above competence, but 828/756 K at Europa/Triton pressures, with competent depths 3.9/5.1 mm. Such early support permits growth around a viable core. Since a unit must bear load throughout inflation, the earliest formation ages are consequential. Recalculating fluid transport at hot-fluid temperatures of 700--1100 K and inlet magma at 1475--1550 K retains a nonempty mechanism-split interval in every tested combination of these temperatures under the natural, 0.1 m s$^{-1}$ forced and 10 s renewed laws. At 1500 K magma temperature, for example, the natural-convection split interval shifts from 0.60--2.15 mm at 700 K hot fluid to 0.85--1.20 mm at 1100 K (SI Fig.~\ref{fig:temp_windows}).

The position of the transition depends on the fluid resistance and delivered rate: sufficiently renewed, weak-resistance water admits coherent formation at lower pressure, whereas strong resistance or rapid local feed removes it at higher pressure. In the sampled forced-convection cases at 0.001 and 0.01 m s$^{-1}$ and the 100 s renewal case, no common four-pressure split is found (SI Table~\ref{tab:filmsplit}). The effective series-resistance thickness $\delta_w$ is not a predicted stable film thickness. Actual near-vent velocity, salinity and renewal may place a given ocean on either side of the transition.

Early competence is also distinct from survival of an intact shell. In separate counterfactual thermal-contraction calculations, all 30 fixed-cold-wall stress cases exceed the reference intact tensile strength of 8.5 MPa. In an independent 144-case variable-width cold-root comparison, the minimum optimistic transit/freezing time ratio is $4.44\times10^4$ (SI~\ref{si:stress}). These are constraints on the separated cold-root and intact-shell alternatives, not failures imposed on the coherent formation map. Formation eligibility cannot by itself guarantee continued internal access, burial support or long-term shell integrity. The terrestrial observation of roughly 10 cm crust after 72 min at Axial independently brackets the rapid-cooling solution \citep{chadwick2003}.
\FloatBarrier

\section{Mechanical growth advantage coexists with limited magma delivery}
\label{sec:u_lowg}
\subsection{Weak submerged weight and internal feeding concentrate accumulation}
\label{sec:local_results}
At equal water density, rheology and input, the smaller gravity at satellite beds reduces mobile lava's lateral driving stress and lowers the elevation head inside a cooled aggregate. Matched $5\times10^6$ m$^3$ over 46 h mobile-layer comparisons at 9.81, 1.384 and 0.128 m s$^{-2}$ give 90-day peaks of 2.60, 4.61 and 10.59 m with conductive cooling, and 4.64, 6.41 and 12.12 m with the independent renewed-skin law (Table~\ref{tab:mechanics}a). Most of the material occupies a smaller radius at low gravity. Across the supported rheology and thermal comparisons the Europa/Earth peak ratio lies at 1.19--1.99 and the Enceladus/Earth ratio at 1.56--4.91 (SI~\ref{si:sheets}).

The active area of flow also depends on source strength. With the same initial rate and duration, decay of a finite compliant source reduces the delivered volume by 36.8 percent, whereas the peak falls by only 3.9--8.4 percent and the material radius by 17--22 percent (Table~\ref{tab:mechanics}a). For the effective occupied area $A_{\rm eff}=V/H$, the peak responds as $H_F/H_C=(V_F/V_C)/(A_{{\rm eff},F}/A_{{\rm eff},C})$: less spreading partly offsets the reduced material input. A small change in peak height can therefore conceal substantially reduced lava supply even at low gravity.

In the coherent branch, internal transport gives a second geometric concentration mechanism. By Eq.~\eqref{eq:u_receiver}, the relative cost of lateral routing rises as $B_l$ decreases. At equal admitted volume and the same two-fissure proxy on a flat bed, the fine-grid pressure-selected peaks are 45.0, 66.6 and 68.6 m at Earth, Europa and Enceladus gravity, with maximum heads 0.993, 0.487 and 0.350 MPa. At 0.5 MPa Earth admits 1.513 million m$^3$ against 5 million m$^3$ for either satellite reference (Table~\ref{tab:mechanics}b). Fixed-placement controls with equal admitted material give coincident shapes, locating the effect in the combination of reduced weight and pressure-selected internal feeding.

\begin{table}[!htbp]\centering\small
\caption{Mechanical concentration of lava and sensitivity to finite supply. (a) Matched mobile-layer experiments at 90 d after a 46 h feed. I and R denote conductive and renewed skins; C and F denote constant supply ($5.000\times10^6$ m$^3$) and finite compliant supply ($3.161\times10^6$ m$^3$, 36.8\% smaller). $H$ is peak thickness and $r_{90}$ is the radius containing 90\% of the material. Loss columns give positive percentage reductions relative to C. (b) Independent pressure-routed coherent units with the same two-fissure proxy on a flat rigid bed, 7.5 m computational spacing, 46 h feed. The 3 MPa ceiling admits $5.000\times10^6$ m$^3$; the 0.5 MPa ceiling provides the supply-limited test. Both panels use matched mechanical gravities of 9.81, 1.384 and 0.128 m s$^{-2}$ (Earth, Europa and Enceladus, respectively); water and material properties are fixed within each comparison.}
\label{tab:mechanics}
\begin{tabular}{@{}llrrrrrr@{}}
\toprule
\multicolumn{8}{@{}l}{(a) Mobile layer: constant versus finite supply}\\\midrule Reference & Skin & $H_C$ (m) & $H_F$ (m) & $H$ loss (\%) & $r_{90,C}$ (m) & $r_{90,F}$ (m) & $r_{90}$ loss (\%)\\\midrule
Earth & I & 2.597 & 2.423 & 6.72 & 874.2 & 717.1 & 18.0\\
 & R & 4.642 & 4.460 & 3.92 & 651.2 & 509.4 & 21.8\\
Europa & I & 4.611 & 4.251 & 7.80 & 677.9 & 560.3 & 17.4\\
 & R & 6.410 & 6.068 & 5.34 & 581.5 & 460.1 & 20.9\\
Enceladus & I & 10.588 & 9.695 & 8.44 & 458.7 & 380.8 & 17.0\\
 & R & 12.116 & 11.266 & 7.02 & 431.3 & 352.2 & 18.3\\
\bottomrule
\end{tabular}
\par\medskip
\begin{tabular}{@{}lrrrr@{}}
\toprule
\multicolumn{5}{@{}l}{(b) Coherent internal feeding: head-limited versus full input}\\\midrule & \multicolumn{2}{c}{3 MPa limit} & \multicolumn{2}{c}{0.5 MPa limit}\\\cmidrule(lr){2-3}\cmidrule(l){4-5} Reference & $H$ (m) & $p_{\max}$ (MPa) & $V$ ($10^6$ m$^3$) & $H$ (m)\\\midrule
Earth & 45.03 & 0.993 & 1.513 & 22.95\\
Europa & 66.59 & 0.487 & 5.000 & 66.59\\
Enceladus & 68.56 & 0.350 & 5.000 & 68.56\\
\bottomrule
\end{tabular}
\end{table}

\begin{figure}[!htbp]\centering
\includegraphics[width=.94\textwidth,height=.63\textheight,keepaspectratio]{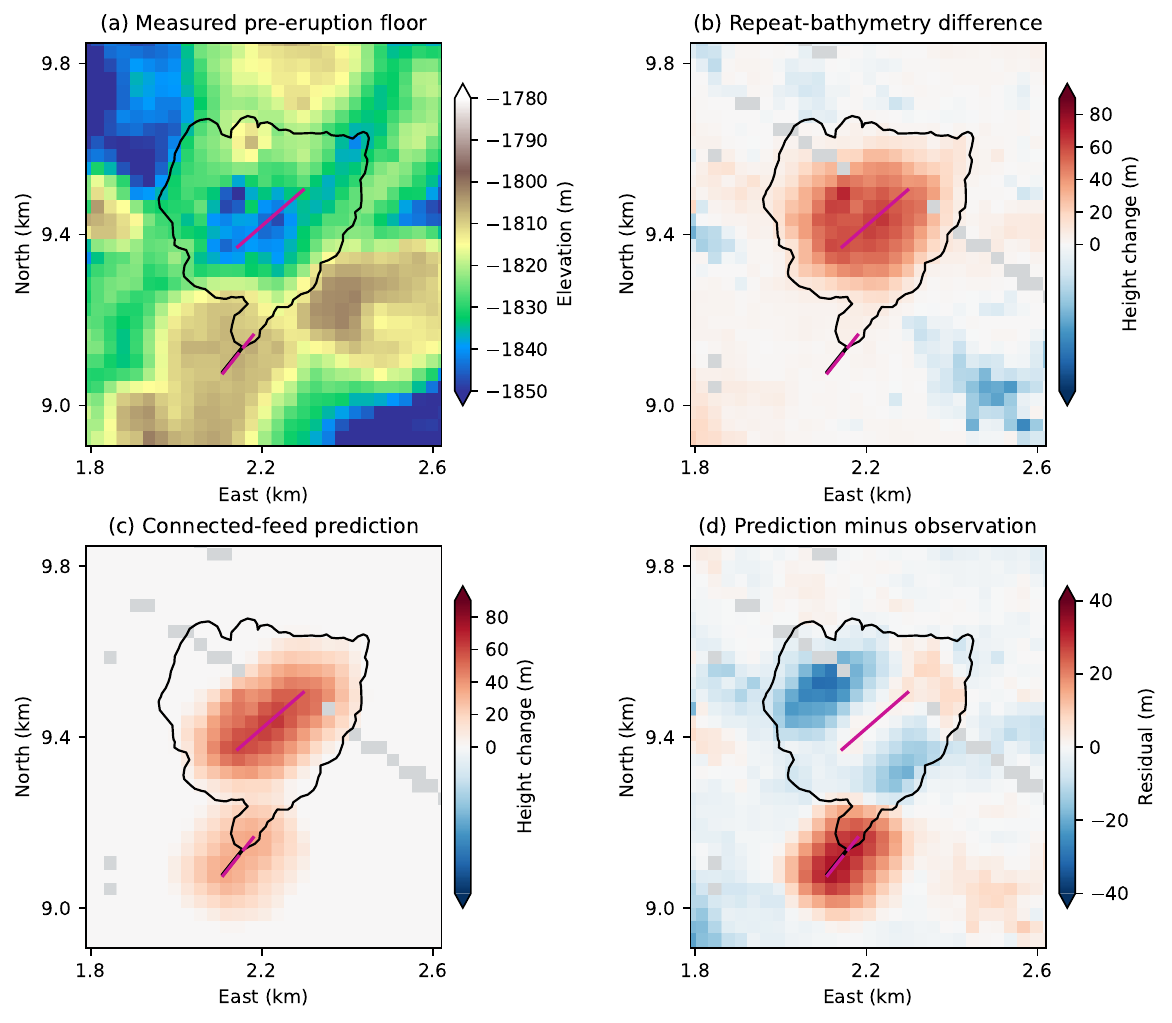}
\caption{Event-conditioned internal-feed comparison at Axial H3. (a) Measured 2013 terrain, mapped fissures (magenta) and lava outline (black). (b) Measured repeat-bathymetric elevation change. (c) Both-fissure forward deposit from the 7.5 m model with 75 s time cap, evaluated on the native 30 m observation support and the center-endpoint registration convention. (d) Predicted minus measured elevation change. Panels (b,c) share the same scale and spatial extent; the residual scale is centered on zero. Gray denotes absent comparison support. Source data: \citealt{axial2013,axial2015,axialoutlines}; derived contributions CC BY-NC-SA 3.0 US.}
\label{fig:actualh3}\end{figure}

The 2015 Axial H3 pillow mound provides an event-conditioned test of internal routing on measured pre-eruption terrain \citep{lesaout2020,clague2017} (Fig.~\ref{fig:actualh3}). The representative both-fissure calculation gives $H=64.08$ m, $V_+=3.775\times10^6$ m$^3$, $D_{10}=371.2$ m and $\mathrm{IoU}_{10}=0.726$, compared with measured 68.42 m, $4.615\times10^6$ m$^3$ and 391.7 m for the first three metrics. Its positive outline volume is underestimated by 18.2\%. The northern-fissure representative gives 66.38 m, $4.587\times10^6$ m$^3$, 405.4 m and $\mathrm{IoU}_{10}=0.860$. Both use a 7.5 m computational grid and the common native 30 m observation support (97.06\% outline coverage), with the same nominal 0.5 m unit radius, 40 m apron and $31^\circ$ contact angle, but different maintained inner-wall temperatures (1350 and 1390 K). Their difference is not a controlled test of fissure number alone. $V_+$ is positive elevation change inside the observed outline, not the prescribed $5\times10^6$ m$^3$ whole-event input (SI Table~\ref{tab:field_30}).

Seven of the 30 tested material/geometry families meet the joint 20\% H/V/D, $\mathrm{IoU}_{10}\geq0.60$ and all physical, map-error, leakage and numerical criteria. With the latter tests unchanged, 10/15/25\% scalar-error bounds admit 2/3/10 families, respectively (SI Table~\ref{tab:allh3}, Fig.~\ref{fig:h3gates}). This is deterministic parameter screening, not a statistical success probability. Locked transfers to F007/F009, distinct mapped regions of the same eruption complex, give substantially lower IoU (0.078 and 0.27--0.28). On earlier comparison supports the mobile radial-skin solution produces only 2.54--4.55 m peaks versus 56.65 m measured at 120 m, with zero IoU at 10 m; the actual-topography Bingham sheet alternatives exceed their thickness validity criterion (SI~\ref{si:fullh3}). The observed H3 shape is consistent with pressure-selected internal emplacement, but neither a unique active-fissure history nor a universally transferable mechanism is established.
\FloatBarrier

\subsection{A favorable receiver can remain magma-starved}
\label{sec:u_repeated}
To bridge isolated emplacement and recurrence, we give the reference receivers twenty 46 h delivery opportunities over 0.1 Myr, each with at most 0.25 million m$^3$. With body-specific water properties, renewed cooling and a common 0.5 MPa bed-head ceiling, the terrestrial direct-placement case admits 0.467 million m$^3$ before reaching 26.1 m gross relief. Each satellite reference admits 5 million m$^3$ to build 91.7 m. With a 1 mm film the higher-pressure Europa and Triton cases retain this coherent growth capability whereas the lower-pressure branches lose formation eligibility (Table~\ref{tab:repeat_growth}a). Low gravity and the ocean-controlled cooling mode can reinforce each other to enhance the efficiency of a volcanic receiver.

The underlying rock controls whether such delivery can occur at all, let alone recur. In 10,080 independent cold-slot combinations, 4,834 pass the relaxing pressure screen and 72 pass the favorable heat screen evaluated at the maximum unloaded source rate. At the actual pressure-limited rates, however, even the largest available-to-required thermal-energy ratio is only about 0.030: no design satisfies pressure, heat, stock and time jointly (SI~\ref{si:path_access}). These are first-fill screening combinations, not 10,080 resolved transient eruptions. Separate cold held-path transients yield zero bed arrival at 128, 256, 512 and 1024 axial cells; the four representative finest-grid fronts reach only 4.36, 4.40, 2.96 and 33.01\% of their respective lids (SI Table~\ref{tab:numericsummary}b).

In the reference mass-compatible hot Europa and conditional Triton sources, porous segregation and rock deformation determine the excess pressure and finite inventory. The initially prepared, subsequently sealed route delivers its first pulse but remains frozen at later opportunities despite pressure recovery. A favorable finite-source branch with 40 yr prior contact, 100 m strike, 0.2 m held slot and large 60--100 km lateral source focusing instead pays for reheating and filling at every subsequent opportunity, separated by 5 kyr. For the hot Europa 100 km source, Fig.~\ref{fig:secular}d shows archived paid and sealed receiver-path states: the paid branch restores a liquid connection, whereas the subsequently sealed branch cannot deliver after the first pulse. In the reference Gaussian receiving calculations, two 100 km Europa sources deliver 5 million m$^3$ while expending 14.39--27.39 km$^3$ of magma-equivalent preparation material. The 60 km Europa and Triton sources deliver 4.529 and 4.608 million m$^3$ (Table~\ref{tab:repeat_growth}b).

In the separate directly mapped hot Europa 100 km central-outlet history, the initial unloaded rate is 5.86 m$^3$ s$^{-1}$ and the initial accessible inventory 3655.5 km$^3$. The preparation debit of 27.39 km$^3$ and old frozen plugs totaling $64.9\times10^6$ m$^3$ accompany $5\times10^6$ m$^3$ of actual bed arrival. At 100 kyr, after the final dormancy, the upper route wall is 278.76 K and the minimum route liquid fraction is zero (SI~\ref{si:recurrence}, Table~\ref{tab:sourcecycles}; Fig.~\ref{fig:secular}a). Such histories assume independent route accessibility and mechanical support; pressure recovery does not provide renewed thermal access for free. The cool Enceladus reference lacks connected dry melt, with negative buoyant basalt contrast in its hot porous-core sensitivity.

\begin{table}[!htbp]\centering\small
\caption{Receiver growth potential and finite source delivery over 0.1 Myr. (a) Prescribed direct placement, body-specific water properties, a 0.5 MPa gauge-head ceiling and a total requested input of $5\times10^6$ m$^3$ across twenty 46 h events. $V_r$ and $H_g$ are admitted coherent volume and gross peak; a dash denotes no coherent accumulation. (b) Separate coupled finite-source histories with an initially prepared sealed route or 40 yr renewed thermal contact before each subsequent event. $V_b$ is volume reaching the bed and $V_p$ is the cumulative magma-equivalent heat debit for renewed access. Catchment radii identify the source configurations. Part (b) uses the reference Gaussian receiving geometry, whereas the mapped growth histories use their own local placement kernel.}
\label{tab:repeat_growth}
\begin{tabular}{@{}lrrrr@{}}
\toprule
\multicolumn{5}{@{}l}{(a) Receiver-limited growth}\\\midrule & \multicolumn{2}{c}{No hot film} & \multicolumn{2}{c}{1 mm hot film}\\\cmidrule(lr){2-3}\cmidrule(l){4-5} Body & $V_r$ ($10^6$ m$^3$) & $H_g$ (m) & $V_r$ ($10^6$ m$^3$) & $H_g$ (m)\\\midrule
Earth & 0.467 & 26.1 & 0.000 & --\\
Europa & 5.000 & 91.7 & 5.000 & 91.7\\
Enceladus & 5.000 & 91.7 & 0.000 & --\\
Triton & 5.000 & 91.7 & 5.000 & 91.7\\
\bottomrule
\end{tabular}
\par\medskip
\begin{tabular}{@{}lrrr@{}}
\toprule
\multicolumn{4}{@{}l}{(b) Finite-source access}\\\midrule & \multicolumn{2}{c}{$V_b$ ($10^6$ m$^3$)} & \\ \cmidrule(lr){2-3} Source & Sealed & Reheated & $V_p$ (km$^3$)\\\midrule
Europa, 60 km & 0.250 & 4.529 & 27.39\\
Europa, 100 km & 0.250 & 5.000 & 27.39\\
Early-hot Europa, 100 km & 0.250 & 5.000 & 14.39\\
Triton, 60 km & 0.235 & 4.608 & 24.27\\
\bottomrule
\end{tabular}
\end{table}

This combination distinguishes icy-world growth from a direct scaling of terrestrial eruption morphology. An especially low-gravity bed, such as the adopted Enceladus column, may be mechanically efficient at retaining and accumulating lava while the interior supplies little silicate magma. A high-pressure bed, such as Europa's, can favor rapid shell competence while a cold thick rocky lid expends the source enthalpy needed for its repeated access. Thus the efficiency of edifice construction and the frequency of silicate eruptions are regulated by different parts of the connected source--path--receiver system.
\FloatBarrier

\section{Geological accumulation makes relief a non-unique measure of interior activity}
\label{sec:u_spatial}
\subsection{From local delivery to geological-time relief}
\label{sec:growth_results}
The coupled placement and foundation response (Eqs.~\eqref{eq:u_map}--\eqref{eq:u_plate}) separate the volume available for construction from the geometry that it builds. The position and timing of each admitted coherent pulse change the load and the inlet head for subsequent events.

In the source-coupled Europa direct-placement histories, successive eruptions at centralized outlets build 32.16 m net peak at 0.1 Myr. Aligning the successive outlets builds 6.46 m from exactly the same 5 million m$^3$ retained lava and elapsed time; maximum receiving head falls from 73.5 to 19.0 kPa. Annular projection of those same maps yields 26.32 and 3.40 m as azimuthal features are averaged (Fig.~\ref{fig:inverse}a,b). Therefore even a common physical delivery history can produce substantially different final edifices and future emplacement head through its spatial distribution.

\begin{figure}[!htbp]\centering
\includegraphics[width=\textwidth,height=.55\textheight,keepaspectratio]{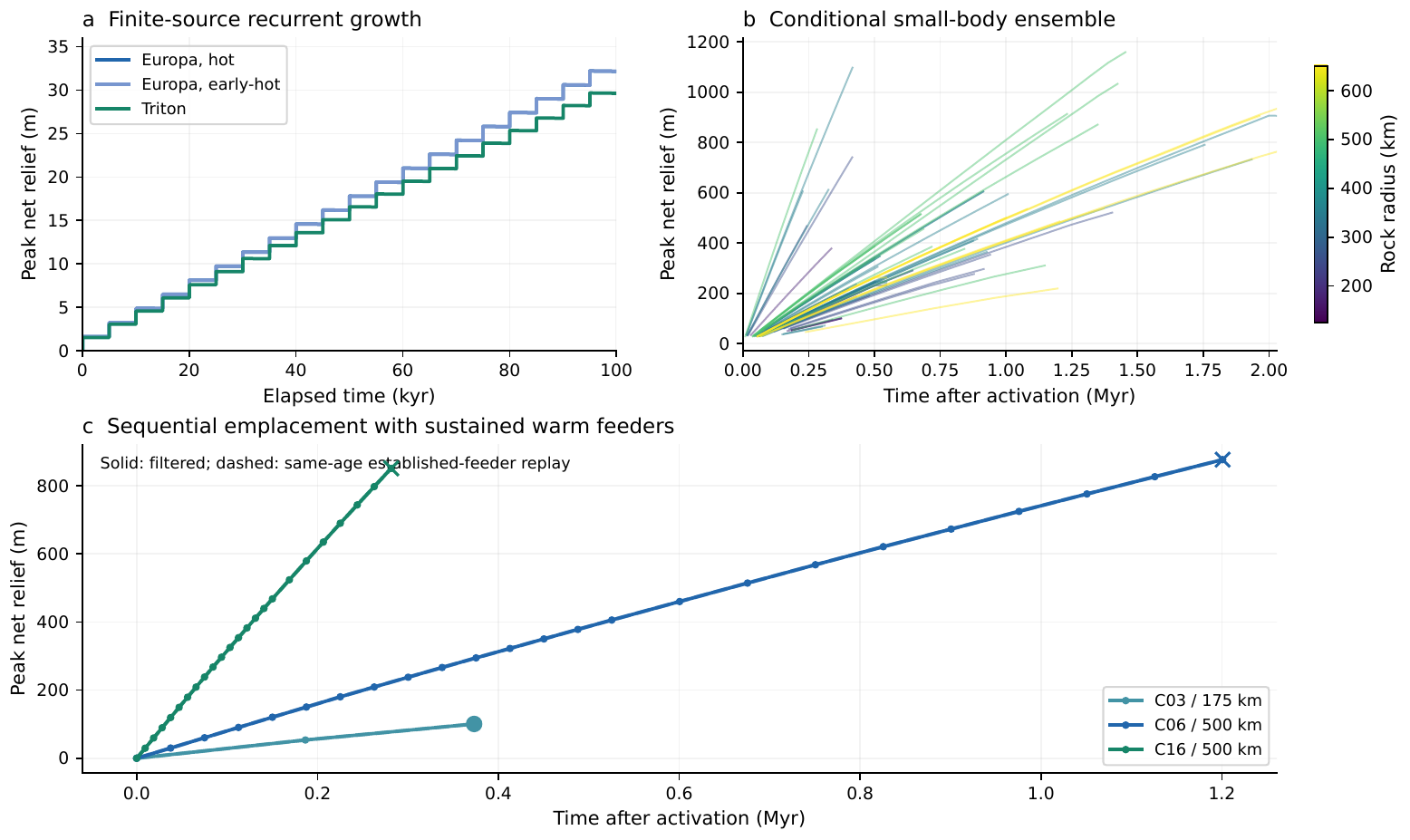}\par\medskip
\includegraphics[width=\textwidth,height=.22\textheight,keepaspectratio]{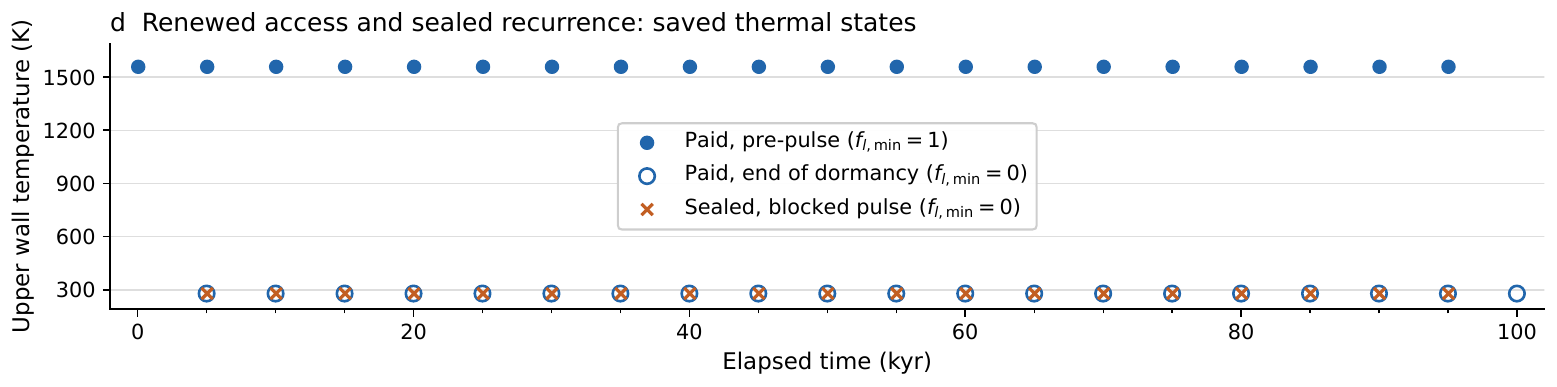}
\caption{Growth histories from recurrent delivery to geological-time accumulation. (a) Source-coupled net relief at centralized outlets over 0.1 Myr. (b) Individual supported established-feeder histories; color gives rocky-body radius. (c) Three sequential emplacement histories at 720 rings (solid) and established-feeder replays at the same ages (dashed); circles mark supported final states and crosses mark foundation/domain stops. Panels (b,c) are conditional generic small-body scenarios with sustained warm feeders, not continuations of the actual-column histories in (a). (d) Archived upper route-wall temperature and minimum route liquid fraction in the paired hot Europa 100 km paid and sealed Gaussian-receiver runs. Points are recorded pre-pulse, post-dormancy or blocked-pulse states on the 5 kyr opportunity clock; the paid case includes 40 yr preparation before each renewed pulse. The first prepared pulse is shared; subsequent sealed pulses are blocked. No interpolation of cooling or reheating between saved states is implied.}
\label{fig:secular}\end{figure}

For longer lived, larger edifice histories, a spherical load calculation follows the same sequence of supply, local emplacement and substrate response over the supported interval. The established-feeder low-gravity histories show 19--316 m net peaks at 0.1 Myr, 189--810 m at 1 Myr, and 755--924 m at 2 Myr within their supported surviving cohorts (Fig.~\ref{fig:secular}b). In three specific source histories on 175/500 km rocky bodies ($g=0.161$--0.461 m s$^{-2}$), sequential local formation, head, transit and burial screens select the retained increments before updating the spherical load. At 2 MPa head, 2 m inflation radius, 1000 W m$^{-2}$ K$^{-1}$ external transfer and a maintained 1400 K internal wall, the supported histories attain 19.08 km$^3$/101 m at 0.373 Myr, 199.86 km$^3$/876 m at 1.201 Myr and 187.80 km$^3$/851 m at 0.281 Myr (Fig.~\ref{fig:secular}c). These conditional warm connected routes permit nearly kilometre-scale relief on million-year timescales. At a smaller 0.5 m radius and 1390 K internal wall under 2 MPa, the corresponding formation/transit control prevents coarse-scale coherent accumulation. The geological growth ranges are thus conditional on a physically compatible local emplacement mechanism (SI~\ref{si:crossscale}).

\subsection{Equal-height edifices can contain very different material inventories}
\label{sec:inverse_results}
The relation between height and material becomes particularly ambiguous at geological age. Holding retained lava at 50 km$^3$ and age at 0.28942 Myr, the supported joint vent, dispersion, elastic thickness and Maxwell-time matrix spans about 10--1143 m net peak in the Europa environment and 5--1146 m in Enceladus. For the compact central versus aligned scenarios, direct Europa peaks fall from approximately 877 to 182 m at equal material. The independent fixed-source spherical comparison also gives 230 m nominal versus 67.2 m with broader placement, or 178.4 m with a thinner effective elastic shell.

\begin{figure}[!htbp]\centering\includegraphics[width=\textwidth,height=.72\textheight,keepaspectratio]{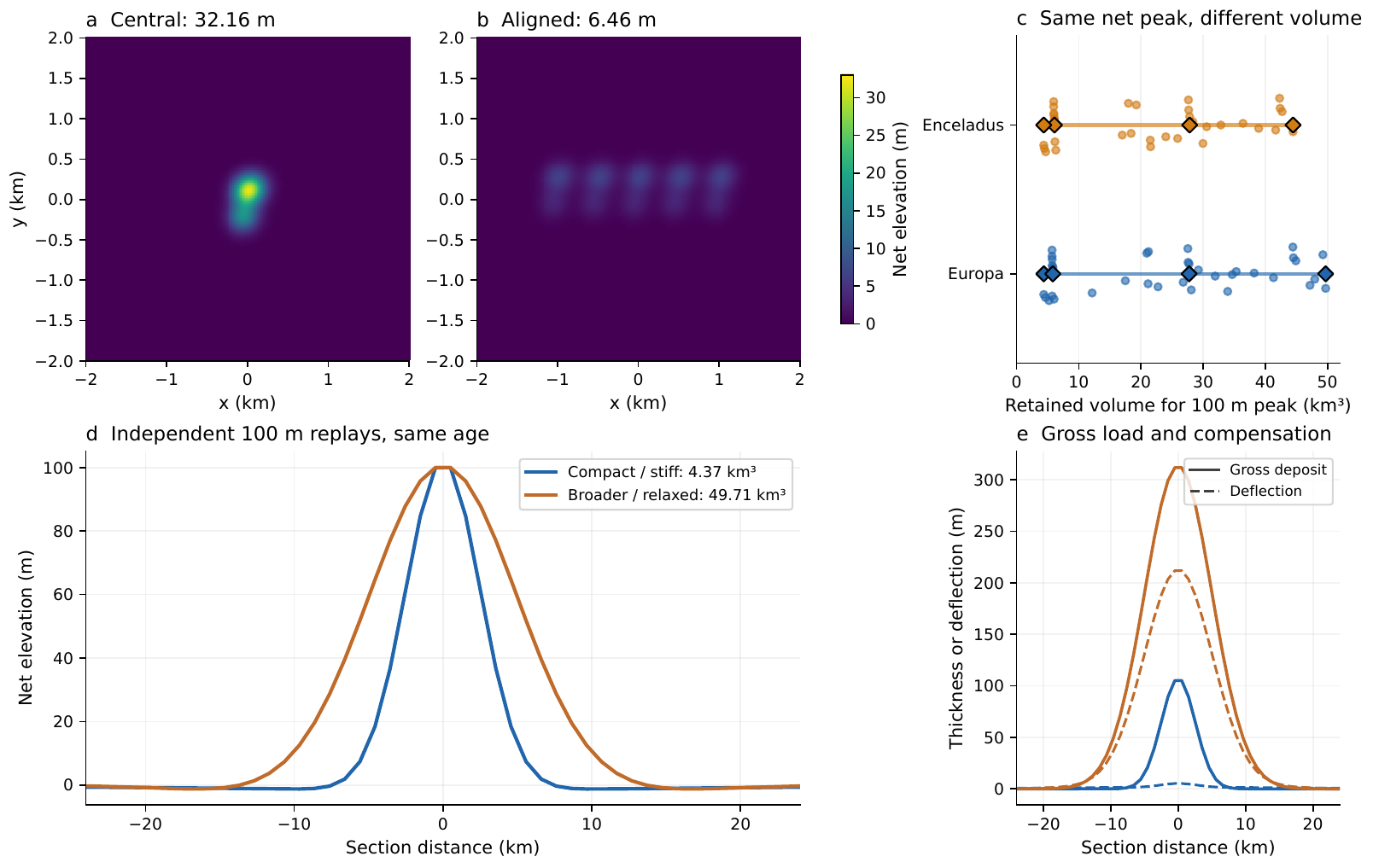}
\caption{Non-unique volcanic relief under icy oceans. (a,b) Modeled 0.1 Myr source-connected Europa maps, both retaining $5\times10^6$ m$^3$, central and aligned outlets. (c) Retained volume implied by a 100 m net peak for supported 0.28942 Myr fixed-placement and foundation endmembers; diamonds mark independently rerun forward mapped load histories. (d) Sections of the compact/stiff and broader/relaxed Europa extremes after rerunning the full time/volume progression. (e) Gross deposit thickness (solid) and downward compensation (dashed) along the same sections, with colors as in (d). The retained material, geometry and age are known within these controlled comparisons.}
\label{fig:inverse}\end{figure}

We reverse the height comparison at that same geological age. Within the supported linear-foundation region each fixed geometry's net displacement and deposit scale with its input; downscaling each event's volume to obtain a 100 m net peak gives a family of different retained volumes. We re-integrate the full mapped load history and substrate response for representative members. Europa cases achieving the same peak need 4.37--49.7 km$^3$ of lava (a factor of 11.4); the corresponding Enceladus range is 4.36--44.5 km$^3$. In the Europa extreme replays, the compact, stiff reference has 105 m gross height and 5 m downward compensation at its peak, whereas the more dispersed, relaxed case has 312 m gross height and 212 m downward compensation. Their net areas above 10 m differ from about 91 to 326 km$^2$ (Fig.~\ref{fig:inverse}c--e). This is a forward, fixed-history comparison with stipulated retention within the linear-foundation domain, not a verified accessible magma inventory, planetary probability distribution or inversion of measured gravity. The independent source-connected and local admission calculations determine how much material can be delivered in their own physical settings.

\FloatBarrier

\section{Discussion}
\label{sec:discussion}
\subsection{When can a terrestrial construction mechanism transfer to an ocean world?}
\label{sec:discuss_transfer}
Two different roles of gravity and ocean state underlie these results. Small submerged weight slows lateral sheet spreading and lowers the pressure cost of gaining elevation inside a cooled edifice. At a given pipe gradient, the ratio of horizontal to vertical hydraulic cost then rises, so preferential deposition at higher accessible sites can reinforce compact construction. This mechanical advantage remains when the thermal mode and material properties are held fixed. Separately, absolute ocean pressure affects water heat transfer, and hence whether a sufficiently competent shell can form before each increment is added. Enceladus illustrates why one cannot infer emplacement mode from gravity alone: although the reference bed has the smallest submerged weight, its shallower, lower-pressure water does not pass the same coherent gate as Europa or conditional Triton across the identified resistance window. Nor is the pure-water critical pressure itself the morphological threshold; the controlling heat-transfer coefficient, inflation time and available core vary continuously with the adopted boundary state.

The Axial H3 comparison tests a physical mechanism at a terrestrial site where the initial terrain and source linework are observed. The imposed event volume and duration are not independently predicted, and both mapped and restricted active-source hypotheses fit within the selected tolerances. The localized residuals (especially the overprediction near the southern fissure in Fig.~\ref{fig:actualh3}d) and the failed locked transfers show that a common inlet solution and fissure geometry alone do not recover the time-dependent activation and partition of individual sources. The 46 h comparison therefore constrains local emplacement, not geological recurrence, planetary source rates or foundation response. Those are treated by their separate families of calculations. This is particularly important for the ice-covered worlds, where neither the effective resistance nor the near-vent flow conditions at basalt surfaces have been measured. The pure-water endmember and the finite thermal-resistance, salinity and renewal sensitivities bracket possible regimes rather than fixing an actual ocean boundary law. Intact-shell cracking, sustained liquid access and burial strength remain necessary qualifications of successive coherent emplacement. Further, direct liquid contact is required; a high-pressure ice or slush layer between rock and water changes the physical problem (SI~\ref{si:u_structure}).

\subsection{Magma delivery versus receiver efficiency}
\label{sec:discuss_supply}
The conditions favorable to retaining lava in a cooled edifice do not ensure the required supply. Weak buoyancy can limit segregation pressure and flow in the rocky interior, while the cold lid can exhaust the enthalpy of a transient filling front. A pressure-recharged but frozen conduit is not a renewed flowing conduit. The conditional successful histories impose accessible focusing geometries and explicitly purchase heat and renewed volume; they do not generate those paths from cold rock or establish their existence at present-day Europa or Triton. The large preparation debit relative to arrival (Fig.~\ref{fig:secular}d; Table~\ref{tab:repeat_growth}b) shows why delivery rate and frequency cannot be assigned from seafloor growth efficiency alone. The reference low-temperature Enceladus rock contains no eligible connected dry melt, even though the prescribed receiver has a large mechanical capacity. These distinctions complement the planet-specific questions of interior melting, ascent and fracture access \citep{behounkova2021,bland2022,green2025}; they address what happens to admitted material rather than infer eruptions merely from favorable seafloor mechanics.

The long-term generic small-body histories isolate the effect of sustained feeding with local formation, transit and support constraints. Their warm connected feeders and prescribed activity windows differ from the finite satellite-source histories: the nearly kilometre-scale states do not imply that a currently modeled Europa feeder reaches the same relief given more time. Even within a stipulated history, the growth interval is limited by foundation support, aperture and load. Finer spherical replays can reach the domain limit earlier than coarse ones, whereas broad height/width ordering is better resolved than narrow-footprint slopes (SI~\ref{si:u_numerics}). A finite supported prefix therefore is not a prediction of the lifetime of a volcano.

\subsection{Interpreting volcanic relief and ocean--rock exchange}
\label{sec:discuss_relief}
The geometric and foundation effects must also enter interpretation of future geophysical measurements. The effective occupied area mediates the height response already at the single-pulse scale: less supply can reduce spreading and leave the peak almost unchanged. On geological timescales the lateral positions of successive outlets and the compensating load response introduce a further degeneracy. Axisymmetric averaging is most appropriate for loads that are broadly distributed in azimuth; for concentrated or aligned outlets it can significantly understate the local peak at identical retained material and age. Gravity responds to the distribution of excess mass and its compensation, not just the highest topography; potential contributions of Europa's seafloor already show dependence on wavelength and effective lithosphere \citep{dombard2019,koh2022}. The same-age, same-height comparisons illustrate why broader load footprint, density/interface structure and foundation support must be constrained before interpreting indirect seafloor observations. They are non-uniqueness demonstrations rather than predicted gravity signals. Old relief may also persist after its source connection ceases, making it unsafe to equate a substantial volcanic landform with contemporary activity.

Volcanic construction further determines the geometry and timing of fresh-rock and heat input into the ocean, in addition to hydrothermal circulation through existing rock. Relief, heterogeneous seabed heating and gravity-dependent hydrothermal flow can influence the distribution of water--rock exchange \citep{blackmanrelief2024,choblet2017,bouffard2025,fisher2024,blackman2026}. In the modeled central Europa source-connected example, the magma arriving at the bed carries $2.71\times10^{16}$ J above the cold reference over 0.1 Myr, about $4.7\times10^{-6}$ of the energy above that reference in the extracted source magma. The ratio describes the partition of extracted magmatic enthalpy among rock accommodation, route preparation and bed export, not the planet's total thermal flux. In the modeled receiver that arriving heat subsequently passes to the renewed water. The equal-height replays also have very different deposit footprints and compensated volumes. Thus the actual material delivery, surface area and timing of fresh emplacement, rather than peak relief alone, determine the magmatic input available for long-term ocean--rock exchange. The resulting exchange itself depends on ocean composition, currents and rock permeability and is not calculated as an independent hydrothermal prediction here.

\section{Conclusions}
\label{sec:conclusions}
Icy-world seafloor volcanoes can grow through different ocean-pressure-dependent emplacement regimes, with weak gravity favoring compact construction but simultaneously restricting the access of interior melt. Geological histories show that pressure-selected internal feeding and cold-path supply limits select the retained material, while outlet geography and foundation compensation can change its visible peak by large factors. Even for the same age, an icy-world edifice's height can correspond to more than an order-of-magnitude range of volcanic material. Thus the large-scale form of a rock-floor volcano beneath ice is a cumulative expression of ocean conditions, source accessibility and load history, rather than a direct measure of the strength of interior magmatism.

\FloatBarrier
\section*{Data and code availability}
The data and code underlying this article are archived on Zenodo at \href{https://doi.org/10.5281/zenodo.24525150}{doi:\nolinkurl{10.5281/zenodo.24525150}} \citep{hestaphin2026bdata}. The article-specific archive contains the derived measurement fields, model designs, source and result records (including failed and stopped branches), thermal and mechanical comparisons, geological replays, numerical checks and figure code. Its claim-to-evidence index, versioned case selectors and checksums link main and supplementary results to the archived files. Axial bathymetry and outlines are attributed to the original data providers \citep{axial2013,axial2015,axialoutlines}; derived measurement contributions retain CC BY-NC-SA 3.0 US. All marine data retain their respective licenses and the source links in the data provenance records.

\FloatBarrier
\bibliographystyle{plainnat}
\bibliography{references,new_refs}
\clearpage
\appendix
\renewcommand{\thesection}{S\arabic{section}}
\renewcommand{\theHsection}{supp.\arabic{section}}
\setcounter{figure}{0}\renewcommand{\thefigure}{S\arabic{figure}}\renewcommand{\theHfigure}{supp.\arabic{figure}}
\setcounter{table}{0}\renewcommand{\thetable}{S\arabic{table}}\renewcommand{\theHtable}{supp.\arabic{table}}
\setcounter{equation}{0}\renewcommand{\theequation}{S\arabic{equation}}\renewcommand{\theHequation}{supp.\arabic{equation}}
\section*{Supplementary Information}
The supplementary methods follow the physical sequence from ocean environment and local emplacement to source delivery, geological shape and measured-terrain comparison. Table~\ref{tab:families} identifies the model families. Actual source-connected histories transmit bed-arriving material and enthalpy through the common source--path--receiver ledger. Matched local controls, fixed-volume spatial experiments and established-feeder references have independently prescribed inputs. The article-specific reproducibility archive is available on Zenodo at \href{https://doi.org/10.5281/zenodo.24525150}{doi:\nolinkurl{10.5281/zenodo.24525150}} \citep{hestaphin2026bdata}; it retains full case-level records, including stopped and out-of-domain branches, and a claim-to-file index.

\section{Planetary structure, ocean pressure and physical eligibility}
\label{si:u_structure}
\begin{table}[H]\centering\footnotesize
\caption{Model-family register. Supply and the state passed across model interfaces distinguish matched controls from actual source-connected emplacement. Exact input/output and code versions are indexed in the accompanying reproducibility files.}
\label{tab:families}\begin{tabularx}{\textwidth}{@{}p{.19\textwidth}XX@{}}\toprule
Family & Physical setting and supply & State, endpoint and interpretation\\\midrule
LOCAL-G & Matched gravity, $T_w=270$ K, $\rho_w=1050$; 46 h prescribed C/F/E, I/R cooling at 1400 K & Mobile and frozen material, 90 d late peak and $r_{90}$; supplied volume rather than a satellite source\\
RECEIVER-P (reference) & Matched mechanical $g$, Robin/Stefan narrow-phase thermal and coherent-unit controls & Competent/solid depths, formation, burial and finite pipe head; 1400 K reference\\
RECEIVER-P (actual) & Actual-column absolute pressure or fixed-$g$ factorial; specified film/renewal; 170 K basalt phase interval & Competent shell, liquid core or open-layer branch; coherent admitted material and water energy\\
SOURCE-COUPLED & Dated, mass/moment-closed columns, finite hot or cold stock, actual path and pressure & Actual bed arrival and enthalpy, frozen plugs, preparation, pressure and recurrence on common clock\\
GEO-MAPPED & Actual or separately fixed retained volume, directly mapped or azimuthally averaged & Gross thickness, moving foundation, net relief; fixed 50 km$^3$ distinct from actual $5\times10^6$ m$^3$ histories\\
LEGACY-CAP & 85--650 km rocky radius, stipulated established feeder, 30/365 d bursts & Conditional spherical-cap net morphology, sequential admission and valid time prefixes\\
EARTH-H3 & Measured prebed, mapped lines, 46 h and $5\times10^6$ m$^3$ proxies; room for different feeder hypotheses & Observed area comparison, physical gates, refinement and locked within-eruption transfer\\\bottomrule
\end{tabularx}\end{table}
Hydrostatic spherical integration uses $\dd M/\dd r=4\pi r^2\rho$, $g(r)=GM(r)/r^2$ and $\dd P/\dd r=-\rho g(r)$. The radii and enclosed masses follow the JPL satellite measurements \citep{jpl2026}; reference layer thicknesses and cold temperatures follow the interior models \citep{vanceinterior2018,park2024,gaeman2012}. Water density and phase eligibility are calculated using IAPWS-95 and the water melting curves \citep{iapws2018,iapwsmelt}. For high-pressure ice III/V/VI the compressible density $\rho_0(1+4P/K_0)^{1/4}$ uses $\rho_0=1140/1200/1270$ kg m$^{-3}$ and $K_0=12/13/14.05$ GPa \citep{bezacier2014,journaux2020}. Mass and available normalized moment constrain bulk rock density. Europa's two-layer rocky interior and 127--129 km aqueous shell match the adopted moment constraint, giving absolute bed pressures of 177.9--183.8 MPa. The Enceladus column's effective porous bulk rock density is about 2323 kg m$^{-3}$; its dry-melt sensitivity has different buoyancy from a dense silicate interior. Triton's liquid configuration is conditional on ocean persistence. The illustrative Ganymede, Callisto and historical Titan high-pressure-ice columns place solid ice between liquid and rock; the alternative Titan slush configuration follows the recent dissipation interpretation \citep{petricca2025}.

Ice Ih has reference density 920 kg m$^{-3}$. Liquid temperature interpolates from just above melting at the upper boundary to the lower reference temperature; the minimum liquid melting margin is tested through the profile. For a uniform radial layer $r_1<r<r_2$, the mass and polar moment are $4\pi\rho(r_2^3-r_1^3)/3$ and $8\pi\rho(r_2^5-r_1^5)/15$. The variable-density water/ice profiles are integrated numerically. The two-layer rock for Europa fits the adopted mass and normalized moment at the reference core radius. Ganymede uses the FeS-bearing core endmember 7203 kg m$^{-3}$ and a fitted common high-pressure-ice density factor. Callisto and historical Titan alternatives allow a central-region density fit; the homogeneous variant reports its actual moment. The moment audit in Table~\ref{tab:u_structaudit} distinguishes the shallow geometry comparison from the fitted Europa columns. Thermal eligibility for connected silicate melt is evaluated separately in SI~\ref{si:u_path}.

\begin{table}[H]\centering\small
\caption{SOURCE-COUPLED and RECEIVER-P: mass-closed planetary reference structures. $I/D/J$ denote ice Ih, liquid and high-pressure ice/slush thicknesses. Actual-column emplacement calculations use the direct-contact reference columns.}
\label{tab:worlds}\begin{tabularx}{\textwidth}{@{}lrrrrX@{}}\toprule
Body&$I/D/J$ (km)&Rock $R$ (km)&$g_b$ (m s$^{-2}$)&$P_b$ (MPa)&Interface\\\midrule
\UPlanetRows
\bottomrule\end{tabularx}\end{table}

\begin{table}[H]\centering\footnotesize
\caption{SOURCE-COUPLED column audit: effective bulk layer densities (kg m$^{-3}$), mass-normalized moment $C_I/MR^2$ and pure-water minimum melting margin. All structures are mass-closed. A dash denotes no specified target, layer or liquid margin.}
\label{tab:u_structaudit}\begin{tabularx}{\textwidth}{@{}lrrrrrrX@{}}\toprule
Column&$\bar\rho_r$&$\rho_r$&$\rho_{\rm inner}$&Moment&Target&Margin (K)&Interface\\\midrule
\UStructureRows
\bottomrule\end{tabularx}\end{table}

\subsection{Absolute ocean pressure and submerged weight}
The matched local gravity-only controls use 9.810/1.384/0.128 m s$^{-2}$ at the terrestrial, shallow Europa and Enceladus anchors. The independent reference water columns give $(P_i,\Delta P_w,P_b)$ in MPa of $(0,18.201,18.201)$, $(18.238,83.628,101.867)$ and $(2.877,3.448,6.325)$, respectively; corresponding basal $T_w$ is 275/273.43/273.01 K and $\rho_w$ is 1008.84/1045.97/1002.98 kg m$^{-3}$. The 15+60 km shallow Europa geometry has a separately recomputed pressure of 101.857 MPa with the newer column algorithm, and $C_I/MR^2=0.3750$ rather than the adopted 0.3460. The moment-fitted Europa reference instead uses $g_b=1.440$ m s$^{-2}$ and $P_b=177.875$--183.826 MPa. The actual-column thermal and common-source calculations use body-specific $g_b$, temperature, density and pressure; matched local experiments independently prescribe the same water state across the three gravities.

The absolute load $P_b=P_i+\Delta P_w$ enters water thermodynamics; the relative elevation head is $B_lH$, where $B_l=(\rho_l-\rho_w)g$. At fixed water-column increment, an ice roof shifts a pure-water heating path across the critical-pressure threshold exactly when $\Delta P_w<P_{\rm crit}\leq\Delta P_w+P_i$, with $P_{\rm crit}=22.064$ MPa. The shallow Europa path is already above this threshold with its roof removed, whereas the Enceladus and terrestrial references remain below it. Pressure-dependent transport properties, rather than the threshold alone, control cooling (SI~\ref{si:u_water}). The independent 48-column reference screen yielded 39 liquid-path comparisons and 21 within the older $P\leq150$ MPa material domain. The actual-column basalt interval in Eq.~\ref{eq:u_Benth} is a pressure-dependent constitutive endmember evaluated through the deeper reference pressures. The full radial profiles, phase-screened variants and thermal histories are indexed in SI~\ref{si:u_numerics}.

\FloatBarrier

\section{Local emplacement, finite supply and coherent aggregation}
\label{si:sheets}
\subsection{Bingham sheet and conservative cooling}
The yielded mobile thickness and depth-integrated flux are defined in Eq.~\eqref{eq:u_sheet} in the main text.
The reference basalt has $\rho_l=2800$ kg m$^{-3}$, $\mu_p=10^4$ Pa s and $\tau_y=20$ Pa. Submerged weight enters through $B_l=(\rho_l-\rho_w)g$.
LOCAL-G uses a rigid axisymmetric domain of radius 4 km and a tapered 200 m source disk. Equation~\ref{eq:u_sheet} is solved by a conservative nonlinear backward-Euler finite-volume scheme with exact annular areas and piecewise analytic face derivatives. With solid thickness $s$ and mobile thickness $h$, $Z=h+s$ and the source $q_{\rm in}$, the phase-transfer equations are
\[
\partial_t h+\nabla\cdot\mathbf q=q_{\rm in}-f,\qquad \partial_t s=f.
\]
Flux vanishes at zero driving slope. The independent Stefan endmembers retain $T_s=1400$ K, $T_w=270$ K, $\rho_w=1050$ kg m$^{-3}$, $c_p=1200$ J kg$^{-1}$ K$^{-1}$, $L_f=4\times10^5$ J kg$^{-1}$, $\kappa=10^{-6}$ m$^2$ s$^{-1}$ and $s_0=0.01$ m. The coefficient satisfies $\sqrt{\pi}\lambda e^{\lambda^2}\operatorname{erf}(\lambda)=c_p(T_s-T_w)/L_f$. The integrated phase transfer at each step uses
\begin{align*}
\Delta s_I&=\min[h,\sqrt{(s+s_0)^2+4\lambda^2\kappa\Delta t}-(s+s_0)],\\
\Delta s_R&=\min[h,2\lambda^2\kappa\Delta t/(0.10\,\mathrm{m})].
\end{align*}
The equal loss from $h$ conserves lava. These laws isolate gravity from ocean thermodynamics; the finite-enthalpy receiver (SI~\ref{si:u_water}) uses pressure-dependent properties and a separate material interval.

With source duration $t_f=46$ h and constant-reference volume $V_*=5\times10^6$ m$^3$, the comparison time integrals are
\[
V_C(t)=V_*t/t_f,\quad V_F(t)=V_*[1-e^{-t/t_f}],\quad
V_E(t)=V_*(1-e^{-1})t/t_f .
\]
The finite-pressure endmember has $C_r\dot p=-p/R_s$ with $p_0=1$ MPa, $C_rp_0=V_*$ and $R_sC_r=t_f$. Input ends at $t_f$. C and F share the same initial rate; E shares F's total input. For each annulus, $\Delta V[W(r_{j+1/2})-W(r_{j-1/2})]$ with $W=2u-u^2$, $u=\min(1,r^2/a^2)$ supplies the exact increment. The analytic fixed taper $Z_j=Vw_j/A_j$ gives a linear geometric comparison while dynamic spreading changes $A_{\rm eff}=V/H$. The 5 and 2.5 m grids use pre/post-feed time caps 1800/21600 and 900/10800 s. All six core comparisons are evaluated at 90 d after feed.

\begin{table}[H]\centering\small
\caption{Complementary finite-supply metrics for the matched mobile-layer comparisons in Table~\ref{tab:mechanics}a. I is conductive skin, R renewed skin. $V_F=V_E=3.160603\times10^6$ m$^3$; C has $5.0\times10^6$ m$^3$. $A_F/A_C$ is the effective area ratio $(V_F/H_F)/(V_C/H_C)$. Angles use the fixed 100 m slope. All rows are evaluated 90 d after feed.}
\label{tab:finite}
\begin{tabular}{@{}llrrrrr@{}}\toprule
Gravity&Skin&$A_F/A_C$&$\theta_{100,C}$ (deg)&$f_{s,C}$&$H_F/H_E$&$\theta_{100,F}/\theta_{100,E}$\\\midrule
Earth&I&0.678&0.732&1.000&1.0038&1.013\\
Earth&R&0.658&1.050&1.000&0.9983&1.230\\
Europa&I&0.686&1.185&1.000&1.0017&1.017\\
Europa&R&0.668&1.358&1.000&1.0018&1.253\\
Enceladus&I&0.690&2.800&0.783&1.0008&1.011\\
Enceladus&R&0.680&3.085&1.000&1.0039&1.047\\\bottomrule
\end{tabular}\end{table}

\begin{figure}[H]\centering\includegraphics[width=.95\textwidth,height=.59\textheight,keepaspectratio]{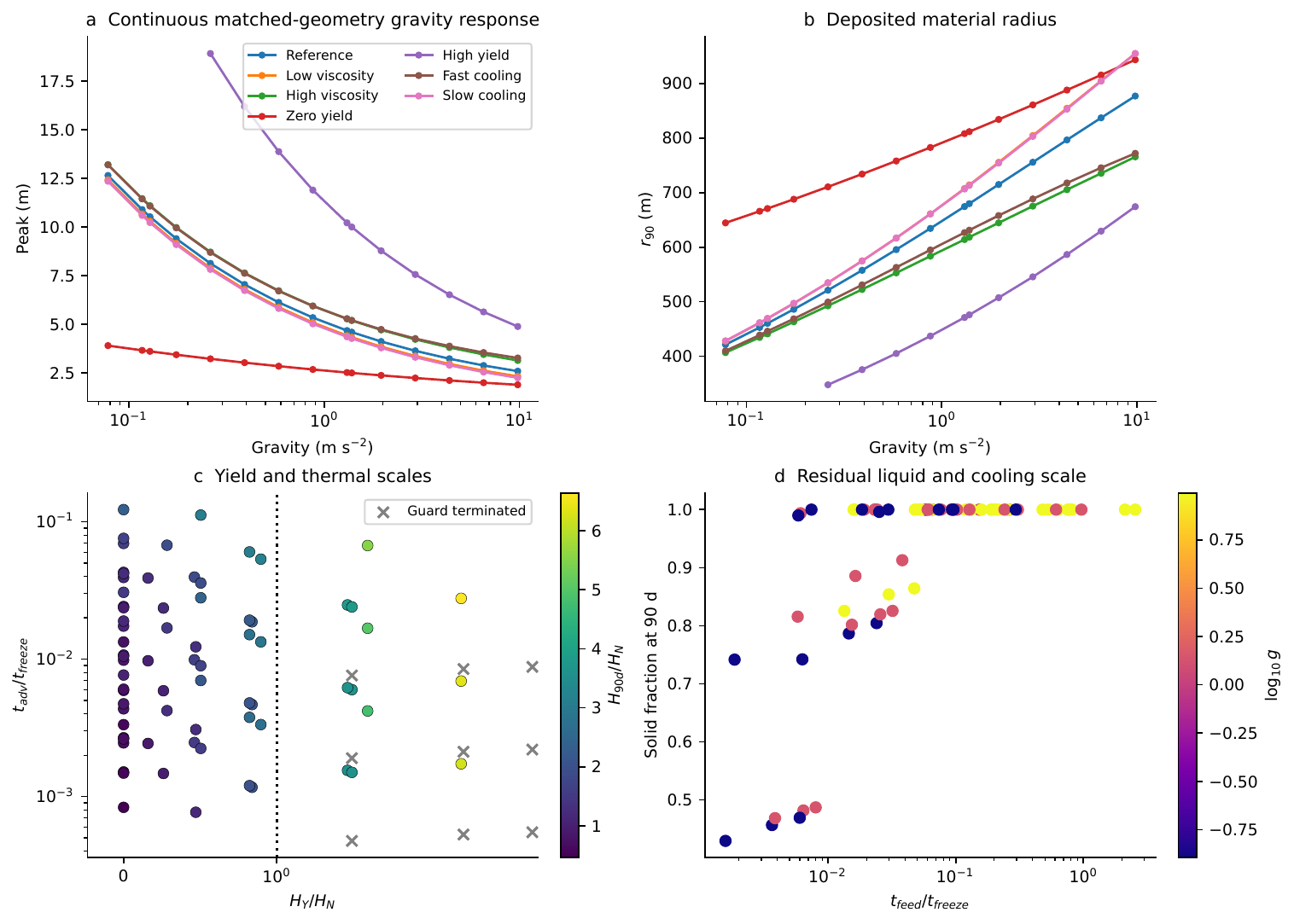}
\caption{LOCAL-G: prescribed 46 h gravity, rheology and independent cooling controls. The supported anchor comparisons use common late checkpoints; terminated cases retain their prefix markers. Normalized peak and solid fraction resolve the relative yield and cooling scales.}
\label{fig:regimes}\end{figure}

For a characteristic fixed-source slope $H/a$ and input $Q$, the Newtonian and yield thickness scales are $H_N=[3\mu_pQ/(2\pi B_l)]^{1/4}$ and $H_Y=(\tau_y a/B_l)^{1/2}$. The Bingham thickness $H_B$ follows from Eq.~\ref{eq:u_sheet} at flux $q_*=Q/(2\pi a)$. Yield scale $H_Y/H_N$, advance/freezing ratio $aH_B/(q_*t_s)$ and feed/freezing ratio $t_f/t_s$, with $t_s=(H_B^2+2s_0H_B)/(4\lambda^2\kappa\chi)$ for thermal multiplier $\chi$, separate the factors determining the supported local shape \citep{griffiths1992,griffiths1993}. The continuous gravity scan covers 0.078--9.81 m s$^{-2}$, and the crossed anchor design $\mu_p=10^3$--$10^5$ Pa s, $\tau_y=0$--200 Pa and $\chi=0.25$--4. Across the 18 jointly supported triplets, peak increases and radius decreases with decreasing gravity (Fig.~\ref{fig:regimes}). The late finite-supply contraction of $A_{\rm eff}$ buffers height in all six pairs. At equal F/E volume, peak ratios are 0.998--1.004 while the renewed-boundary fixed-100 m slope ratios reach 1.23--1.25 for Earth/Europa. Flow-domain and grid qualifications are in SI~\ref{si:u_numerics}.

\subsection{Cooled-unit aggregation and internal supply}
\label{si:aggregate}
\subsubsection{Constitutive properties and inflation/burial limits}
Equation~\eqref{eq:u_receiver} in the main text defines the continuously fed route gauge head and the equal-head, equal-gradient locus. In the actual mapped solution the connected tips have differing lengths, elevations and histories; the shared inlet head allocates admitted flux among them.
The reference aggregate uses a physical active apron and independently specified rock/lava properties. Representative pillow dimensions and the occurrence of larger coherent lobes follow submarine observations \citep{iodp324,noaapillows,lesaout2020}. Table~\ref{tab:aggregate} gives the numerical reference and sensitivities. An individual spherical unit takes $t_p=4a_u/(3j)$ to fill at flux density $j=Q/A_{\rm apron}$. In the aggregate and routed formation operator, a sphere of prescribed inner radius $a_u$ and outer radius $a_u+d_c$ has the Lam\'e capacity
\begin{equation}
p_{\rm sh}=2\sigma_t\frac{(1+d_c/a_u)^3-1}{(1+d_c/a_u)^3+2},
\quad \sigma_t=\min(8.5\ {\rm MPa},K_c/\sqrt{\pi l_f}).
\label{eq:u_shell_inner}
\end{equation}
The capacity comparison is made against $2B_la_uv$ at 32 nonzero inflation fractions $v$; the C++ aggregate additionally requires $d_c(t_p)\geq\max(1\ {\rm mm},d_0)$, where $d_0$ is the initial skin-length scale. Connected feed is supplied through an explicitly parameterized pipe and, for routed cases, its surviving aperture/transit condition. The fixed-outer-radius formation diagram (Eq.~\ref{eq:u_shell_outer}) independently evaluates the stricter $f_l\geq0.4$ core criterion. The separate thermal and geometric idealizations are used with their respective numerical models. A substrate-held, stress-free initial quarter-volume is an initial-support sensitivity. A competent unit retains its thermal and mechanical age; subsequent burial uses
\[
p_{\rm cap}=\min[\sigma_C f_A(2x-x^2),2k_bE_s x^2/\sqrt{3(1-\nu^2)}],
\qquad x=\min(1,d_c/a_u).
\]
The overburden on the older cohort must be less than $p_{\rm cap}$. For elapsed cohort time $t_b$, age is $t_a=\min(t_b,t_p)+\chi_b\max(0,t_b-t_p)$ and solid fraction $1-[\max(0,1-d_s(t_a)/a_u)]^3$. The total local surface is $Z=z_b+h+h_p+h_a$ (mobile, pending inflation and aggregate). Neighbor-pair relaxation transfers identical and opposite volumes downhill until the active pair satisfies the prescribed Coulomb bound to solver tolerance, carrying cohort age and recording the decrease in potential energy. Unsupported burial or excessive feed head stops the coherent prefix; open Bingham sheet flow has its own thin/aspect/Reynolds gates. The formation/thermal closure determines which branch is available (SI~\ref{si:u_water}). The friction angle is an independent contact parameter \citep{usfsfriction,wu2023}.

\begin{table}[H]\centering\small
\caption{RECEIVER-P and EARTH-H3 aggregate inputs and sensitivities. The 1400 K reference and the pressure-dependent actual basalt interval are separate thermal closures.}
\label{tab:aggregate}\begin{tabularx}{\textwidth}{@{}p{.24\textwidth}XX@{}}\toprule
Quantity&Reference&Sensitivity / physical role\\\midrule
Basalt, mobile and pipe&$\rho_l=2800$ kg m$^{-3}$, $\mu_p=10^4$, $\mu_t=100$ Pa s, $\tau=20$ Pa&Distinct mobile and liquid-core transport\\
Thermal&Reference $T_s=1400$ K, $T_c=1023.15$ K, $\kappa=10^{-6}$ m$^2$/s&$c_p=1200$ J kg$^{-1}$ K$^{-1}$, $L_f=4\times10^5$ J kg$^{-1}$; actual interval 170 K (Eq.~\ref{eq:u_Benth}); $\chi=0.25$--4 reference only\\
Unit / internal core&$a_u=0.5$ m, $r_t=0.25a_u$&0.1--1 m radii, 2--16 m larger units; independent aperture\\
Shell&$K_c=1$ MPa$\sqrt{\rm m}$, $l_f=5$ mm&20 mm flaw comparator; independent strength\\
Burial&$E_s=20$ GPa, $\nu=0.25$, $\sigma_C=50$ MPa&20 MPa sensitivity; $f_A=0.25/0.10$, $k_b=0.1$\\
Placement / friction&100 m disk or 295.53 m clipped fissure; $31^\circ$&Apron width 20--80 m, contact angle $25$--$38^\circ$\\
Buried thermal age&$0.1$ times elapsed post-fill time&0.025 alternate burial cooling\\\bottomrule
\end{tabularx}\end{table}

The exact Bingham tube relation, inverted for $G_p$ and per-unit rate $q_p=\pi a_u^2 j$, is
\[
q_p=\frac{\pi r_t^4G_p}{8\mu_t}(1-4X/3+X^4/3),\quad
X=2\tau_t/(r_tG_p),\quad G_p>2\tau_t/r_t .
\]
The gradient $G_p$ is evaluated after the liquid aperture contracts during transit; the internal source is finite and each new path pays elevation, own-load and hydraulic loss (Eq.~\ref{eq:u_receiver}). Quiescent cohorts do not carry a permanently liquid tube. The independent direct-placement design varies contact area, strength, radius, thermal transfer, pressure, source width, buried cooling and fault/pipe geometry. It identifies widened mechanically supported low-gravity intervals. At equal fully admitted material, fixed placement gives equal matched shapes; pressure-selected routed placement gives separate shapes as in Table~\ref{tab:mechanics}b. The previous fixed-property transit limits and alternative separated-root checks are retained as physical constraints in SI~\ref{si:u_water}.

The independent 1400 K reference aggregation comparator uses the flat mapped-line proxy and common water properties over 20 or 10 discrete 46 h opportunities at the same total $5\times10^6$ m$^3$ in 0.1 Myr. At 60 m, a prescribed 0.5 MPa head admits $0.443\times10^6$ m$^3$ and 26.96 m in Earth's stopped prefix, while the matched Europa/Enceladus cases admit $5\times10^6$ m$^3$ and 89.92 m gross; their required maxima are 0.269 and 0.066 MPa. At 2 MPa all three complete with 89.92 m gross relief. The full-input peak comparison at 30/60/120 m is 91.73/89.92/100.18 m, with corresponding $D_{10}$ 394.77/400.53/382.98 m. The distinct actual-pressure full-phase repeats use the independently calculated thermal histories in SI~\ref{si:u_water} and Table~\ref{tab:repeat_growth}a.

\FloatBarrier

\section{Pressure-dependent cooling and ocean thermal feedback}
\label{si:u_water}
\subsection{Finite water heat transfer and phase interval}
The full-phase basalt enthalpy, liquid fraction and pressure-dependent solidus are defined in Eq.~\eqref{eq:u_Benth} in the main text. Reference latent heat is $4\times10^5$ J kg$^{-1}$. The material and crystal-packing limits are given in SI~\ref{si:u_path}.
The liquid-side coefficients are determined from IAPWS thermodynamics and transport, with a bounded standard-composition salinity sensitivity \citep{iapws2018,iapwsviscosity,iapwsthermal,iapwssalt,sharqawy2010,nayar2016}. The film temperature of 400 K defines $\rho_{w,f}$, kinematic viscosity $\nu$ and thermal diffusivity $\alpha$; bulk properties at $T_w$ carry subscript $b$. For characteristic length $D$ and speed $U$, the buoyant density-difference Rayleigh number is $Ra=g[(\rho_{w,b}-\rho_{w,f})/\rho_{w,f}]_+D^3/(\nu\alpha)$, $Pr=\nu/\alpha$, $Re=UD/\nu$. Independent plate and cylinder reference scales \citep{churchillchu1975,churchillbernstein1977} are
\begin{align}
Nu_n&=\left[0.825+\frac{0.387Ra^{1/6}}{(1+(0.492/Pr)^{9/16})^{8/27}}\right]^2,\\
Nu_f&=0.3+\frac{0.62Re^{1/2}Pr^{1/3}}{(1+(0.4/Pr)^{2/3})^{1/4}}
\left[1+(Re/282000)^{5/8}\right]^{4/5}.
\end{align}
Use $h_{\rm liq}=k_{w,f}Nu/D$ for convection or $h_{\rm liq}=2\sqrt{k_{w,b}\rho_{w,b}c_{p,w,b}}/\sqrt{\pi t_{\rm renew}}$ for the independently renewed layer. The hot reference fluid is at 900 K and $h_{\rm eff}^{-1}=h_{\rm liq}^{-1}+\delta_w/k_{\rm hot}$. Tested dimensions $D=0.5$--2 m, external speed 0.001--0.1 m s$^{-1}$, renewal 0.1--100 s, films 0--0.1 m and salt fractions 0/0.035/0.10 bracket boundary sensitivity. The reference transfer archive has 2016 combinations. IAPWS-95 density inversion, 2008 viscosity and 2011 conductivity (without critical enhancement) evaluate cold liquid and hot-fluid states at the same absolute pressure; subcritical heating enthalpy includes the vaporization interval. The standard-composition salt conductivity increment uses G10-15 within its liquid range and salt mixture density/capacity and viscosity bounds. The deep actual-column calculations use pure water. The 140 MPa seawater guideline and the older 150 MPa material reference constrain the shallower sensitivity. Natural and forced correlations give transfer scales; actual near-vent velocity and film thickness are conditional physical inputs.

Two independent finite-volume wall-normal heat calculations use $\rho\partial_t e=\partial_z(k_b\partial_zT)$ and a Robin flux $q=h_{\rm eff}(T_{\rm surf}-T_w)$ at the surface, no flux at the distant wall. The reference solver uses $e=c_p(T-T_s)+L_f f_l$, regularized narrow solidification at 1400 K and $k_b=3.36$ W m$^{-1}$ K$^{-1}$. A logarithmic normal mesh extends to 32 m, with reference near-wall spacing $10^{-5}$ m. Its 180/270/360-cell implicit histories refine spacing, steps and narrow mush interval 2/1/0.5 K over 0.01--$10^{10}$ s. The Newton balance tracks the tiny initial thermal perturbation and changes in enthalpy against boundary heat. The competent isotherm at 1023.15 K is interpolated and bounded by the independently integrated solid-equivalent depth. These thermal histories supply $d_s(t),d_c(t)$ to the reference aggregation operator.

\begin{figure}[H]\centering\includegraphics[width=.98\textwidth,height=.62\textheight,keepaspectratio]{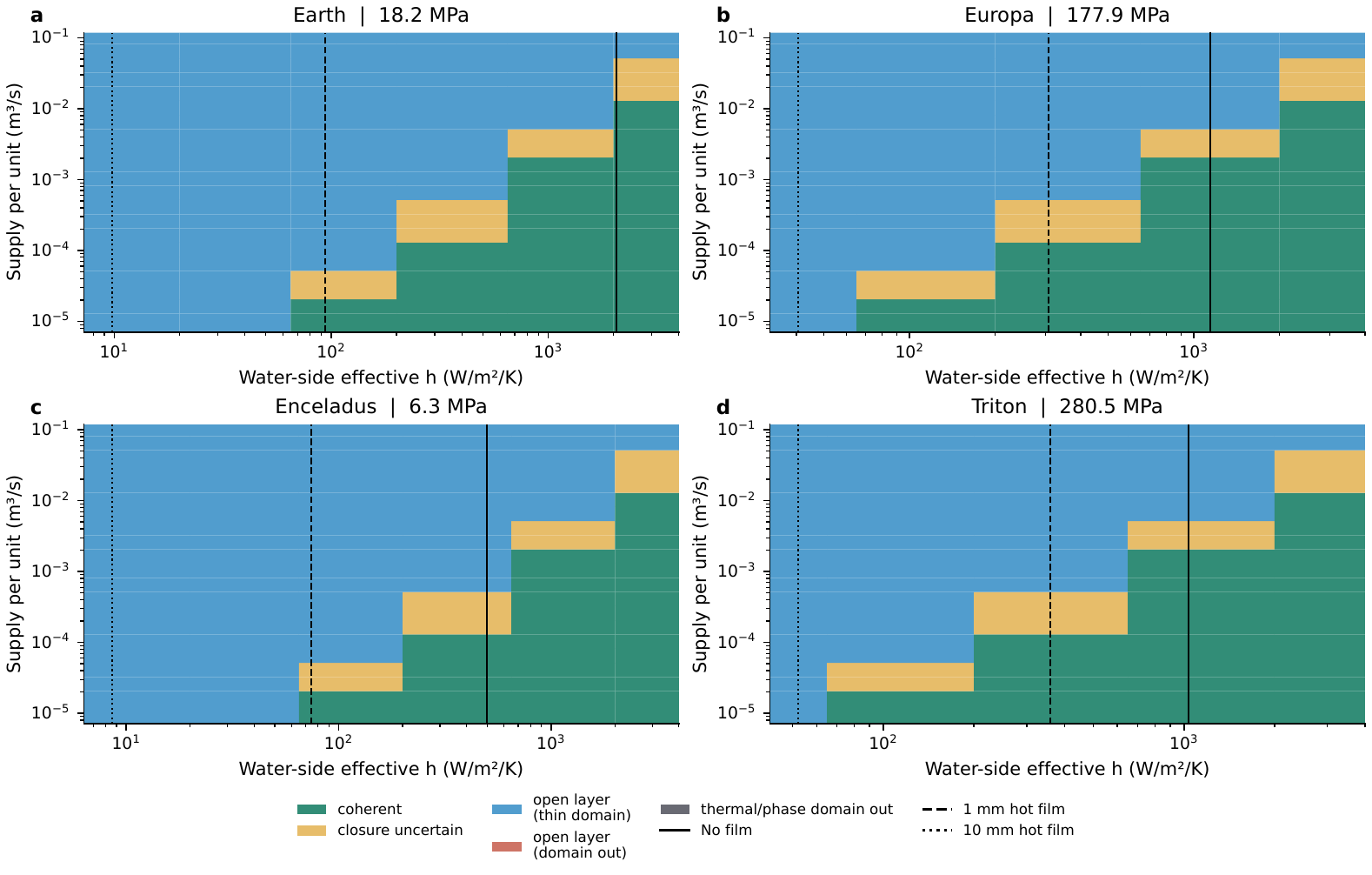}
\caption{RECEIVER-P (actual): rate and effective heat-transfer regime maps at actual Earth, Europa, Enceladus and conditional Triton pressures. Unit radius 0.5 m, open spreading span 50 m. The coherent branch requires shell capacity and remaining liquid core. Vertical lines indicate separately calculated natural-convection effective coefficients.}
\label{fig:waterphase}\end{figure}

\begin{figure}[H]\centering\includegraphics[width=\textwidth]{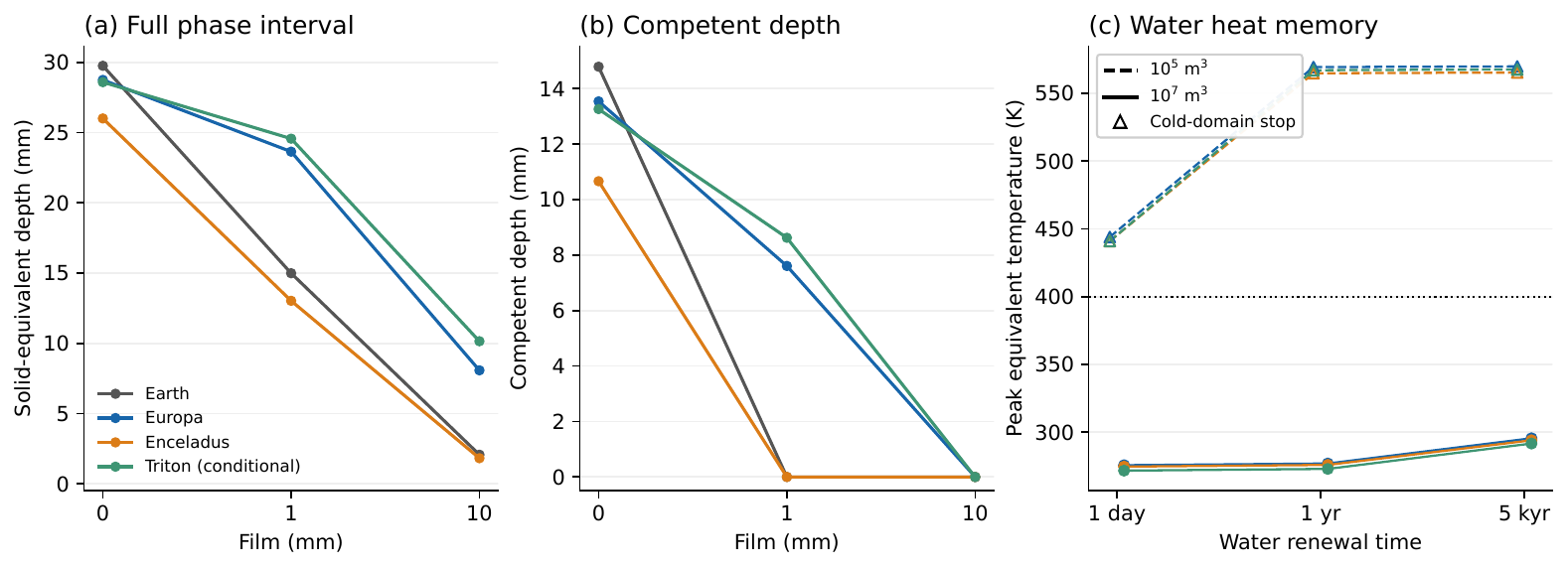}
\caption{RECEIVER-P (actual), original full-phase and water-heat outputs. (a,b) Independently resolved 170 K interval, 384 normal cells, depths at 300 s after liquidus-initial cooling, with the actual-column water state. (c) Prescribed bed arrival, zero film, 5 kyr event spacing, 20 opportunities, both mixed-water volumes. Open triangles indicate cold-water domain stop, with equivalent stored-energy temperature rather than an extrapolated liquid temperature. Colors identify the same planetary columns.}
\label{fig:phase_memory}\end{figure}

The actual-column phase solver uses the same Robin boundary but starts at the pressure-dependent liquidus of Eq.~\ref{eq:u_Benth}, with $k_b=3.2$ W m$^{-1}$ K$^{-1}$ and crystallization over 170 K. Its 192/384/768-cell solutions retain the actual competent and solid depths separately (Fig.~\ref{fig:phase_memory}a,b). At 300 s a 1 mm film gives solid-equivalent depths of 15.0/23.6/13.0/24.6 mm in Earth/Europa/Enceladus/Triton order, but competent depths of 0/7.61/0/8.62 mm. Independent finite-rate aggregate controls use the resulting thermal histories. In the nominal full-interval 1 m radius local comparisons with 10 mm film each coherent gate fails. The common receiver brackets wall-normal halfspace cooling with $c_p$ and $c_p+L_f/\Delta T_{\rm melt}$; formation and a remaining liquid core define the coherent class, conflicting classifications define uncertainty. The noncoherent radial Bingham layer is admissible only if thickness/span $\leq0.1$ and the Reynolds condition hold. Figure~\ref{fig:waterphase} displays the full map at actual pressures. The fixed-$g=1.440$ m s$^{-2}$, 275 K, $10^{-4}$ m$^3$ s$^{-1}$ comparison in Fig.~\ref{fig:pressure} varies pressure at fixed film and mechanical anchor, isolating thermodynamic effects.

\subsection{Joint gravity--pressure--rate coordinates and independent full-phase check}
\label{si:phase_regime}
The common formation diagram uses $a_u=0.5$ m, $T_{\rm in}=1500$ K, nominal $T_w=275$ K, $k_l=3.2$ W m$^{-1}$ K$^{-1}$, $\rho_l=2800$ kg m$^{-3}$, $c_p=1200$ J kg$^{-1}$ K$^{-1}$, the 170 K phase interval and Eq.~\ref{eq:oceantransfer}. For the constant-$c$ Robin halfspace, with $x$ measured inward and $\kappa=k_l/(\rho_l c)$,
\[
\frac{T(x,t)-T_w}{T_{\rm in}-T_w}=\operatorname{erf}\eta+
e^{-\eta^2}\operatorname{erfcx}(\eta+\beta),\quad
\eta=x/(2\sqrt{\kappa t}),\ \beta=h_{\rm eff}\sqrt{\kappa t}/k_l.
\]
We evaluate $c=c_p$ and $c_p+L_f/\Delta T_{\rm melt}$ (170 K interval); the faster cooling branch bounds the smallest connected core and the slower branch the thinnest competent shell. Isotherm depths are obtained by monotone bisection on $[0,a_u]$. At sample ages $vt_p$ ($v=1/32,\ldots,1$), the Lam\'e capacity in main-text Eq.~\eqref{eq:u_shell_outer} uses fixed outer radius $a_u$ and inner radius $a_u(1-\chi_c)$. The fixed-inner-radius aggregate closure of Eq.~\eqref{eq:u_shell_inner} uses a distinct geometric convention. Both have the thin-shell limit $2\sigma_td_c/a_u$ for $d_c/a_u\ll1$. The three formation margins and thresholds are given in main-text Eq.~\eqref{eq:formation_margins}. The conservative test combines slow-shell and fast-core depths; the possible test combines fast-shell and slow-core depths. Uncertain denotes a possible but not conservative pass; an unavailable coherent branch can have a separate thin Bingham flow alternative if its 50 m reference spreading span gives aspect $\leq0.1$ and flux-based Reynolds number $<10$. These are local eligibility conditions for alternative emplacement modes.

The map uses 48 absolute pressures from 6.325 to 280.5 MPa and 40 gravities from 0.128 to 9.81 m s$^{-2}$, including the indicated reference anchors; four panels use rates $3\times10^{-5},10^{-4},3\times10^{-4},10^{-3}$ m$^3$ s$^{-1}$. Additional matched-gravity and actual-column comparisons use seven heat-transfer laws (natural, forced 0.001/0.01/0.1 m s$^{-1}$ and one/ten/100 s renewal), 0--10 mm film and $10^{-5}$--$10^{-2}$ m$^3$ s$^{-1}$ per-unit rates. The fine film scan at $10^{-4}$ m$^3$ s$^{-1}$ samples 0.025 mm increments through 4 mm and coarser increments thereafter. Table~\ref{tab:filmsplit} reports contiguous sampled intervals in which both higher-pressure references meet the conservative criteria and both lower-pressure references meet the thin-layer alternative. The 189 matched source states using the original seven-age/solidus-core criteria (Fig.~\ref{fig:pressure}a) replay all earlier classifications and transfer coefficients to numerical precision.

\begin{table}[H]\centering\small
\caption{Sampled film-resistance windows (mm) of the four-pressure mechanism split at $q_u=10^{-4}$ m$^3$ s$^{-1}$. The matched column uses $g=1.440$ m s$^{-2}$, $T_w=275$ K. The actual columns retain their respective bed gravities and temperatures. A dash denotes no interval meeting all four classifications in the sampled design.}
\label{tab:filmsplit}
\begin{tabular}{@{}lrr@{}}\toprule
Water transfer&Matched gravity/temperature&Actual columns\\\midrule
Natural&0.675--1.500&0.725--1.500\\
Forced 0.1 m s$^{-1}$&0.575--1.125&0.575--1.125\\
Renewed 10 s&0.575--1.125&0.575--1.125\\
Renewed 1 s&0.700--1.625&0.700--1.625\\
Forced 0.001/0.01 m s$^{-1}$; renewed 100 s&--&--\\\bottomrule
\end{tabular}\end{table}

\begin{figure}[H]\centering\includegraphics[width=\textwidth]{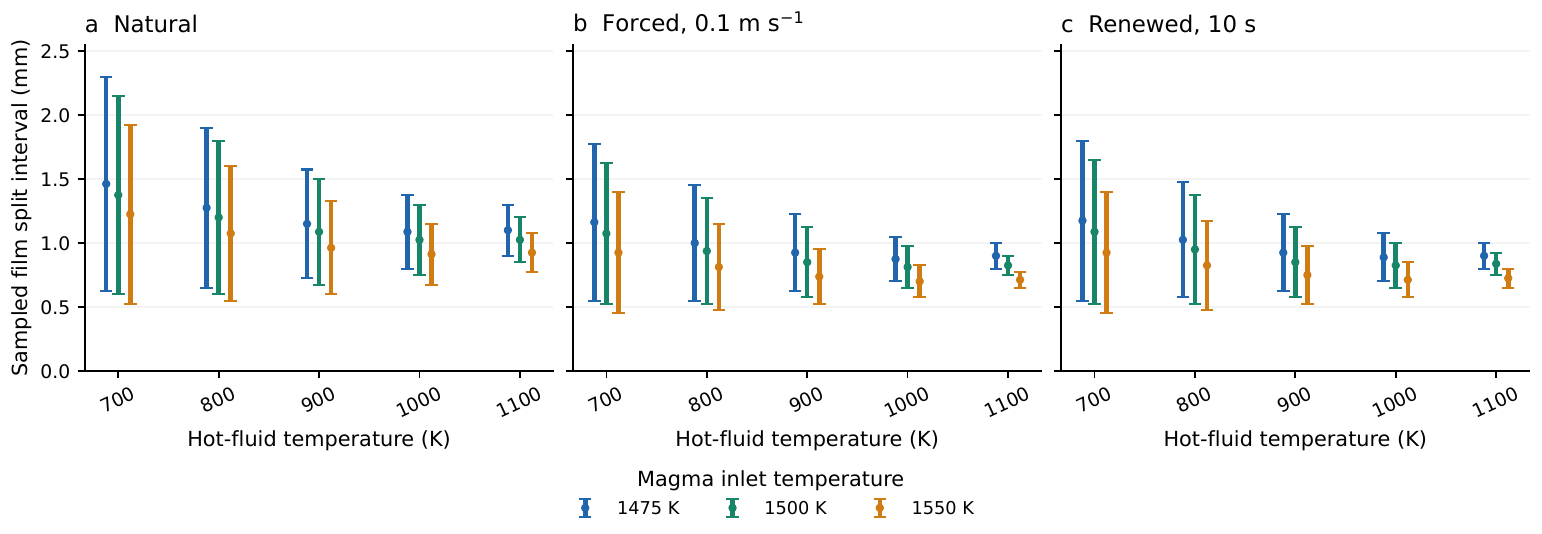}
\caption{Four-pressure mechanism split over varying magma inlet and representative hot-fluid temperatures. Each interval spans the sampled contiguous film widths satisfying the higher-pressure coherent and lower-pressure thin-layer criteria at fixed gravity, unit radius and $10^{-4}$ m$^3$ s$^{-1}$ feed. Small horizontal offsets distinguish the three magma temperatures; the intervals are deterministic sampled boundaries, not error bars.}
\label{fig:temp_windows}\end{figure}

The hot-fluid conductivity comparison is also repeated at representative temperatures 700, 800, 900, 1000 and 1100 K, with the magma inlet at 1475, 1500 and 1550 K and the natural, 0.1 m s$^{-1}$ forced and ten-second renewal coefficients. For each temperature pairing and water-transfer law we preserve $g=1.44$ m s$^{-2}$, $T_w=275$ K, $q_u=10^{-4}$ m$^3$ s$^{-1}$ and the same film grid; the conductivity is independently recomputed from the absolute pressure and hot-fluid temperature. Every one of the 45 combinations has a finite sampled interval of the four-pressure split (Fig.~\ref{fig:temp_windows}), with endpoints between 0.45 and 2.30 mm across the family. At 1500 K magma temperature the common interval over these hot-fluid temperatures and three laws is 0.850--0.900 mm; varying both temperatures broadens or shifts the respective intervals. The mechanism therefore has a finite domain that does not rely on the single 900 K/1 mm reference. The results treat the hot-fluid temperature and effective resistance as boundary-state parameters.

An independent full-enthalpy solver evolves $\rho_l\partial_t(h_l)=\partial_x(k_l\partial_x T)$ under the same finite Robin flux and 1500 K initial condition at each pressure. The mesh has 384 geometric cells from a 10 $\mu$m near-surface step to 32 m; zero flux at the far face, implicit enthalpy updates, a Newton iteration and adaptive steps stop exactly at each formation sample. The clipped 170 K liquid-fraction interval includes partial initial crystallization at high pressure. Interpolated $T_c$ and $f_l=0.4$ depths give the same load and connected-core criteria independently of the constant-heat-capacity approximation. The 92 thermal histories test all four pressure anchors at matched gravity and temperature across natural, 0.1 m s$^{-1}$ forced and 10 s renewed water with films 0.5, 1, 1.5, 2.5 and 5 mm, as well as actual-column natural conditions and 192/768-cell refinements (1 and 1.5 mm matched-natural cases). Each history resolves the ages corresponding to $3\times10^{-5},10^{-4},3\times10^{-4}$ m$^3$ s$^{-1}$. The maximum cumulative relative heat-balance discrepancy is $4.92\times10^{-14}$; decisive bound classifications agree with the full-phase results. The 192/768-cell pairs retain each formation classification (maximum end-of-fill competent/core differences 0.143/0.378 mm). This independently tests the mechanism beyond one assumed surface resistance and without replacing the phase interval by a fixed effective heat capacity.

\begin{table}[H]\centering\small
\caption{RECEIVER-P (actual). (a) Heat transfer and prescribed repeated emplacement at 0.5 MPa gauge-head ceiling, twenty 46 h opportunities. $h_{\rm eff}$ entries are zero/1/10 mm film. $V_0,V_1$ are admitted coherent volumes (million m$^3$), $H_g$ zero-film gross peak. At 2 MPa and zero film all the reference cases admit $5\times10^6$ m$^3$ with the same fixed-placement gross shape. (b) Pure-water properties at actual cold temperature, including 900 K film conductivity and cold-to-900 K enthalpy.}
\label{tab:thermalrepeat}\begin{tabularx}{\textwidth}{@{}lrrXrrr@{}}\toprule
Body&$g$ (m s$^{-2}$)&$P_b$ (MPa)&$h_{\rm eff}$ (W m$^{-2}$ K$^{-1}$)&$V_0$&$V_1$&$H_g$ (m)\\\midrule
\UWaterRows
\bottomrule\end{tabularx}\par\medskip
\begin{tabular}{@{}lrrrrr@{}}\toprule
Body&$T_w$ (K)&$\rho_w$ (kg m$^{-3}$)&$c_{p,w}$ (J kg$^{-1}$ K$^{-1}$)&$k_{\rm hot}$ (W m$^{-1}$ K$^{-1}$)&$\Delta h_w$ (MJ kg$^{-1}$)\\\midrule
Earth&275&1008.84&4135.8&0.09830&3.601\\
Europa&274&1074.16&3796.5&0.42081&2.619\\
Europa warm&277&1075.14&3811.2&0.42956&2.595\\
Enceladus&273&1002.98&4189.8&0.08731&3.714\\
Triton&270&1108.18&3643.4&0.54913&2.486\\\bottomrule\end{tabular}\end{table}

The separate reference narrow-phase experiment uses 3.5 percent liquid salinity, 1 m heated diameter and the 18.20/101.87/6.325 MPa Earth/shallow Europa/Enceladus pressures. Its film-free coefficients 2009/1079/487 W m$^{-2}$ K$^{-1}$ reduce to 93.7/219.8/74.1 at 1 mm. The 300 s competent depths are 16.4/15.1/12.1 mm without film and 0/6.5/0 mm with 1 mm film. These independent shallow-pressure reference results are complementary to the actual full-phase columns in Table~\ref{tab:thermalrepeat}a.

\begin{table}[!htbp]\centering\footnotesize
\caption{Matched gravity triplets at a common 1.5-million-m$^3$/46 h input. Low-$g$ extension means both satellites fully support coherent growth while Earth does not. The counts describe the declared experimental domain, not probabilities for natural planets.}\label{tab:triplets}
\begin{tabularx}{\textwidth}{@{}Xrrrr@{}}\toprule
Controls & Triplets & Low-$g$ extension & All three & None\\\midrule
Transfer × radius × head&60&24&14&22\\
Mapped-line geometry&12&5&5&2\\
Strength × contact × pipe&32&12&20&0\\
Flaw, burial, knockdown&4&0&4&0\\
Substrate-held seed&12&1&11&0\\
Total&120&42&54&24\\
\bottomrule\end{tabularx}\end{table}
\FloatBarrier

The matched $1.5\times10^6$ m$^3$ over 46 h reference triplets hold rate, head, apron and each specified thermal/material state fixed; 42 yield the low-gravity extension, 54 support all three gravities and 24 support none (Table~\ref{tab:triplets}). The 0.25--8 m radii, pipe ratios 0.125--0.25, 20--50 MPa compression and contact fraction 0.10--0.25, flaw 5--20 mm, buckling factors 0.03--0.10 and burial factors 0.025--0.10 constitute design ranges. These triplets and the actual column/pressure tests have distinct experimental premises.

\subsection{Ocean and internal wall heat memory}
The controlled water-memory extension solves coupled liquid-pipe, pipe-wall, deposit and mixed-water heat reservoirs, using $Q_fc_p^{\rm eff}\dd T/\dd s=-\mathcal K(T-T_{\rm wall})/\rho_l$ along the pipe, where $Q_f$ is volumetric flow (m$^3$ s$^{-1}$), $\mathcal K$ is thermal conductance per unit length (W m$^{-1}$ K$^{-1}$), and $s$ is distance along the pipe. The inlet/outlet enthalpy difference heats its wall and eventually the cooled deposit and water. A distinct vent has its own thermal inventory. For water, $C_w=\rho_wc_{p,w}V_w$ with renewal loss $E_w/\tau_w$, volumes $10^5/10^7$ m$^3$ and renewal one day, one year or 5 kyr. The 100 kyr controlled memory comparison supplies a fixed total requested bed arrival of $5\times10^6$ m$^3$ in 46 h events separated by 5 or 10 kyr (72 cases, 576 processed event records). At 5 kyr spacing, zero film, Europa's $10^7$ m$^3$ parcel has peak equivalent temperatures 275.70, 276.95 and 295.56 K as the renewal interval increases; all twenty events remain coherent. The $10^5$ m$^3$ parcel at day-scale renewal exceeds the cold domain in the first event, with 444.05 K equivalent conserved heat. Beyond 400 K, the equivalent increment derived from conserved heat marks model-domain exit rather than a hot-water temperature prediction. The ledger $E_{\rm in}=E_{\rm pipe}+E_l+E_w+E_{\rm out}$ records internal heating, cooled deposit, water and renewed export. The maximum relative residual of the 72 memory cases is $1.08\times10^{-15}$.

\subsection{Thermal contraction and the viability of a separated root}
\label{si:stress}
\begin{figure}[H]\centering\includegraphics[width=\textwidth,height=.54\textheight,keepaspectratio]{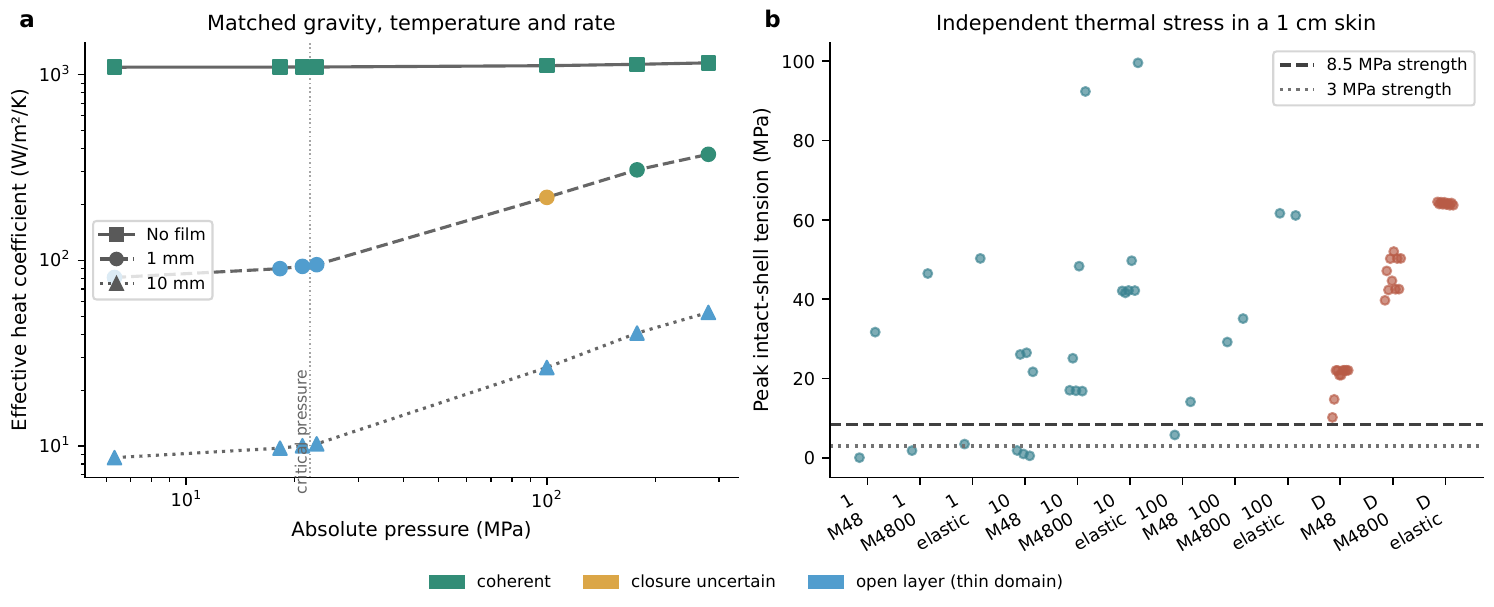}
\caption{Supplementary thermal and mechanical checks. (a) Independent original water-pressure/film comparison at fixed gravity, temperature, rate and radius using the solidus core and seven age samples; Fig.~\ref{fig:planetary_regimes} uses the stricter connected-core and 32-age criteria. (b) Counterfactual maximum intact-shell tension at 1 cm skin, imposed fixed surface temperature (D), finite Biot and Maxwell relaxation times of 48/4800 s. The separate stress calculation distinguishes early competence from intact-shell tensile support.}
\label{fig:pressure}\end{figure}
Independent radial cooling/solid stress calculations use $\rho_s=2850$ kg m$^{-3}$, $k=1.7$ W m$^{-1}$ K$^{-1}$, $c_p=900$ J kg$^{-1}$ K$^{-1}$, latent heat $4\times10^5$ J kg$^{-1}$, Young's modulus 50 GPa and Poisson ratio 0.2 \citep{goehring2008}. Newly cold material is attached stress-free; elastic or Maxwell deviatoric stresses evolve under thermal contraction and pressure loading. The fixed-temperature cases and independently varying finite Biot/relaxation cases give Fig.~\ref{fig:pressure}b, distinguishing competence from intact-shell tensile support. The independent 72 min crust observation \citep{chadwick2003} tests the faster cooling endmember (9.27 cm solid, 5.32 cm competent); the actual observed upper crust is approximately 10 cm. A reference two-halfspace cold-property effusivity comparator has $e_w=(\rho_wc_{p,w}k_w)^{1/2}$ and $e_s=\rho_lc_p\sqrt{\kappa}$. Interface flux continuity sets $T_h=(e_sT_s+e_wT_w\operatorname{erf}\lambda)/(e_s+e_w\operatorname{erf}\lambda)$ together with the one-phase Stefan relation (SI~\ref{si:sheets}). The 6.325--148 MPa references give $\lambda_{\rm conj}^2/\lambda_{\rm fixed}^2=0.311$--0.325. At equal $1.5\times10^6$ m$^3$, the fixed-cold-water endpoint gives 47.47 m gross relief at all reference gravities; the finite-effusivity endmember lacks the competent isotherm and the open sheet exceeds its aspect domain (Fig.~\ref{fig:localgrid}).

If fracture occurs, the cohesive work per area is $G_c=K_I^2/E'$ and characteristic separation $2G_c/\sigma_t$. New internal liquid access requires force, storage, a connected opening and sufficient flow/heat. The independent variable-width slit comparator has optimistic filling time
\[
t_{\min}=\frac{12\mu_l}{p_{\max}}\int_0^L w(x)\int_0^x w(s)^{-3}\,\dd s\,\dd x .
\]
For a linear width segment of length $l$ and endpoint widths $a,b$, the inner integral is $l(a+b)/(2a^2b^2)$. Its cold-root lifetime is $w(0)^2/(16\lambda^2\kappa)$. Across 144 independent widths, pressure, spans and viscosity tests (including terrestrial basalt viscosity references \citep{sato2005}), the minimum transit/freezing ratio is $4.44\times10^4$ and maximum front/thickness bound 0.00372. Of 60 independent shell-stress tests, all 30 fixed cold-wall tests exceed the intact reference 8.5 MPa. Twelve of 61 cohesive tests separate (maximum gap 29.27 $\mu$m, received volume $6.37\times10^{-11}$ m$^3$); the 120 detached-cap cases fail positive-duration magma-only support, and 46 creep cases reach at most $4.95\times10^{-8}$ optimistic filling/quench rate ratio. The separate mechanisms delimit viable continuous internal supply. Their full geometries, profiles and failed branches remain in the reproducibility archive; the common receiver uses the independently supported cooled-unit and connected-core gates, not those separated-root closures.

The complementary already-connected tube calculation sums Bingham yield and viscous losses with submerged elevation head, and conserves axial/radial advected enthalpy, viscous heat and wall loss \citep{keszthelyi1995}. At matched Europa gravity, a maintained-pressure 1400/1500 K inlet yields minimum core radii 1.2066/1.3109 m and competent thicknesses 0.4831/0.3567 m at 46 h. At the hot inlet, Europa/Enceladus throughput is 5.18/5.85 times the terrestrial comparator. With finite elastic storage, hot branches deliver 813.68/3794.54/4238.98 m$^3$ at Earth/Europa/Enceladus before the positive-flow Peclet boundary, out of common initial excess stock 4311.66 m$^3$. These distinct prescribed connected-route controls support the pressure-dependent internal transport premise; complete tabulations remain archived.
\FloatBarrier

\section{Finite magma source, crystallizing pathways and recurrence}
\label{si:u_path}
\subsection{Dated rock heat, finite stock and pressure charging}
The rock heat balance is $\partial_t[\rho_r(c_pT+L_m\phi_m)]=r^{-2}\partial_r(r^2k_r\partial_rT)+\mathcal Q_r$. The radial cell volume is $4\pi(r_{i-1/2}^3-r_{i+1/2}^3)/3$ and the face area $4\pi r^2$; the face fluxes and allocated rock heating close the total sensible/latent enthalpy. The initial temperature increases across the stipulated lid to its interior value (Table~\ref{tab:u_thermalset}). The 1536-cell history uses a maximum step of 25 kyr and saves ages 0/0.1/1/10 Myr. With numerical pressure $P_G=P/(1\,\mathrm{GPa})$ and temperatures expressed in K, the dry mantle endmember \citep{katz2003} uses
\begin{align*}
T_{s,m}&=273.15+1085.7+132.9P_G-5.1P_G^2,\\
T_{l,m}&=273.15+1475+80P_G-3.2P_G^2,\\
\phi_m&=\bigl([(T-T_{s,m})/(T_{l,m}-T_{s,m})]_0^1\bigr)^{1.5}
\end{align*}
up to clinopyroxene exhaustion $0.17/(0.5+0.08P_G)$; the higher-fraction branch joins continuously to the dry liquidus $273.15+1780+45P_G-2P_G^2$. The segregating interval uses $P_G\leq8$ and $0.005\leq\phi_m\leq0.225$. The 100 kyr calculation intersects the connected depth intervals at 0 and 0.1 Myr, interpolates the dated constitutive fields and takes 2 percent of the smaller inherited connected-melt inventory as initial accessible stock. Source material and host heating are debited on the elapsed clock. Enceladus' cool hydrated context \citep{choblet2017,sekine2015} yields no qualifying dry melt in this reference thermal model.

\begin{table}[H]\centering\small
\caption{SOURCE-COUPLED initial rock thermal states. Powers define prescribed radiogenic/tidal allocations. The finite-time histories use inherited temperature endmembers.}
\label{tab:u_thermalset}\begin{tabularx}{\textwidth}{@{}Xlrrr@{}}\toprule
State&Column&$T_{\rm int}$ (K)&Lid (km)&Power (GW)\\\midrule
Europa cold&Eu\_V18\_cold&1450&250&100\\
Europa hot&Eu\_V18\_cold&1560&180&100\\
Europa early hot&Eu\_V18\_warm&1600&100&200\\
Enceladus cool&En\_P24&650&60&0.27\\
Enceladus dry sensitivity&En\_P24&1450&45&0.27\\
Enceladus alternative dry&En\_P24\_alt&1480&60&2.27\\
Triton cool&Tr\_liquid&1250&250&50\\
Triton hot&Tr\_liquid&1550&160&50\\\bottomrule\end{tabularx}\end{table}

The nonlinear face equations use $k_\phi=d^2\phi_m^3/100$, $q=k_\phi[(\rho_r-\rho_l)g+\partial_z c]/\mu_l$, $\sigma_m=\phi_mc$ and $\partial_zq=2[a_d\sigma_m+a_s|\sigma_m|^{2.5}\sigma_m]$ for positive-down depth $z$ and upward melt flux $q$ (m s$^{-1}$). $Q_s$ is the top flux integrated over the collection area. With grain size $d$, absolute pressure $P$, nonnegative scalar stress invariant $\sigma$, and molar gas constant $R_g$, the two dry-olivine mechanisms \citep{mckenzie1984,hirth2003,schulz2020} have
\begin{align*}
a_d&=A_dd^{-3}\exp[-(E_d+PV_d^{\rm act})/(R_gT)+20\phi_m],\\
a_s&=A_s\exp[-(E_s+PV_s^{\rm act})/(R_gT)+20\phi_m],\\
\dot\epsilon_{\rm II}&=a_d\sigma+a_s\sigma^{3.5}.
\end{align*}
The reference coefficients are $A_d=1.5\times10^{-15}$ m$^3$ Pa$^{-1}$ s$^{-1}$, $A_s=1.1\times10^{-16}$ Pa$^{-3.5}$ s$^{-1}$, $E_d=375$ and $E_s=530$ kJ mol$^{-1}$, $V_d^{\rm act}=8.2\times10^{-6}$ and $V_s^{\rm act}=17\times10^{-6}$ m$^3$ mol$^{-1}$ (activation volumes).
The top traction is $p_c$, basal relative flux zero; a minimum porosity 0.002 regularizes drag/compaction. Cosine-spaced cells resolve the low-porosity boundary and the nonlinear face Newton solve is interpolated over 33 traction values to the stopping pressure $P_*$. The cavity imposes $\dot\epsilon_{\rm II}=\sqrt3 Q_a/(4\pi r^3)$, inverts stress in each angular position and integrates
\[
p_c(Q_a)=2\sqrt3\int_{R_c}^{R_{\rm out}}\langle\sigma_{\rm II}(r,\theta)\rangle_\theta\,\frac{\dd r}{r}.
\]
Reference $R_{\rm out}=16R_c$, with 4/64 alternatives truncated inside rock. Elastic storage is $C_e=V_c(1/K_l+3/(4G_r))$, $K_l=10$, $G_r=30$ GPa. A required pressure must satisfy both $p_{\rm req}<P_*$ and $Q_s(p_{\rm req})>Q_a(p_{\rm req})$ to charge before transport, for the actual pressure balance in Eq.~\ref{eq:u_Bhead}. The reference collection radius is 3 km with collector radius 1 km; the focused large-catchment series scales the available stock and inflow together, with lateral collection radius 60--100 km and collector radius 3 km. At 1 mm grain, Europa hot creep at 0.05/0.2 MPa exceeds loaded inflow by about 10/73 fold; the joint 0.3--10 mm grain and cavity/pressure sensitivity covers a wide relaxed-pressure range (3.7 Pa--19.35 MPa). These finite source and geometry choices constrain access to the receiver.

\subsection{Mechanical access and connected thermal transport}
\label{si:path_access}
The source--path--receiver pressure balance is main-text Eq.~\eqref{eq:u_Bhead}, with the route coordinate $s$ positive toward the bed and only the liquid-filled prefix contributing buoyancy. Each end is relative to its local ambient load; the additional resistance represents front/support work or imposed hydraulic resistance. Equation~\eqref{eq:oceantransfer} uses absolute pressure for water properties instead.
The reduced crystal-bearing basalt viscosity uses an Arrhenius law and packing fraction 0.6:
\begin{align}
T^\dagger&=\max(T,500\ {\rm K}),\qquad
X_\mu=\frac{E_\mu}{R_g}\left(\frac{1}{T^\dagger}-\frac{1}{T_{\rm ref}}\right)
+\frac{PV_\mu}{R_gT^\dagger},\\
\mu_{\rm eff}&=\mu_0\exp([X_\mu]_{-20}^{50})
\left[\max(10^{-4},1-(1-f_l)/0.6)\right]^{-1.5}.
\label{eq:basalt_visc}
\end{align}
Here $\mu_0=20$ Pa s, $E_\mu=200$ kJ mol$^{-1}$, $V_\mu=5\times10^{-6}$ m$^3$ mol$^{-1}$ and $T_{\rm ref}=1500$ K. The clipping and packing-factor bounds are numerical regularizations. The liquid fraction/enthalpy are Eq.~\ref{eq:u_Benth}; the connected threshold is $f_l\geq0.4$. Sensitivities independently vary solidus offset 1250/1325/1375 K, width 120/170/230 K, pressure slope 0/50/100 K/GPa, latent heat $3/5\times10^5$ J kg$^{-1}$ and liquid viscosity 10/100 Pa s \citep{giordano2008,krieger1959,costa2009}. For trace half-length $a$, aperture $b$, strike width $W$, resolved tension $\sigma_T$, and $E'=70/(1-0.25^2)$ GPa, an initial dry opening needs
\[
p_c\geq[\max(2\ {\rm MPa},K_{Ic}/\sqrt{\pi a},E'b/(\pi W/2))-\sigma_T]_+,
\]
with $K_{Ic}=1$ MPa$\sqrt{\rm m}$. Inherited traces omit the tensile initiation term; mechanically held paths specify aperture and hence omit the opening gate. The unfilled portion contributes no liquid buoyancy. A hot-wall or held path is a conditional contact geometry; dry and inherited launches use their actual excess pressure.

For route strike width $W$, mechanical aperture $b$ and actual wet liquid path, viscous loss is $Q_f\int12\mu_{\rm eff}/(Wb^3)\,\dd s$, kinetic loss $\rho_l(Q_f/Wb)^2/2$. At each implicit step the collector balances actual inflow, cavity accommodation, finite elastic storage and actual flow limited to the next front cell, available stock and event window. Axial advection uses actual outlet enthalpy and connected phase fraction; implicit logarithmic wall-normal conduction, reversible decompression and lateral loss $\pi^2\kappa_r/W^2$ update wall and fluid. The connected threshold shortens a step before an upstream cell closes, and the filled-prefix boundary controls bed arrival. Held geometries provide mechanical support, with equivalent hydraulic aperture $b_h=b[R/(R+R_{\rm extra})]^{1/3}$ under additional distributed resistance and corresponding contact half-gap $b_h/2$. The gauge-pressure trace gives the compressive contact demand $[-\min(p_{\rm gauge}+\sigma_T)]_+/\sigma_C$ ($\sigma_C=50$ MPa, reference fraction 0.25) and edge toughness demand $[\max(p_{\rm gauge}+\sigma_T)]_+\sqrt{\pi W/2}$ (screen 2 MPa$\sqrt{\rm m}$).

The favorable independent cold-fill heat bound with $h_c=2k_r/b$, $\beta=h_c\sqrt{\kappa_rt}/k_r$ and $\Delta T=[T_{\rm connect}-T_{\rm wall}]_+$ integrates the wall energy per area (J m$^{-2}$),
\[
E_A(t)=\frac{k_r^2\Delta T}{h_c\kappa_r}\left[\operatorname{erfcx}(\beta)-1+\frac{2\beta}{\sqrt\pi}\right].
\]
Here $\kappa_r=k_r/(\rho_rc_{p,r})$. Integration over both walls at their successive exposure ages compares heat demand with excess enthalpy above liquid connectivity. The 10,080 independent cold-slot design combinations include 4,834 relaxing pressure-screen passes and 72 favorable heat-screen passes evaluated at the maximum unloaded source rate; at the actual pressure-limited flow the heat criterion is unmet in every case (maximum available/required ratio about 0.030). No design jointly satisfies pressure, heat, stock and time. This steady first-fill bound complements the transient advancing-front test below.

The coupled state transfers and load--head feedback are illustrated in main-text Fig.~\ref{fig:u_coupling}.

\begin{table}[H]\centering\footnotesize
\caption{SOURCE-COUPLED common interface and ledger. Symbols distinguish absolute and excess pressure, actual and retained material, and gross and net shape. Units are Pa, m, s, J and their derived combinations. Each row's admissible state is carried to the next operator.}
\label{tab:u_transfer}\begin{tabularx}{\textwidth}{@{}p{.20\textwidth}XX@{}}\toprule
Interface&Transferred state/quantity&Physical gate and retained memory\\\midrule
Planet to source&$g(z),P(z),T(z),\rho_r,\phi_m$; stock $S$ (m$^3$)&Mass, moment, direct liquid, dated connected inherited melt\\
Collector to path&$p_c,P_*,p_\infty$ (Pa gauge), $Q_s,Q_a,Q_f$ (m$^3$ s$^{-1}$), $C_e$ (m$^3$ Pa$^{-1}$)&Elastic/creep charging, stock; $K_{Ic},\sigma_T,W,b,b_h$ opening/access\\
Path to receiver&$B(x)$, $V_b$ (m$^3$), specific $h_l$ (J kg$^{-1}$), $f_l$, $p_{\rm rec}$, $G_p$ (Pa m$^{-1}$)&Actual filled prefix, thermal connectivity, $V_{\rm plug},V_p$, wall heat\\
Receiver to geological placement&$\Delta V_r$, $d_c$, rate, $k_j$, outlet coordinate/time&Shell/core, local water heat, support, aperture/head; $V_b-V_r$ unresolved\\
Load to feeder&$H_g,w,Z=H_g-w$ (m), $V_+$, $T_e,\tau_M$&Actual load deflection, receiving pressure, domain gates\\
Dormancy to next event&Remaining stock, $p_c$, wall, old plugs, water and load memory&Finite previous contact energy/volume; specified new opportunities\\\bottomrule
\end{tabularx}\end{table}

The actual route ledger is most compact in volume and energy units. With collector seed $V_s$, starting pressure $p_0$, extracted volume $V_{\rm ex}$, accommodated volume $V_a$, current route volumes $V_i$, prior plugs $V_{\rm plug}$ and sacrificed material $V_p$, the closure is
\begin{align*}
V_s+C_ep_0+V_{\rm ex}&=V_a+C_ep_c+\textstyle\sum_i V_i+V_b+V_{\rm plug}+V_p,\\
H_s+H_{\rm in}+H_p&=H_{\rm route}+H_b+H_{\rm plug}+H_{\rm wall}+E_{\rm far}+E_{\rm adi}+H_{p,\rm res}.
\end{align*}
Here $H$ is total (not specific) enthalpy. The source enthalpy ledger includes extracted, accommodated, collector, source outflow and conditioning energy as the host evolves, with $H_{\rm source,out}=H_{\rm in}+H_p$. Bed arrival separates into $V_b=V_r+V_{\rm unresolved}$; receiving heat closes as in SI~\ref{si:u_water}. Independently, collector and buoyancy work equal viscous, additional regulator, receiver, kinetic and front-traction work; dissipated work is not fed back as free wall heat. The consumed stock, final wall temperature, plug volume, unprocessed fractions and pressure remain state variables rather than being reset at successive events.

\subsection{Recharging sources, finite heat and accumulated material}
\label{si:recurrence}
During each controlled dormancy the source charges, old plug and wall cool, and the receiver heat and foundation state evolve. A new finite contact interval $t_p$ on a previously accessible path restores the target wall profile
\[
T_{\rm prep}=T_{\rm bg}+[T_{\rm in}-T_{\rm bg}]_+\operatorname{erfc}(x/2\sqrt{\kappa_rt_p}).
\]
The incremental energy $E_p$ above existing wall plus lateral loss and the new filled volume $WbL$ must be supplied within $t_p$, using actual finite source rate and pressure. The magma-equivalent preheat debit is $V_p=E_p/[\rho_l(h_{\rm in}-c_p\bar T_{\rm bg})]$. In the common 5 kyr trials, twenty opportunities are separated by dormancy with 40 yr contact and $W=100$ m, $b=0.2$ m in the paid held-path branch. The 60 and 100 km lateral catchments feed a 3 km collector; the pre-existing focused geometry and accessible contact are conditional inputs. Old frozen passage material, newly charged route, sacrificed preparation, accommodation and actual bed export conserve source extraction and the original reservoir stock. At the bed the energy/volume ledger separates its retained aggregate, unsupported receiving material, internal wall heating and water reservoir. The final 100 kyr, central Europa direct-mapped case has 278.76 K upper wall and zero liquid fraction; the pressure and mass/relief endpoints match the final dormant state in Fig.~\ref{fig:secular}a.

\begin{table}[H]\centering\small
\caption{SOURCE-COUPLED finite source budgets, 0.1 Myr. (a) Actual mapped central placement at 5 kyr spacing: source initial free rate and finite stock, preparation debit, prior frozen plugs, bed arrival and net peak. (b) Controlled repeat branch comparison before common spatial mapping ($10^6$ m$^3$ bed arrival); paid access, sealed and adjacent traces are separate. The arrivals are distinct from the prescribed 50 km$^3$ comparison in SI~\ref{si:crossscale}.}
\label{tab:sourcecycles}\begin{tabularx}{\textwidth}{@{}Xrrrrrr@{}}\toprule
Source / catchment&$Q_0$ (m$^3$ s$^{-1}$)&Stock (km$^3$)&Prep. (km$^3$)&Plug ($10^6$ m$^3$)&Bed ($10^6$ m$^3$)&Peak (m)\\\midrule
\UCycleRows
\bottomrule\end{tabularx}\par\medskip
\begin{tabularx}{\textwidth}{@{}Xrrrrrr@{}}\toprule
Source / catchment&Sealed 5 kyr&Adjacent 5 kyr&Paid 5 kyr&Paid 10 kyr&Events (5 kyr)&Prep. (km$^3$)\\\midrule
\URepeatRows
\bottomrule\end{tabularx}\end{table}

The actual mapped source/receiver energy ledger also identifies the magmatic contribution delivered to the ocean boundary. Relative to a cold receiving reference, the hot Europa 100 km central-direct case extracts $5.807\times10^{21}$ J in magma (including accommodation, preparation and retained source-path terms) and delivers $2.709\times10^{16}$ J to the bed; the ratio is $4.665\times10^{-6}$. The conditional Triton 60 km central case delivers $2.488\times10^{16}$ J, about $2.2\times10^{-5}$ of its extracted magmatic heat. After the final dormancy the renewed-water export equals the bed enthalpy in the model. The corresponding mass/heat partitions for both direct and annular outlet histories are retained separately in the accompanying results. These are finite-source magmatic transfer ratios within the stated budgets.

At 5 kyr spacing the first cold or unrenewed plug restricts later flow. In the cold 3 km-catchment held slots the advancing front freezes before bed arrival; the four-level front refinements are in SI~\ref{si:u_numerics}. Even the high-rate cold large-catchment controls reach thermal closure. The paid branch accounts for the new fill and 40 yr contact at each opportunity; the prior plug remains in the rock. The large hot 60--100 km lateral catchment is conditional on coherent lateral focusing and prior accessible contact. The 5 and 10 kyr schedules are controlled opportunities with finite source/thermal budgets. At 5 kyr, hot 100 km Europa gives $0.25\times10^6$ m$^3$ sealed versus $5\times10^6$ m$^3$ paid arrival; the isolated-water cases can stop at the receiving domain rather than the source stock.

The separate earlier 108-source calculations (SI~\ref{si:crossscale}) show maximum excess collector pressure 0.856 kPa relaxed (21.0 kPa unrelaxed). The S037/S080/S084 reconstructed sources with held 0.50 m aperture, 1 m strike, 100 yr prior wall contact and 2 MPa receiving head reach sustained rates 0.00588/0.03193/0.02475 m$^3$ s$^{-1}$. The prescribed H3 feed needs 30.19 m$^3$ s$^{-1}$ and $0.25\times10^6$ m$^3$ over 46 h pulses need 1.51 m$^3$ s$^{-1}$. Their local comparisons test placement at specified delivery; the actual mapped histories solve the finite source/path and receiving head concurrently.

\FloatBarrier

\section{Geological mapping, vent geometry and foundation response}
\label{si:crossscale}
\subsection{Direct and annular deposition at the same state}
Conservative event mapping, with a volume-normalized kernel and retained increment, follows main-text Eq.~\eqref{eq:u_map}. The local linear flexural response for basement density $\rho_b$ and elastic thickness $T_e$ is defined in main-text Eq.~\eqref{eq:u_plate}.

GEO-MAPPED uses the independently admitted local raster (nominal $0.25\times10^6$ m$^3$, 46 h, full-phase thermal boundary, 1 m units and 30 m grid) as a volume-normalized subgrid shape. In the coupled 100 kyr history, the source/path sends bed volume and enthalpy to the receiver, and its aperture/head, heat and formation determine retained input before mapping. Figure~\ref{fig:secular}a and Table~\ref{tab:sourcecycles} thus distinguish delivered $V_b$ and retained $V_r$ from the larger-volume control. The independent fixed-input comparison instead prescribes 50 km$^3$ retained volume over 0.28942 Myr (10,000 times the $5\times10^6$ m$^3$ total), with the same local pulse raster. A pure translation uses exact Cartesian cell overlaps; a dispersion of outlets convolves the raster masses with integrated Gaussian cell weights, using four subcell quadrature positions per raster cell and normalizing the volume-placement weights to unity. The annular equivalent takes the area-weighted average on rings of the same Cartesian support. The material, event and foundation clocks are identical between representations. Both use the same local, infinite-plane flexural kernel
\[
K(r)=-\mathrm{Im}\,K_0(e^{i\pi/4}r/l_f)/(2\pi l_f^2),\quad
l_f^4=D_f/[(\rho_b-\rho_w)g],
\]
with central value $1/(8l_f^2)$. Its integrated normalization agrees with unity within $8\times10^{-7}$. The flexural rigidity $D_f$ has units N m. The total displacement is $w=w_E+w_V$; the instantaneous elastic part $w_E$ follows Eq.~\ref{eq:u_plate}. For $\alpha=(\rho_l-\rho_w)/(\rho_b-\rho_w)$ and $w_{\rm target}=\alpha H_g-w_E$, the Maxwell memory for linearly incremented load evolves as
\begin{align*}
w_V^{\rm new}&=(1-a_M)w_V+a_M w_{\rm target}^{\rm old}
+b_M(w_{\rm target}^{\rm new}-w_{\rm target}^{\rm old}),\\
a_M&=1-e^{-x},\quad b_M=1-a_M/x,\quad x=\Delta t/\tau_M.
\end{align*}
The tested joint maps vary vent arrangement (central, cluster, aligned, migrating), separation and dispersion, $T_e=0.5/1/3$ km, $\tau_M=0.03/0.3/3$ Myr and basement density. The linear-foundation comparison requires $\max|w|/R_r<0.01$, maximum net-gradient $<0.3$ and $\max|w|/T_e<0.5$ for a finite nonzero elastic thickness. Net relief subtracts deflection from gross deposit; $V_+$ integrates $[Z]_+$, distinct from the retained material. The half-material radius in Table~\ref{tab:shape50} uses gross deposit volume, unlike the positive-net radius of the older spherical model. This local planar experiment has independently stated placement and foundation properties.

\begin{table}[H]\centering\small
\caption{GEO-MAPPED: independent fixed retained volume 50 km$^3$, age 0.28942 Myr and supported direct/annular foundation states. $H_d,H_a$ are net peaks, $r_{50}$ contains half the gross material; last column is maximum receiving head (direct/annular).}
\label{tab:shape50}\footnotesize\begin{tabularx}{\textwidth}{@{}Xrrrrrrr@{}}\toprule
Body / outlets&$H_d$ (m)&$H_a$ (m)&Gross $d$ (m)&Gross $a$ (m)&$r_{50,d}$ (km)&$r_{50,a}$ (km)&Head (MPa)\\\midrule
\USpatialRows
\bottomrule\end{tabularx}\end{table}

\begin{table}[H]\centering\small
\caption{Actual source-connected placement at 0.1 Myr. Retained volume $V_r$, final direct and annular net peaks $H$ and maximum required inlet head $p$. The two outlet patterns retain the same material in each environment.}
\label{tab:u_mapped}
\begin{tabularx}{\textwidth}{@{}Xrrrrr@{}}\toprule
Environment / outlets&$V_r$ ($10^6$ m$^3$)&$H_{\rm dir}$ (m)&$H_{\rm ann}$ (m)&$p_{\rm dir}$ (kPa)&$p_{\rm ann}$ (kPa)\\\midrule
\UMappedRows
\bottomrule\end{tabularx}\end{table}

\subsection{Equal-height inverse comparison within the supported geometry domain}
\label{si:inverse}
The fixed 50 km$^3$, 0.28942 Myr direct/annular shape ensemble is used without changing the admitted local raster or its placement and foundation parameters. Linear elastic convolution and the Maxwell time ramp imply that scaling every retained event by $s$ scales $H_g,w$ and $Z$ by the same $s$ at fixed geometry, time knots, $T_e$ and $\tau_M$. For a supported peak $H_{50}\ge100$ m, choose $s=(100\,\mathrm{m})/H_{50}\le1$; the inferred material under that endmember is $50s$ km$^3$. Downscaling preserves the displacement and slope domain bounds; the corresponding history is a conditional placement/material calculation, not an independent prediction of the interior's flux. The original 187 supported age/volume cases give 69 such downscalable histories, 36 Europa and 33 Enceladus. No larger-than-reference scaling is used.

For each environment we independently rerun both admitted-volume extremes and the central and aligned reference geometry, passing the reduced retained increments through the same raster convolution, event-time elastic and Maxwell response. All eight forward calculations retain the linear-domain qualifications; their 100 m net peaks and maximum downward displacements agree with scaling to relative error below $10^{-10}$. The material ranges are 4.3728--49.7061 km$^3$ (Europa) and 4.3621--44.4639 km$^3$ (Enceladus). Table~\ref{tab:inverse100} gives representative full-map quantities; total footprints are area integrals above the specified gross/net contours. The gross height and maximum downward displacement need not occur at the same site, except in symmetric central cases. Their full fields and time histories are archived.

\begin{table}[H]\centering\small
\caption{Same 100 m net peak at 0.28942 Myr, independently rerun fixed-input shapes. $V_r$ is retained lava; $H_g$ gross peak; $w_{\max}$ maximum downward displacement; $A_{10}$ net area above 10 m. Extremes are selected from the supported downscalable ensemble.}
\label{tab:inverse100}
\begin{tabular}{@{}llrrrr@{}}\toprule
Body&Geometry&$V_r$ (km$^3$)&$H_g$ (m)&$w_{\max}$ (m)&$A_{10}$ (km$^2$)\\\midrule
Europa&Compact minimum&4.37&105.24&5.24&90.77\\
Europa&Reference central&5.82&144.83&44.83&81.25\\
Europa&Reference aligned&27.75&151.83&61.62&274.22\\
Europa&Broader maximum&49.71&311.96&211.96&325.95\\
Enceladus&Compact minimum&4.36&104.98&4.98&90.77\\
Enceladus&Reference central&6.09&151.54&51.54&83.59\\
Enceladus&Reference aligned&27.83&152.28&63.25&293.75\\
Enceladus&Broader maximum&44.46&109.96&9.96&796.31\\\bottomrule
\end{tabular}\end{table}

These controlled maps identify non-uniqueness for peak/age and the material-dependent footprint and compensation. They complement the actual mapped source histories rather than replacing their physically determined bed arrivals with a height-derived input.

\subsection{Source-supported history and independent shape scale}
LEGACY-CAP comprises the independent 108 source designs from 29 activation states in 85--650 km rocky bodies ($g=0.0784$--0.5997 m s$^{-2}$), reference water fraction 0.015/0.032/0.060, with stipulated established and surviving feeders. None of the 108 independent actual-collector opening calculations meets its complete opening requirement. The conditional histories specify individual 30/365 day bursts, activity caps 0.5/2/12 Myr and 0.8 retained fraction. At each macro interval, given the change $\Delta V_r$ of retained volume, burst-count increment $\Delta N_b$ and $n_v$ vents, the representative pulse uses $\Delta V_r/(n_v\Delta N_b)$ per vent. Water density 1020 kg m$^{-3}$, $T_w=273$ K, viscosity $10^4$ Pa s, yield 20 Pa and renewal coefficient 0.03 define the original local pulse. Representative patches (49 by 49 cells, refined 65 by 65 or higher) transfer event material by exact area overlap into a 90 km spherical cap, nominal 180 rings.\footnote{The frozen original numerical implementation is \texttt{VBC\_forward\_condition\_atlas\_v2\_4.ipynb}, cells c021--c022, used by the archived exact-replay scripts.} The source archive carries exact burst counts and identities.

For the axisymmetric uniform-shell approximation \citep{beuthe2008}, let $u_l=l(l+1)$, $\xi=12(R/T_e)^2$, $K=(\rho_b-\rho_w)g$, $\beta=(\rho_l-\rho_w)/(\rho_b-\rho_w)$. For $l\ge2$, degree stiffness, temporal memory and displacement coefficients are
\begin{align*}
k_l&=\frac{\frac{\xi}{1+\xi}D_f u_l(u_l-2)^2/R^4+E_bT_e(u_l-2)/R^2}{u_l-1+\nu_b},\\
\chi_l&=\frac{K}{K+k_l},\quad \tau_l=\tau_M(1+k_l/K),\quad w_l=\beta[\chi_l c_l+(1-\chi_l)y_l],\\
\dot y_l&=(c_l-y_l)/\tau_l.
\end{align*}
Exact Legendre integrals project ring thickness onto $c_l$; the exact linear-load ramp (as above with target $c_l$ and $\tau_l$) advances $y_l$. The elastic stress-bearing memory is $\beta\chi_l(c_l-y_l)$; degrees 0 and 1 use the fixed-datum convention. Nominal $T_e=1$ km, $\tau_M=3$ Myr, $E_b=70$ GPa, $\nu_b=0.25$, $\rho_b=3300$ kg m$^{-3}$. The weak surface layer (350 m depth, cohesion 350 Pa, friction 26 degrees, pore fraction 0.75, creep viscosity $4\times10^{17}$ Pa s, yield 1000 Pa) undergoes conservative Bingham redistribution and frictional relaxation. The spherical supports require $T_e/R\leq0.08$, $l_{95}T_e/R\leq0.5$, low-degree load fraction $\leq0.1$, projection reconstruction error $\leq0.12$, $\max|w|/T_e\leq0.5$, angular rotation $\leq0.1$, peak thickness/$R\leq0.05$ and the reference 100 MPa stress ceiling (with separate pulse/slope tests). $l_{95}$ contains 95 percent of the load spectrum above degree 1. These specify the supported prefix rather than a post-failure morphology.

In the spherical geometry, ring area is $A_j=2\pi R^2[\cos(s_{j-1/2}/R)-\cos(s_{j+1/2}/R)]$. Its positive net-relief volume is
\[
V_+=\sum_j A_j(Z_j^++(Z_j^+)^2/R+(Z_j^+)^3/(3R^2)),
\quad Z_j^+=[H_{g,j}-w_j]_+.
\]
The support screens record successive valid submerged profiles, within the mechanically and geometrically admissible domain. The 67 positive histories have 776 saved positive nominal profiles; Table~\ref{tab:ages} uses the surviving supported cohort at each fixed age. Peak, volume and width describe the well-supported larger-scale trends. Physical gradients are defined over a specified fixed distance $\ell$ as $\tan^{-1}(\max_x|Z(x+\ell)-Z(x)|/\ell)$, here primarily $\ell=2$ km; local slopes have separate refinement sensitivity.

\begin{table}[H]\centering\small
\caption{LEGACY-CAP, stipulated established feeders. (a) Fixed-age supported positive submerged net relief; each row has its own surviving cohort. (b) Separate C06 spherical cases at the same retained 50 km$^3$ and age 0.28942 Myr ($s_{50}$ encloses half $V_+$); dashes indicate lack of support at the benchmark.}
\label{tab:ages}\begin{tabular}{@{}rrrrr@{}}\toprule
Age (Myr)&Positive (/108)&Peak range (m)&Median peak (m)&Median $\theta_{2\,\mathrm{km}}$ (deg)\\\midrule
0.05&67&10--159&25.0&0.210\\
0.10&67&19--316&50.0&0.420\\
0.25&63&49--763&125.4&1.056\\
0.50&46&97--408&248.3&2.095\\
1.00&21&189--810&497.0&4.349\\
1.50&6&584--718&693.1&5.508\\
2.00&4&755--924&913.0&7.085\\\bottomrule
\end{tabular}\par\medskip
\begin{tabular}{@{}lrrrrr@{}}\toprule
C06 case&Gross (m)&Net (m)&$w_{\max}$ (m)&$V_+$ (km$^3$)&$s_{50}$ (km)\\\midrule
Nominal&272.8&230.0&43.7&39.84&5.66\\
Broad centers&94.6&67.2&28.8&29.63&10.86\\
$T_e=0.5$ km&272.8&178.4&98.0&29.19&5.48\\
Rigid&272.8&272.8&0&50.02&5.80\\
One vent / narrow width&--&--&--&--&--\\\bottomrule
\end{tabular}\end{table}

\begin{figure}[H]\centering\includegraphics[width=.96\textwidth,height=.54\textheight,keepaspectratio]{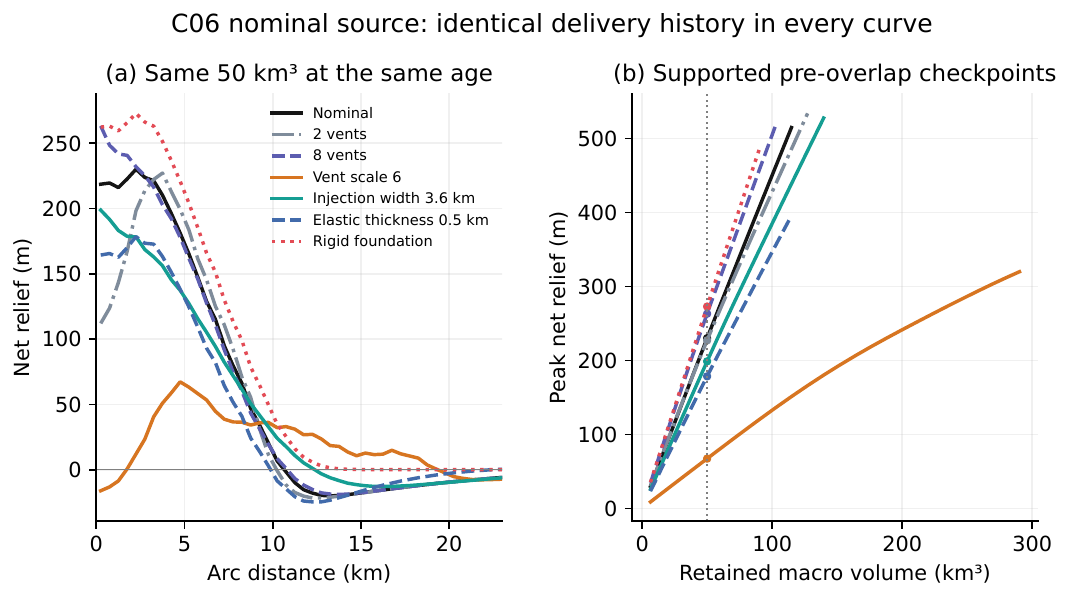}
\caption{Independent spherical, conditional fixed-source morphologies. Same retained 50 km$^3$ at the same age for the supported profiles, with peak--volume evolution driven by the same source schedule under varying placement and compensation.}
\label{fig:same_mass}
\end{figure}

The independent fixed-source C06 50 km$^3$ geometry comparison at 0.28942 Myr evaluates the same spherical foundation law over changing width, spatial vent distribution, relaxation and effective thickness. The broad-vent comparison gives 67.2 m versus 230 m nominal, and thinner shell 178.4 m; rigid gross relief 272.8 m. The underlying complete design, including stopped branches, and common-age shape profiles are archived. Figure~\ref{fig:same_mass} shows why the fixed-volume comparison constrains net morphology as well as the material budget.

\subsection{Sequential cooling, pressure and transit filter}
For the C03/C06/C16 source identities, the archived history determines actual burst count, age, individual event volume and rate across four reference vents. Each candidate annular material increment is first screened with per-unit flux $q_p$, formation and fresh-shell capacity at the independently specified active apron ($4\times10^4$ m$^2$), and old-material submerged loading limit $B_lH\leq\sigma_C f_A$. The favorable minimum horizontal distance uses the nearest radial vent less equivalent apron radius. For total path length $L=\ell+\max(a_u,H)$, uncontracted speed $U_t=q_p/(\pi r_t^2)$ and a maintained internal-wall temperature determine travel time $L/U_t$ and aperture
\[
r_{\rm eff}=r_t-2\lambda_{\rm int}\sqrt{\kappa L/U_t},\quad
p_{\rm req}=B_l(H+2a_u)+G(q_p,r_{\rm eff})L.
\]
The minimum liquid radius is $0.1r_t$ and travel time must fit within that burst; the fluid gradient is evaluated at the contracted aperture. Receiver formation, burial, transit, thermal aperture and head therefore precede deposition. The macroscopic spatial support is regularized by a lower envelope: minimum admitted fraction over a 1.8 km neighborhood followed by a compact centered Hann average of the same radius, capped by the local fraction. This preserves a physically allowed subset of the proposed material. The original annular creep, slope and spherical elastic/Maxwell response advances the actual load using the same temporal knots. Proposed material is partitioned into admitted, blocked by each physical/scale constraint, and any unprocessed after foundation-domain exit. The filter and its independently remapped replays at 180/360/720 rings give the equal-age comparisons of Table~\ref{tab:crossscaletarget}. The 0.5 m and warmer/narrower route options provide the negative-control boundaries of coherent placement, and the broader hot path provides the favorable support regime.

\begin{figure}[H]\centering\includegraphics[width=.97\textwidth,height=.59\textheight,keepaspectratio]{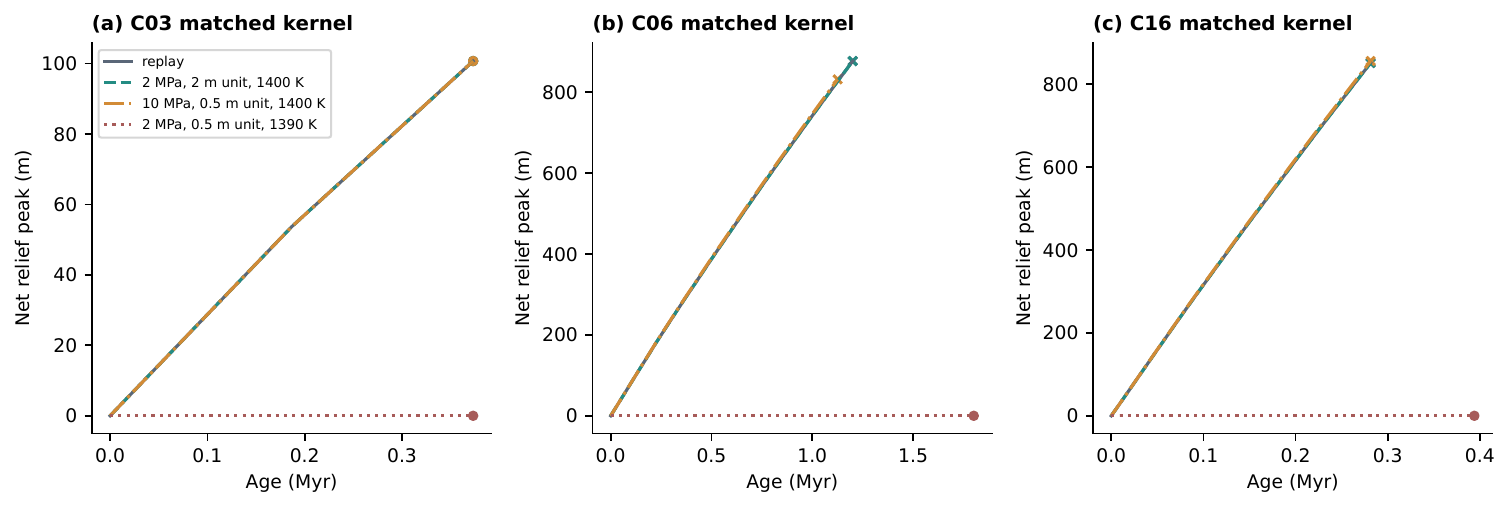}
\caption{Cross-scale net-peak histories through the supported checkpoints at 720 rings, with two inlet heads, two unit sizes and two internal-wall temperatures. The established-feeder replay supplies the same proposed spatial increments before local admission filtering. The corresponding retained volumes and widths are in Table~\ref{tab:crossscaleintervals}.}
\label{fig:cross_admission}
\end{figure}
\begin{table}[!htbp]\centering\scriptsize
\caption{Original and sequentially filtered geological cap endpoint intervals at 180/360/720 rings, listed in that order for each entry. C: completed original prefix; G: foundation/domain guard. A zero admitted volume denotes no resolved coherent deposition under the tested screen; a guard at zero age denotes an unsupported first loaded state, not a physical eruption forecast.}\label{tab:crossscaleintervals}
\begin{tabularx}{\textwidth}{@{}lXrrrrl@{}}\toprule
Case & Supply/filter & End (Myr) & Admitted (km$^3$) & $H$ (m) & $s_{90}$ (km) & End\\\midrule
C03&Reference&0.373/0.373/0.373&19.1/19.1/19.1&100.6/100.6/100.7&9.5/9.5/9.5&C/C/C\\
C03&2 MPa/2 m/hot&0.373/0.373/0.373&19.0/19.1/19.1&100.6/100.7/100.7&9.5/9.5/9.5&C/C/C\\
C03&10 MPa/0.5 m/hot&0.373/0.373/0.373&19.0/19.0/19.0&100.6/100.7/100.7&9.5/9.5/9.5&C/C/C\\
C03&2 MPa/0.5 m/hot&0.000/0.000/0.000&0.0/0.0/0.0&0.0/0.0/0.0&--/--/--&G/G/G\\
C03&2 MPa/0.5 m/warm&0.373/0.373/0.373&0.0/0.0/0.0&0.0/0.0/0.0&--/--/--&C/C/C\\
C06&Reference&1.801/1.501/1.201&290.3/246.6/199.9&1252.0/1072.4/876.5&37.5/37.2/37.1&C/G/G\\
C06&2 MPa/2 m/hot&1.801/1.501/1.201&286.8/246.6/199.9&1114.9/1072.4/876.5&37.5/37.2/37.1&C/G/G\\
C06&10 MPa/0.5 m/hot&1.801/1.426/1.126&268.5/223.8/179.5&1050.1/986.4/831.2&37.2/36.6/36.0&C/G/G\\
C06&2 MPa/0.5 m/hot&1.801/1.801/1.801&0.0/0.0/0.0&0.0/0.0/0.0&--/--/--&C/C/C\\
C06&2 MPa/0.5 m/warm&1.801/1.801/1.801&0.0/0.0/0.0&0.0/0.0/0.0&--/--/--&C/C/C\\
C16&Reference&0.394/0.356/0.281&257.7/234.9/187.8&1149.6/1060.4/850.8&36.9/36.7/36.7&C/G/G\\
C16&2 MPa/2 m/hot&0.394/0.356/0.281&257.7/234.9/187.8&1149.6/1060.4/850.8&36.9/36.7/36.7&C/G/G\\
C16&10 MPa/0.5 m/hot&0.394/0.338/0.281&241.3/213.4/179.4&1068.4/994.7/855.4&36.3/35.8/35.1&C/G/G\\
C16&2 MPa/0.5 m/hot&0.394/0.394/0.394&0.0/0.0/0.0&0.0/0.0/0.0&--/--/--&C/C/C\\
C16&2 MPa/0.5 m/warm&0.394/0.394/0.394&0.0/0.0/0.0&0.0/0.0/0.0&--/--/--&C/C/C\\
\bottomrule\end{tabularx}\end{table}
\FloatBarrier

\begin{table}[!htbp]\centering\footnotesize
\caption{Sequentially admitted versus ungated established-feeder geometry, at the same supported age and 720 annuli. Each pair is filtered/reference. Both filter controls use $h_w=1000$ W m$^{-2}$ K$^{-1}$, maintained 1400 K tube wall and a $4\times10^4$ m$^2$ active apron.}\label{tab:crossscaletarget}
\begin{tabularx}{\textwidth}{@{}lXrrrr@{}}\toprule
Case & Head/radius & Age (Myr) & $V_r$ (km$^3$) & $H$ (m) & $s_{90}$ (km)\\\midrule
C03&2 MPa/2 m&0.373&19.08/19.11&100.66/100.66&9.53/9.53\\
C03&10 MPa/0.5 m&0.373&19.02/19.11&100.66/100.66&9.51/9.53\\
C06&2 MPa/2 m&1.201&199.86/199.89&876.48/876.47&37.05/37.06\\
C06&10 MPa/0.5 m&1.126&179.53/187.94&831.21/826.38&36.00/37.05\\
C16&2 MPa/2 m&0.281&187.80/187.82&850.84/850.83&36.68/36.68\\
C16&10 MPa/0.5 m&0.281&179.42/187.82&855.41/850.83&35.09/36.68\\
\bottomrule\end{tabularx}\end{table}
\FloatBarrier

\FloatBarrier

\section{Axial H3 observation-constrained comparison and locked transfers}
\label{si:fullh3}
\subsection{Mapped local routing}
The 40 m physical apron along the measured H3 source segments is integrated by 2.5 m quadrature. Its area weights $a_i$ set the initial volume capacity $ja_i\Delta t$, irrespective of numerical cell size. Once a root holds at least one unit diameter, it can also act as an ordinary tip with cap $c_i=j\Delta t$ in thickness. Accessible eight-neighbor predecessor routes follow the measured pre-eruption bed segment distance $\sqrt{d_{ik}^2+(z_i-z_k)^2}$. A connected tip is reachable after its parent contains at least $2a_u$ and the finite edge-crossing interval at the formation-front speed $2a_u/t_p$. Volume and cooling age also move conservatively under the sixteen-direction contact-friction redistribution. For a destination route of basal length $\ell_i$, approximate maximum length over the packet by $L_i^+=\ell_i+\max(H_i,a_u)+c_i$. Warm-wall transit gives $d_t=\sqrt{d_0^2+4\lambda(T_t)^2\kappa L_i^+/u_0}-d_0$ at nominal mean velocity $u_0=q_p/(\pi r_t^2)$; heat/pressure use $r_{t,i}=r_t-d_t$. Invert the Bingham law at minimum radius and apply its gradient $G_i$ through the predecessor path.

For source-weighted prebed elevation $z_*$ and predecessor set $\mathcal P_i$,
\[
F_i=\max_{k\in\mathcal P_i}\{B_l(z_k-z_*)+G_i\ell_k\},\quad
C_i=F_i+2B_la_u+B_lH_i+G_i\max(H_i,a_u).
\]
The next admitted thickness $\delta H_i$ under common inlet head $p$ is
\[
\delta H_i=\min[c_i,[p-C_i]_+/(B_l+G_i)],\qquad
\sum_i A_i\delta H_i=Q\Delta t .
\]
This monotone root is constrained by the inlet ceiling before committing material. The independent parallel-path closure represents continuously warm, replenished internally connected material, with formation and burial support and integral mass/latent accounting. The observed post-eruption height is the evaluation field; routes are constructed from the prebed and mapped source linework. The overall pressure demand is measured from the actual occupied tips. This permits matched gravity controls as in Table~\ref{tab:mechanics}b.

\subsection{Independent temporal and spatial observation support}
The five Axial MGDS products comprise the 2013 TN300 and 2015 TN326 bathymetry, separate 2015 difference grid with distinct 46 m reference, and the version-2 fissure and lava outlines \citep{axial2013,axial2015,axialoutlines}. Their archived member hashes and native data/shape components were independently verified. Both center-endpoint and pixel-extent interpretations of the legacy grid header are retained. Registration uses spatially separated controls more than 1 km from the mapped eruption: selected horizontal shift zero, old-minus-new bias $-2.5378/-2.5550$ m and held-out median absolute residual 4.96/4.93 m. The stored separate difference file is treated with its own datum.

The H3/F010 mound has an outline of 0.166695 km$^2$, with clipped source lines L002 (92.921 m) and L019 (202.613 m). The all-fissure case uses both, and a comparison uses the geographically northernmost line motivated by the separately mapped offset hummocks \citep{clague2017}. The published 5 million m$^3$ bulk-volume proxy and 46 h activity duration \citep{lesaout2020} set the common event-input scale. The mapped post-event outline defines evaluation, not a confining wall; lobe allocation evolves from prebed routes and clipped source geometry. Native overlap yields 9293 common valid 30 m cells over 97.06 percent of the mound outline and all clipped source. The earlier complete-120 m group intersection excludes 0.408 million m$^3$ of the measured 30 m positive outline volume (8.83 percent); current 60/120 m evaluations preserve all valid constituent 30 m cell areas. The 15 and 7.5 m model grids are computational subdivisions integrated to this same observation support. The model's common prediction/measurement coverage requirement is a separate ratio within the measured support, not the 97.06 percent native outline coverage.

\subsection{Joint metrics, hypotheses and numerical support}
\label{si:h3metrics}
Main-text Fig.~\ref{fig:actualh3} shows the original measured terrain, repeat-bathymetric elevation difference, both-fissure prediction and residual. The figure uses the center-endpoint registration candidate on the native 30 m grid, with the 7.5 m numerical prediction (75 s time cap) integrated onto that observation support; data and license attribution accompany the figure.
Let $A_i$ be cell area, $w_i$ the fraction inside the measured outline, and $d_i$ the elevation change. The peak is evaluated on outline-supporting cells. The positive volume, equivalent circular diameter and area-weighted footprint intersection-over-union are
\begin{align*}
V_+&=\sum_i A_iw_i[d_i]_+,\\
D_{10}&=2\sqrt{\frac{\sum_i A_iw_i\mathbf{1}_{d_i\ge10\,{\rm m}}}{\pi}},\\
\mathrm{IoU}_{10}&=\frac{\sum_i A_iw_i\mathbf{1}_{\rm both}}{\sum_i A_iw_i\mathbf{1}_{\rm either}} .
\end{align*}
The last two metrics use the 10 m threshold for measured and predicted fields. Joint qualification uses absolute relative H/V/D errors $\leq20$ percent, IoU $\geq0.60$, outline L1 error normalized by the measured absolute elevation-change volume $\leq0.5$, and background excess beyond measured relief plus 10 m $\leq0.10$ of placed volume outside all mapped outlines. Also required are full input, physical/thermal admission, mass/latent balance, boundary fraction $<1$ percent, measured support $\geq98$ percent, and 30/15 m mesh differences $<5$ percent in H/V/D and $<0.10$ in common-map L1 (normalized by the mean absolute mapped volume of the two predictions). These are the specified practical within-event confrontation bounds. All 30 material/geometry families and their gate flags appear in Table~\ref{tab:allh3}; they retain both coordinate interpretations and 30/60/120 m evaluations.

\begin{table}[H]\centering\small
\caption{EARTH-H3: prescribed $5\times10^6$ m$^3$ over 46 h, representative physically qualified forward hypotheses. Both uses 1350 K wall, Northern 1390 K, both 0.5 m units, 31 degrees and 40 m apron. (a) Common native 30 m comparison, model time caps 300/150/75 s; (b) 60/120 m grouping of valid native cells with 7.5 m predictions, measured/model pairs.}
\label{tab:field_30}\begin{tabular}{@{}llrrrrrr@{}}\toprule
Source&Grid (m)&$H$ (m)&$V_+$ ($10^6$ m$^3$)&$D_{10}$ (m)&IoU&L1&Excess\\\midrule
Measured&30&68.42&4.615&391.7&--&--&--\\
Both&30&61.66&3.756&369.7&0.744&0.296&0.093\\
Both&15&63.09&3.769&372.9&0.733&0.298&0.092\\
Both&7.5&64.08&3.775&371.2&0.726&0.305&0.092\\
Northern&30&64.62&4.611&407.2&0.865&0.214&0.003\\
Northern&15&65.62&4.592&405.4&0.860&0.216&0.002\\
Northern&7.5&66.38&4.587&405.4&0.860&0.220&0.002\\\bottomrule
\end{tabular}\par\medskip
\begin{tabular}{@{}llrrrr@{}}\toprule
Source&Grouping (m)&$H$ (m)&$V_+$ ($10^6$ m$^3$)&$D_{10}$ (m)&IoU\\\midrule
Both&60&58.94/59.16&4.542/3.708&390.1/355.8&0.724\\
Both&120&56.65/54.92&4.333/3.572&382.9/364.4&0.790\\
Northern&60&58.94/61.35&4.542/4.507&390.1/407.8&0.828\\
Northern&120&56.65/57.72&4.333/4.254&382.9/382.9&1.000\\\bottomrule\end{tabular}\end{table}

At matching 15 and 7.5 m grids, the both-fissure fine comparison changes peak by 1.552 percent, volume 0.157 percent, diameter 0.447 percent and map L1 0.0308; for the northern branch these are 1.158/0.088/0.010 percent and 0.0232. The both/northern 30/15 m map L1 differences are 0.0765/0.0542. Halving the fine time cap changes the representative peaks by at most 0.011 percent; changing from direct finer measured-bed overlap to fixed-measured-bed prolongation changes peak by 0.029/0.032 percent and map L1 by 0.0052/0.0061. Decreasing the common head limit 3 to 2 MPa does not change these supported 15 m profiles. The independently source-bounded crop reproduces full-domain 30/15 m maps to normalized L1 $2.43\times10^{-16}$. The two-source representative admits the entire proxy input, routes 71.7 percent from the northern line family, retains at least 73.7 percent of its reference tube radius and reaches horizontal path length 160.2 m. Both representatives pass the joint criterion at 7.5 m while retaining different vent hypotheses.

\begin{table}[H]\centering\footnotesize
\caption{EARTH-H3: all 30 paired material/geometry families, prescribed $5\times10^6$ m$^3$ over 46 h. Worst absolute relative H/V/D errors (percent), minimum IoU$_{10}$, maximum outline L1 and background excess, common 30/15 m grid L1 across both registrations and shared 30/60/120 m supports. Flags: physical/joint/strict/refinement-stable/final (Y: pass, N: fail). Common prescribed 3 MPa, 40 m apron, 31 degrees.}\label{tab:allh3}
\setlength{\tabcolsep}{3.4pt}
\begin{tabular*}{\textwidth}{@{\extracolsep{\fill}}lrrrrrrrrrl@{}}\toprule
Source & $r_p$ (m) & Wall (K) & $|e_H|$ & $|e_V|$ & $|e_D|$ & IoU & L1 & Excess & Grid L1 & PJSRF\\\midrule
Both&0.250&1350&15.1&50.8&28.4&0.433&0.597&0.186&0.181&NNNNN\\
Both&0.250&1390&15.6&23.7&16.7&0.598&0.450&0.169&0.110&YNNNN\\
Both&0.250&1400&8.0&19.4&8.8&0.710&0.312&0.106&0.081&YYNYN\\
Both&0.354&1350&15.8&23.6&16.7&0.598&0.450&0.168&0.110&YNNNN\\
Both&0.354&1390&7.3&19.4&8.8&0.701&0.316&0.109&0.082&YYNYN\\
Both&0.354&1400&17.8&19.5&4.4&0.782&0.304&0.051&0.070&YYYYY\\
Both&0.500&1350&9.9&18.8&8.8&0.723&0.298&0.093&0.077&YYYYY\\
Both&0.500&1390&20.0&19.7&4.9&0.795&0.308&0.038&0.068&YYYYY\\
Both&0.500&1400&29.1&26.7&6.0&0.791&0.362&0.006&0.082&YNNYN\\
Both&0.707&1350&24.3&21.4&7.5&0.783&0.323&0.017&0.081&YNNYN\\
Both&0.707&1390&31.7&26.9&6.7&0.801&0.376&0.004&0.093&YNNYN\\
Both&0.707&1400&38.0&35.5&5.5&0.744&0.435&0.013&0.102&NNNNN\\
Both&1.000&1350&35.8&29.5&6.1&0.815&0.408&0.009&0.084&NNNYN\\
Both&1.000&1390&41.9&39.1&6.1&0.758&0.470&0.023&0.104&NNNNN\\
Both&1.000&1400&45.5&44.2&5.5&0.751&0.511&0.030&0.102&NNNNN\\
North&0.250&1350&22.3&62.0&39.9&0.361&0.621&0.000&0.158&NNNNN\\
North&0.250&1390&30.2&19.7&18.1&0.671&0.407&0.000&0.105&NNNNN\\
North&0.250&1400&27.9&6.8&3.2&0.787&0.332&0.000&0.069&YNNYN\\
North&0.354&1350&45.5&9.9&12.3&0.717&0.455&0.000&0.091&NNNYN\\
North&0.354&1390&27.1&6.9&3.6&0.794&0.330&0.000&0.068&YNNYN\\
North&0.354&1400&8.8&2.2&4.5&0.824&0.234&0.002&0.056&YYYYY\\
North&0.500&1350&20.2&5.4&2.9&0.810&0.295&0.001&0.064&YNNYN\\
North&0.500&1390&5.6&1.7&4.5&0.828&0.216&0.004&0.054&YYYYY\\
North&0.500&1400&16.6&10.3&6.5&0.850&0.250&0.006&0.049&YYYYY\\
North&0.707&1350&13.7&6.2&5.9&0.854&0.229&0.007&0.051&YYYYY\\
North&0.707&1390&23.4&15.3&8.3&0.839&0.301&0.009&0.048&YNNYN\\
North&0.707&1400&32.1&27.9&6.4&0.828&0.383&0.009&0.072&NNNYN\\
North&1.000&1350&31.5&23.6&8.9&0.823&0.372&0.012&0.053&NNNYN\\
North&1.000&1390&40.1&38.5&5.5&0.759&0.459&0.012&0.087&NNNYN\\
North&1.000&1400&45.9&47.2&8.5&0.714&0.519&0.026&0.103&YNNNN\\
\bottomrule\end{tabular*}\end{table}

\begin{figure}[H]\centering\includegraphics[width=.98\textwidth,height=.66\textheight,keepaspectratio]{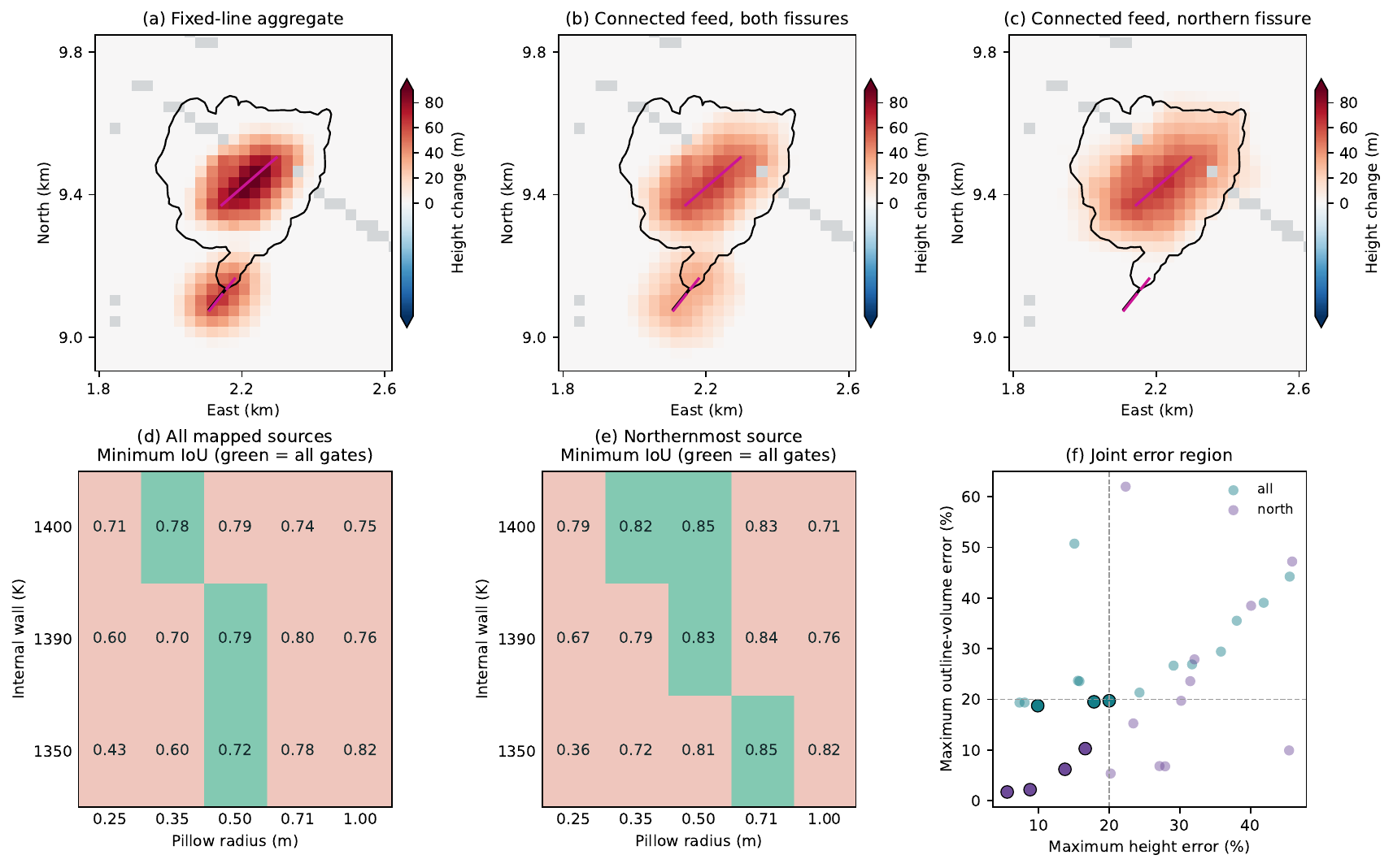}
\caption{Internal-transport mechanism and source hypothesis comparison at H3. Fixed-line and pressure-selected connected routes use the same measured terrain and event proxies; panels retain the full radius/wall-temperature family. MGDS source and derived attribution as in Fig.~\ref{fig:actualh3}.}
\label{fig:h3mechanisms}
\end{figure}
\begin{figure}[H]\centering\includegraphics[width=\textwidth]{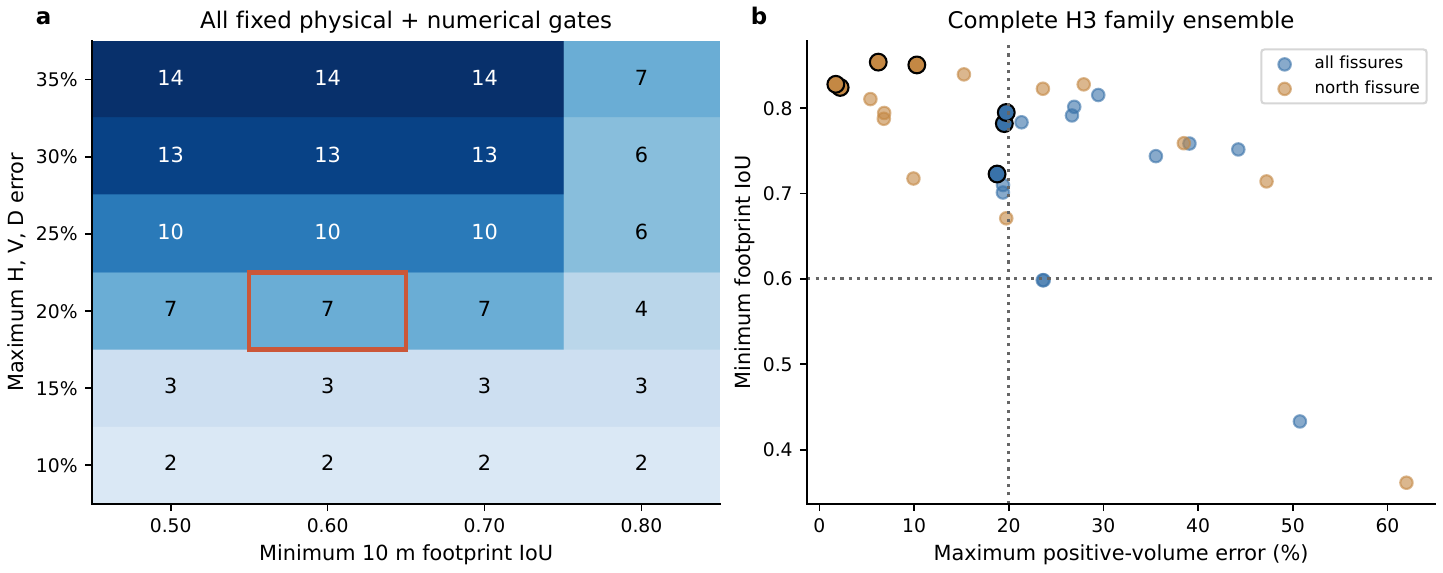}
\caption{Joint qualification sensitivity to relative-error and footprint-IoU tolerances. Physical, leakage and numerical checks are held fixed; all source hypotheses and parameter families contribute.}
\label{fig:h3gates}
\end{figure}

H3 supplied the observation-conditioned mechanism comparison and representative-family selection; 7 of 30 passing families and the threshold sensitivity in Fig.~\ref{fig:h3gates} define this within-event result. At IoU $\geq0.60$ with unchanged other gates, relative-error thresholds 10/15/20/25 percent admit 2/3/7/10 families. This bounds parameter non-uniqueness within the specified design.

\subsection{Locked other-region and complementary terrestrial tests}
\label{si:h3transfer}
\begin{figure}[H]\centering\includegraphics[width=.97\textwidth,height=.55\textheight,keepaspectratio]{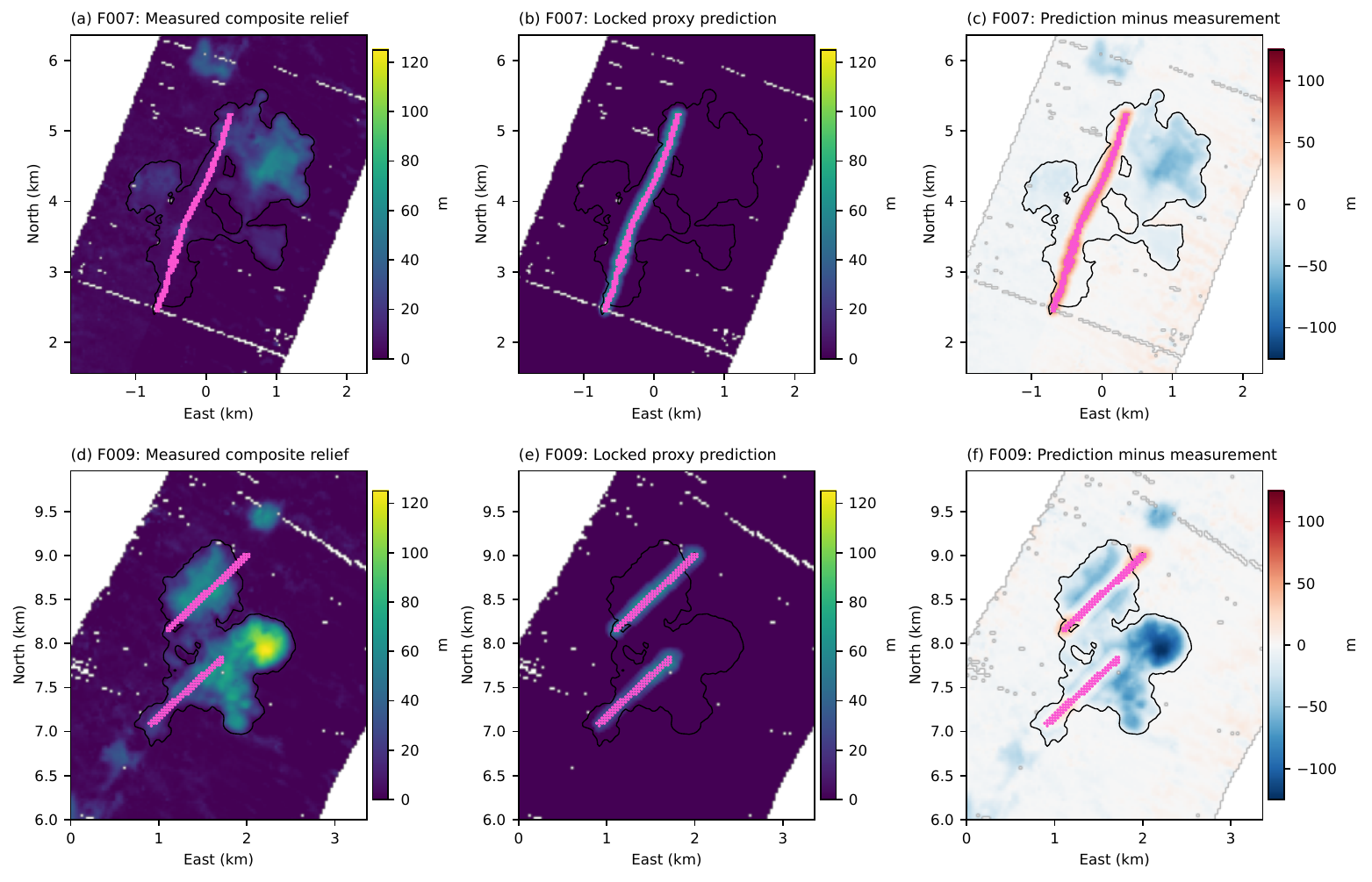}
\caption{Locked H3-family transfer to F007/F009 spatial regions of the same eruption complex. The observed composite-region relief and predicted routed deposits use the separately measured prebed and mapped source geometry. MGDS attribution and license as in Fig.~\ref{fig:actualh3}.}
\label{fig:lockedtransfer}
\end{figure}

The locked F007/F009 transfer keeps the same H3 solver and principal parameter family. It clips the original linework to each region and uses independently registered pre/post coverage at 30/60 m. The published H1/H2 volume and duration proxies describe individual mounds, while each mapped region may contain multiple deposits. The F009 composite-region bulk input also produces a smaller spatial overlap than required by the joint comparison. These results identify spatial source allocation as a critical additional physical premise (Table~\ref{tab:lockedtransfer}, Fig.~\ref{fig:lockedtransfer}). The published northern mound visualization archive \citep{axialauvviz} informs the geographical association.
\begin{table}[!htbp]\centering\scriptsize
\caption{Fixed H3 principal-family spatial transfer on actual F007/F009 terrain, each displayed at the indicated native-overlap support, registered center convention. Entries are model/measured composite-region metrics. P denotes full physical admission; none meets the joint shape/domain gate. The F009 bulk-volume comparator uses its observed total as a conditioned input.}\label{tab:lockedtransfer}
\begin{tabularx}{\textwidth}{@{}Xrrrrrrl@{}}\toprule
Input & $\Delta x$ (m) & Admitted ($10^6$ m$^3$) & $H$ (m) & $V_+$ ($10^6$ m$^3$) & $D_{10}$ (m) & IoU & P\\\midrule
H1 proxy&30&39.84&77.7/62.6&38.4/54.9&995/1567&0.078&N\\
H1 proxy&60&44.83&77.8/61.0&42.7/54.6&1006/1563&0.077&N\\
H2 proxy&30&22.80&67.9/125.5&20.4/79.0&844/1513&0.272&Y\\
H2 proxy&60&22.80&68.0/122.8&20.4/78.7&855/1518&0.283&Y\\
F009 bulk&30&65.61&113.5/125.5&56.4/79.0&1047/1513&0.398&N\\
F009 bulk&60&71.19&113.9/122.8&60.7/78.7&1071/1518&0.424&N\\
\bottomrule\end{tabularx}\end{table}
\FloatBarrier

\subsection{Alternative H3 mechanism and measurement-support controls}
\label{si:h3alternatives}
The fully mobile radial-skin case at the earlier common 120 m support gives 2.54--4.55 m peak versus 56.65 m measured, and zero IoU at 10 m. The actual-topography Bingham--Stefan comparison uses shared donor-cell face fluxes on the rectangular prebed, zero flux through missing cells, identical 46 h source, growing skin at 275 K, $\mu_p=10^4/10^5$ Pa s, $\tau_y=20/200$ Pa and $\chi=0.25/1/4$. All eleven designs exceed the 20 m mobile-thickness screen (0.1 source-radius aspect); only five reach the full post-feed horizon and six stop at the 3 million step effort limit. The completed but physically out-of-domain higher-viscosity pair gives the descriptive quantitative comparison in Table~\ref{tab:h3negative}. Earlier fixed-friction envelopes use the older native overlap of 8902 valid 30 m cells and 89.20 percent H3 outline support. Their 24 designs have three outline successes; none passes the combined 10 m background-allowance criteria and three pass at 20 m. The earlier 35-degree reference has an excessive background fraction despite better peak and volume agreement. These older results and the fixed-line placement comparison (Fig.~\ref{fig:h3mechanisms}) constrain the necessity of a transport mechanism that can redistribute from the source; the area-preserved 97.06 percent evaluation remains a distinct experiment.

\begin{table}[H]\centering\footnotesize
\caption{EARTH-H3 representative negative controls on their own earlier observation supports. Measured/model values except IoU and leakage (model metrics). Sheet rows complete feed plus 7 days but cross the physical guard at the indicated hour. Friction row uses 35-degree 16-direction envelope and 7.5 m numerical subdivision on older 30 m measurement support.}
\label{tab:h3negative}\begin{tabularx}{\textwidth}{@{}lrrrrX@{}}\toprule
Control&$H$ (m)&$V_+$ ($10^6$ m$^3$)&$D_{10}$ (m)&IoU&Limit\\\midrule
Radial (120 m)&56.65/2.54--4.55 & -- & -- & 0 & Low retained peak\\
Sheet (60 m)&58.94/15.96&4.171/0.660&372/166&0.199&Thickness, 34.05 h\\
Sheet (120 m)&56.65/13.70&3.959/0.579&364/191&0.276&Thickness, 35.70 h\\
Friction (30 m)&64.04/75.39&4.207/3.984&--&0.708&Excess 0.10447; L1 0.3776\\\bottomrule\end{tabularx}\end{table}

The independent Tagoro, Mayotte and West Mata chronology/geometry comparisons are retained with their original sources, licenses and complete negative outcomes in the accompanying archive. The West Mata historical high-resolution comparison lacks independently supported pre/post alignment. These tests characterize the non-uniqueness of shape and footprint from prescribed allocation; the direct measured-terrain comparison used here centers on Axial H3 and the locked F007/F009 transfers.
\FloatBarrier

\section{Numerical verification, limits and reproducibility index}
\label{si:u_numerics}
\subsection{Local and source-connected limits}
\begin{figure}[H]\centering\includegraphics[width=.97\textwidth,height=.53\textheight,keepaspectratio]{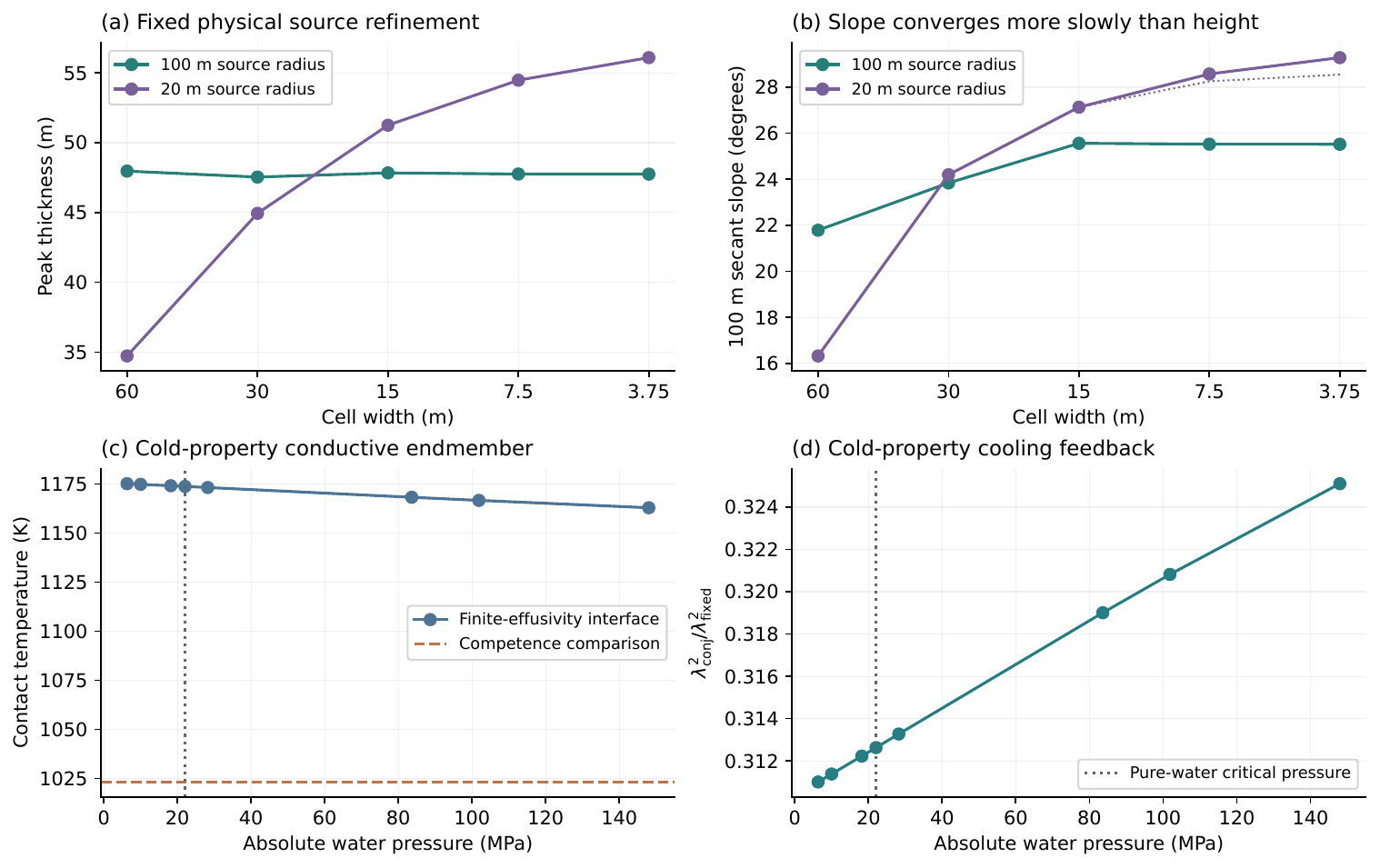}
\caption{Independent local aggregate spatial refinement at broad and narrow physical source radii, and cold-water contact/solidification sensitivity at matched bulk temperature.}
\label{fig:localgrid}
\end{figure}

The local sheet uses conservative shared-face fluxes. Its domain restricts active total slope to 0.45, mobile slope and fixed-source-scale secant to 0.30, Reynolds estimate to 1, and height/source-radius aspect to 0.1; boundaries and adequate physical source resolution are checked at each accepted time increment. Across 144 matched 5/2.5 m pair checkpoints all comparison tolerances are met (volume discrepancy $\leq2\times10^{-8}$, peak and $r_{90}\leq5$ percent, fixed-100 m slope $\leq10$ percent or $0.05^\circ$). Nine anchor-factor combinations in the independent rheology scan terminate at physical guards; on the supported common checkpoints maximum 5/2.5 m peak and radius differences are 0.595/0.610 percent with 100 m slope discrepancy at most $0.1273^\circ$. The extended-design material and latent partition discrepancy is at most $5.59\times10^{-16}$. The Lam\'e shell and laminar Bingham limits independently constrain the cooled aggregate. All 36 local reference aggregate refinements of nominal supported disks at 60/30/15 m and 300/150 s retain coherent admission (peaks 47.53--47.96 m); the 30/15 m $r_{90}$ and peak discrepancies are 4.4/0.63 percent, while the fixed-100 m slope is 21.8--25.6 degrees across levels. Full tested local/repeat/pressure designs have relative material and latent closure below $1.1\times10^{-13}$ and $10^{-7}$. Figure~\ref{fig:localgrid} shows independent physical source-width and cold-contact checks.

For the source-to-receiver component limits, the homogeneous diffusion-only compaction analytic stopping pressure is $B\delta_c\tanh[L/(2\delta_c)]$ and free rate $AB(k_\phi/\mu_l)[1-\operatorname{sech}(L/\delta_c)]$ with $\delta_c^2=\zeta k_\phi/\mu_l$. The 512-cell nonlinear face limit gives relative pressure and flux error $6.0\times10^{-6}$ and $6.3\times10^{-7}$. A homogeneous Newtonian radial cavity has $p=\eta Q_a[1-(R_c/R_{\rm out})^3]/(\pi R_c^3)$. The limiting wall integral at the finest 128-point comparison differs by 0.223 percent from the analytic one-year result and its energy balance is better than $10^{-10}$. At 3072/6144 rock thermal cells the 0.1 Myr hot Europa connected interval and source rate remain close; 192/384/768/1536 source cells independently refine the segregation boundary. Enceladus' no-buoyant-flux dry endmember remains at zero. For the full 170 K thermal interval the maximum 192/768-cell difference in 300 s competent and solid-equivalent depths is 0.081 and 0.076 percent; the maximum discrete energy residual across all 25 histories is $4.73\times10^{-10}$. The older 65 IAPWS-95 verification quantities have maximum relative mismatch $3.82\times10^{-9}$; the separate eight viscosity/seawater comparison quantities have maximum tabulated error $3.35\times10^{-8}$.

\begin{table}[H]\centering\footnotesize
\caption{Numerical support across independent families. (a) Conservation and refinement limits for current coupled record sets (maximum relative residuals and actual run counts; source/path thermal and receiving heat use their own ledgers). (b) Continuous cold held paths with successive axial/wall refinement; front is maximum filled percentage of the original lid, zero actual bed arrival at all levels.}
\label{tab:numericsummary}\begin{tabularx}{\textwidth}{@{}Xrrrrrr@{}}\toprule
Run set&$n$&Material&Heat&Source/path&Receiver&Work\\\midrule
Primary&136&$5.08\times10^{-13}$&$1.95\times10^{-8}$&$2.16\times10^{-15}$&$8.60\times10^{-16}$&$4.28\times10^{-12}$\\
Mapped&35&$7.05\times10^{-15}$&$8.95\times10^{-11}$&$9.39\times10^{-16}$&$2.26\times10^{-15}$&$2.74\times10^{-14}$\\
Refined&40&$6.77\times10^{-15}$&$8.95\times10^{-11}$&$8.58\times10^{-16}$&$1.45\times10^{-15}$&$1.32\times10^{-14}$\\\bottomrule\end{tabularx}\par\medskip
\begin{tabularx}{\textwidth}{@{}Xrrr@{}}\toprule
Source&Axial cells&Front (\%)&Bed arrival (m$^3$)\\\midrule
\UFrontRefineRows
\bottomrule\end{tabularx}\end{table}

Across 136 primary, 35 mapped and 40 independent refined cases, largest relative material/thermal residuals are below $6\times10^{-13}$ and $2.0\times10^{-8}$, source-to-path and receiver heat residuals below $3\times10^{-15}$ and mechanical pressure-work residual below $5\times10^{-12}$ (Table~\ref{tab:numericsummary}). Repeated paid preparation volumes and source arrival converge at the 128/256 axial-pair levels to within 0.01 percent for the Europa 60 km and Triton 60 km families. Common mapped refinements with 64/128/256 cells retain all 20 positive events and 5 million m$^3$ in the full Europa source cases; representative central net peaks are 31.77/32.28/32.48 m. Thus exact relief depends on the placement grid even at the same material, with stable volume and broad shape ordering. The cold-route front depths and stop times can vary but the zero-bed endpoint persists. Stopped, unsupported and unprocessed branches are retained in the same case files.

\subsection{Spherical, fixed-age and spatial support}
\begin{figure}[H]\centering\includegraphics[width=.96\textwidth,height=.55\textheight,keepaspectratio]{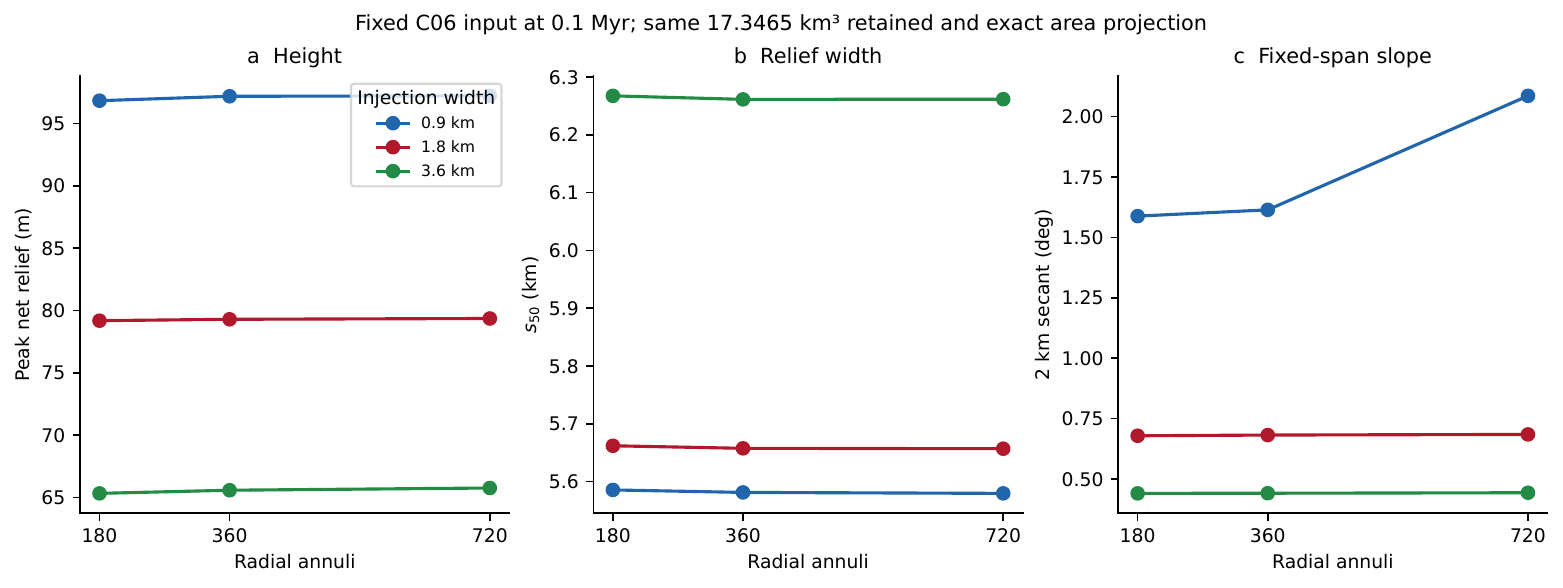}
\caption{Common-age, constant-volume source-width refinement. Height and width ordering is compared at identical source supply; slopes retain their specified fixed physical distance.}
\label{fig:widthgrid}
\end{figure}

For a translated planar cell $\mathcal C_c$, the exact overlap projection to a ring is $M_{jc}=[|\mathcal C_c\cap B(r_{j+1})|-|\mathcal C_c\cap B(r_j)|]/|\mathcal C_c|$. Actual projected volumes $V_j=\sum_c M_{jc}V_c$ divide by spherical areas. Rectangular overlap integrals verify the projection. Across 60 common nominal checkpoints, exact-area mapping decreases the maximum 360/720 adjacent-angle discrepancy to 7.16 percent, with peak and half-positive-relief radius differences 0.110/0.032 percent and fixed-2-km slope difference 0.454 percent. Two narrower earlier prefixes instead give fixed-2-km angle difference up to 73.43 percent. Narrow and broad footprints, at common input and age, retain ordered height/radius even when the adjacent or short-distance slope remains sensitive. The 0.9 km width comparison at 0.1 Myr gives fixed-span angles 1.588/1.614/2.086 degrees over 180/360/720 rings, whereas the 3.6 km case gives 0.4404/0.4410/0.4430 degrees. The nominal 1.8 km footprint gives 0.6789/0.6818/0.6844 degrees. Figure~\ref{fig:widthgrid} retains these separate width comparisons.

The complete coarse-to-fine foundation/shape support endpoints are reported in Table~\ref{tab:crossscaleintervals}. Retained material and a reported supported age must be compared together: the finer C06/C16 replays reach their foundation-domain limits earlier than the broad original 180-ring histories. The conforming cross-scale routes preserve near-identical same-age peaks and footprints at 720 rings; a rejected proposed portion is separately recorded, as is unprocessed material at foundation limits. The archived fixed-input slope-change diagnostics at multiple grids constrain the precision of small shape increments. Large peak and width changes and shape differences between central and aligned deposition survive the representation tests; the uncertainty in small slope changes is an independent numerical qualifier.

\subsection{Access to the complete supporting evidence}
The accompanying \texttt{CLAIM\_EVIDENCE\_MAP.csv}, \texttt{SI\_OLD\_TO\_NEW.csv} and \texttt{MANIFEST.csv} link all core results to exact case selectors, complete source/result paths and checksums, including unsupported and negative cases and all original SI material. Reproduction instructions, dataset attribution and licenses accompany the archived models and measured inputs.

\end{document}